\documentclass[11pt]{article}

\usepackage[a4paper,margin=0.94in]{geometry} 
\usepackage{subcaption}
\usepackage{lmodern}
\usepackage{microtype}
\usepackage{setspace}
\usepackage[most]{tcolorbox}
\usepackage{float}
\usepackage{enumitem}
\usepackage{ragged2e}
\usepackage{nth}
\usepackage{pifont}
\usepackage{xcolor}
\usepackage{placeins}
\usepackage{needspace} 
\usepackage{pdflscape}
\usepackage{eso-pic}
\usepackage{graphicx}
\usepackage{float}
\usepackage{tikz}
\usetikzlibrary{arrows.meta,positioning}
\usepackage{adjustbox}
\usepackage{fvextra}
\usepackage[most]{tcolorbox}
\usepackage{ragged2e}
\newtcolorbox{Prompt}{
  breakable,
  colback=gray!5,
  colframe=gray!60,
  boxrule=0.4pt,
  arc=1mm,
  left=2mm,
  right=2mm,
  top=1.5mm,
  bottom=1.5mm,
  before upper={
    \footnotesize
    \setstretch{0.9}
    \justifying
    \setlength{\parindent}{0pt}
  }
}

\newcommand\blfootnote[1]{%
	\begingroup
	\renewcommand\thefootnote{}\footnote{#1}%
	\addtocounter{footnote}{-1}%
	\endgroup
}

\newcommand*{\rom}[1]{\expandafter\@slowromancap\romannumeral #1@}

\usepackage{natbib}
\usepackage{rotating}   
\usepackage{adjustbox}
\usepackage{amsmath,amssymb,amsfonts}
\usepackage{multirow}
\usepackage{graphicx}
\usepackage{longtable}
\usepackage{booktabs}
\usepackage{makecell}
\usepackage{pdflscape}
\usepackage{threeparttable}
\usepackage{siunitx}
\usepackage{chngcntr}
\usepackage{tabularx,array,makecell}
\newcolumntype{C}{>{\centering\arraybackslash}X}
\renewcommand{\arraystretch}{1.15}
\newcommand{\finbert}{FinBERT$_{\mathrm{syn}}$}
\usepackage{abstract}

\usepackage{hyperref}
\hypersetup{
  colorlinks=true,
  linkcolor=blue,
  citecolor=blue,
  urlcolor=blue,
  pdfauthor={Eghbal Rahimikia, Kai Zhang, Ser-Huang Poon},
  pdftitle={When Labels Are Scarce: Synthetic Supervision for Financial Text Analysis}
}

\usepackage{hyperref}
\hypersetup{
    colorlinks=true,
    linkcolor=blue,
    citecolor=blue,
    urlcolor=blue
}

\usepackage{pdflscape}
\usepackage{fancyhdr}

\fancypagestyle{landscape}{
\fancyhf{}
\fancyfoot[C]{\thepage}

}

\usepackage[nameinlink,capitalise,noabbrev]{cleveref}
\newif\ifinternetappendix
\internetappendixfalse   
\internetappendixtrue  

\ifinternetappendix\else
\makeatletter
\begingroup
\def\@currentlabel{\unskip}
\label{ia:prompts}
\label{ia:full-prompts}
\label{ia:prompt-design}
\label{tab:ia-prompt-tasks-labels}
\endgroup
\makeatother
\fi

\begin{document}
\thispagestyle{empty}

\noindent
\begin{minipage}{0.48\textwidth}
\raggedright
\small\itshape
``What I cannot create I do not understand.''\\[-0.05cm]
\upshape\footnotesize --- Richard P. Feynman
\end{minipage}

\vspace{0.8cm}

\begin{center}
\vspace{0.5cm}

{\Large\bfseries
When Labels Are Scarce: Synthetic Supervision for \\ Financial Text Analysis
\par}

\vspace{0.5cm}

Eghbal Rahimikia$^{\dagger}$\qquad Kai Zhang$^{\ddagger}$\qquad Ser-Huang Poon$^{\S}$%
\begingroup
\setstretch{1}
\blfootnote{%
\noindent
$^{\dagger}$ Eghbal Rahimikia, Alliance Manchester Business School, University of Manchester, United Kingdom.
\href{mailto:eghbal.rahimikia@manchester.ac.uk}{\texttt{eghbal.rahimikia@manchester.ac.uk}}
(Corresponding author).\\
$^{\ddagger}$ Kai Zhang, Alliance Manchester Business School, University of Manchester.
\href{mailto:kai.zhang-13@postgrad.manchester.ac.uk}{\texttt{kai.zhang-13@postgrad.manchester.ac.uk}}.\\
$^{\S}$ Ser-Huang Poon, Alliance Manchester Business School, University of Manchester. Ser-Huang Poon is a SPRITE+ Expert Fellow.
\href{mailto:ser-huang.poon@manchester.ac.uk}{\texttt{ser-huang.poon@manchester.ac.uk}}.
\par\medskip
\noindent
The authors acknowledge support from Research IT at the University of Manchester for access to the Computational Shared Facility. This work also made use of the facilities of the N8 Centre of Excellence in Computationally Intensive Research (N8 CIR), funded by the N8 Research Partnership and EPSRC (Grant No.\ EP/T022167/1). The Centre is coordinated by the Universities of Durham, Manchester, and York. We gratefully acknowledge financial support from Alliance Manchester Business School. We also thank the participants at SWAG 2026 (South West Area Group Conference), the SPRITE+ seminar, and the Accounting and Finance Division brown-bag seminar at the University of Manchester for their helpful comments and suggestions. All remaining errors are our own. The models and synthetic datasets developed as part of this study are publicly available through \href{https://fintext.ai/}{FinText.ai} and \href{https://huggingface.co/FinText}{Hugging Face}.}
\endgroup
\end{center}
\vspace{0.3cm}
\begin{abstract}
\vspace{-0.3cm}
\noindent We examine whether synthetic training data can help researchers construct economically informative measures from financial text when human-labelled data are scarce, costly to obtain, or proprietary. We develop a generate--tag--consensus procedure that uses generative language models to construct labelled financial text across six classification tasks. Despite differences in sentence-level classification accuracy, our sentiment classifier and the human-supervised benchmark produce highly correlated measures of executive tone across 27{,}295 earnings calls and yield similar positive coefficients in separate regressions of three-day abnormal returns. On human-labelled synthetic text, our classifiers outperform the available benchmarks for forward-looking statements and four-category ESG classification. Our findings suggest that synthetic supervision offers a practical approach to constructing reproducible measures from financial text through deterministic inference and highlight the importance of validating these measures in their intended empirical applications.
\end{abstract}

\vspace{0.2cm}


\vspace{1cm}

\normalsize
\newpage
\section{Introduction}
Financial text is a rich source of information about firms, but supervised text analysis requires labels that are not routinely available in structured financial databases. Researchers seeking to measure sentiment, classify ESG content, identify forward-looking statements, or capture other characteristics of financial text must obtain task-specific annotations, often from human coders with specialist knowledge. This becomes a binding constraint when suitable labelled corpora are scarce, expensive to construct, or proprietary. This constraint is particularly important in accounting research, where the ability to construct reliable measures from financial text often determines which research questions can be investigated empirically. Our research question is whether newly generated and consensus-labelled financial sentences can provide useful supervision for empirical financial text analysis without relying on an existing task-specific human-labelled training corpus.

This question arises from advances in financial language measurement. Domain-specific dictionaries improve on general-purpose word lists \citep{loughranWhenLiabilityNot2011}, while supervised classifiers and pretrained financial language models exploit context to construct more flexible measures \citep{frankelDisclosureSentimentMachine2022,huangFinBERTLargeLanguage2023}. Recent evidence further shows the informational value of context-sensitive textual measures in earnings disclosures \citep{sianoNewsEarningsAnnouncement2025}. These methods make careful attention to training labels, construct validity, and subsequent economic interpretation especially important \citep{loughranTextualAnalysisAccounting2016,bochkayTextualAnalysisAccounting2023}. Our study focuses on the construction of task-specific labelled training data rather than proposing a new model architecture or discovering a new disclosure effect.

Synthetic text generation and automated annotation have established precedents. Generate--annotate--learn procedures produce training examples from language models \citep{heGenerateAnnotateLearn2022}; other studies examine the limitations of synthetic training data across different language tasks \citep{liSyntheticDataGeneration2023,Zhang2026}. Weak-supervision and repeated-labelling approaches aggregate imperfect annotations \citep{shengGetAnotherLabel2008,ratnerSnorkelRapidTraining2017}, while generative language models can label existing real financial disclosures \citep{dekokChatGPTTextualAnalysis2025}. Our approach combines, rather than invents, these ingredients for a specific measurement problem: it constructs \emph{both} the financial sentences and their task-specific training labels without first drawing on an existing labelled financial corpus. This differs from augmenting already labelled real sentences or using an LLM solely to annotate collected real text.

We implement a generate--tag--consensus procedure in which one generative large language model (GLLM) produces candidate finance-domain sentences and separate models independently assign task-specific labels. Only observations with valid cross-model agreement are retained for downstream classifier training. The separation of generation from annotation limits reliance on a single model's self-assigned labels, although annotators may share systematic errors and selection may favour relatively unambiguous examples. The procedure offers a documented and replicable route to constructing task-specific supervision for financial text analysis, particularly when suitable human-labelled training corpora are scarce, costly to obtain, or proprietary.

We evaluate the approach using sentiment because both an established human-supervised benchmark and economically meaningful real-text applications are available. We compare FinBERT, a classifier fine-tuned on human-labelled financial sentences \citep{huangFinBERTLargeLanguage2023}, with FinBERT$_{\mathrm{syn}}$, which uses the same pretrained backbone but is fine-tuned on consensus-labelled synthetic financial sentences. The models differ in the source \emph{and size} of their task-specific training samples. This comparison therefore assesses the performance of the two implemented fine-tuning regimes; it does not isolate the causal effect of synthetic rather than human labels. We also examine other pretrained encoders using the same synthetic supervision to assess whether the procedure is tied to one architecture.

We ask three questions about the resulting classifier. How often does its judgement of an individual sentence agree with the human reference label? When we aggregate tone across executive remarks, is more positive tone associated with higher abnormal returns around the earnings call? When we rank stocks by the tone of firm-specific news, do subsequent returns differ between the highest- and lowest-ranked groups? Human labels assess sentence-level interpretation. Market returns provide an observable outcome against which to assess the usefulness of the aggregated measures. The distinction between classification accuracy and economic measurement is particularly relevant to accounting research. For example, labelling two neutral sentences from the same earnings call as positive and negative, respectively, reduces sentence-level accuracy but leaves executive tone unchanged. Similarly, a constant upward shift in measured tone changes its mean but leaves standardised tone unchanged. However, errors that vary systematically with firm characteristics or earnings news may distort the estimated relation between tone and returns.

Classification evidence is mixed in an informative way. On a human-labelled synthetic test sample, FinBERT$_{\mathrm{syn}}$ achieves 77.14\% accuracy, compared with 71.43\% for FinBERT. On the external Financial PhraseBank benchmark of real financial news sentences \citep{maloGoodDebtBad2013}, the ranking reverses: FinBERT achieves 91.70\% accuracy and FinBERT$_{\mathrm{syn}}$ 71.25\%. Synthetic supervision therefore transfers only partially to naturally occurring financial text. The human-labelled synthetic test sample is small, and the external performance gap cannot be attributed uniquely to training-data source because the underlying fine-tuning samples also differ in size and composition.

Across 27,295 earnings-call observations, both executive-tone measures are positively associated with short-window abnormal returns; in separate three-day regressions, the standardised tone coefficients are 1.535 for FinBERT and 1.476 for FinBERT$_{\mathrm{syn}}$. A complementary application to firm-specific news yields annualised equal-weighted high-minus-low return spreads of 40.61\% and 41.56\%, respectively. However, value-weighted news spreads are smaller (11.79\% and 9.99\%, respectively), with weaker statistical evidence for FinBERT$_{\mathrm{syn}}$. These exercises show that an imperfect synthetic-supervised classifier can retain economically informative \emph{standalone associations} across two distinct text settings. Similar coefficients and portfolio spreads do not establish statistical equivalence, incremental signal beyond FinBERT, or an implementable trading strategy.

The paper makes two principal contributions. \emph{First}, it documents and evaluates a practical and replicable approach to constructing task-specific financial sentence--label pairs from generated text and cross-model consensus when labelled training corpora are difficult to obtain. The framework separates generative model use from downstream measurement, allowing researchers to apply the resulting classifiers deterministically under fixed inference conditions across firms, reporting periods, and replication studies. \emph{Second}, it contributes to the validation of AI-based measurement in accounting research by distinguishing sentence-level classification accuracy from the economic usefulness of the resulting text-based measures. In doing so, it extends the literature on financial text analysis and the information content of corporate disclosures \citep{frankelDisclosureSentimentMachine2022,huangFinBERTLargeLanguage2023} and complements evidence that AI-generated covariates require careful econometric interpretation \citep{Duan2026}. We do not claim that synthetic supervision is superior to or equivalent to human supervision.

As a supporting extension, we apply the same construction process to ESG classification, forward-looking statement identification, emotion, and expressions of overconfidence. These exercises demonstrate procedural adaptability on human-labelled synthetic test samples, not validated performance on naturally occurring real text across these five tasks in four application areas. Taken together, the results provide a qualified basis for considering synthetic supervision when task-specific training labels are unavailable and its intended use can be assessed independently.

The rest of the paper is organized as follows. \Cref{sec:syndataconstruct} introduces the generate--tag--consensus framework for constructing labeled synthetic financial text. \Cref{sec:sentiment-data-construction} describes the construction of the synthetic sentiment datasets. \Cref{sec:sentiment-validation} evaluates sentiment classification performance. \Cref{sec:market_reaction_earningscall} examines earnings-call market reactions. \Cref{sec:market_reaction_news} provides news-based market-reaction evidence. \Cref{sec:potentialcategories} extends the framework to additional financial textual-analysis tasks. \Cref{sec:conclusion} concludes.

\section{Financial Synthetic Data Construction Framework} \label{sec:syndataconstruct}
\subsection{Synthetic Data and Labeled Synthetic Dataset}
Synthetic data are artificially generated observations designed to approximate targeted properties of real-world data. In machine learning (ML) applications, they are used to address data constraints either by generating artificial observations from scratch or by transforming existing observations into additional training examples \citep{nikolenkoSyntheticDataDeep2021}. Formally, let $\mathcal{X}$ denote the input space. A synthetic dataset can be written as
\begin{equation}\label{eq:syndataset}
   X^{\mathrm{syn}}=\{x_i^{\mathrm{syn}}\}_{i=1}^{N},
   \qquad
   x_i^{\mathrm{syn}}\in\mathcal{X},
\end{equation}
where each observation $x_i^{\mathrm{syn}}$ is generated by $\mathcal{G}_{\theta}(c_i)$. Here, $\mathcal{G}_{\theta}$ is a generation mechanism with parameters $\theta$, and $c_i$ denotes conditioning information such as a prompt or target construct. The generation mechanism, together with $c_i$, induces an artificial distribution $P_{\mathrm{syn}}$ over $\mathcal{X}$. Which features synthetic data should preserve depends on the downstream task. In financial text applications, the relevant features include finance-specific vocabulary, disclosure conventions, and language tied to constructs, such as earnings guidance, risk, or managerial uncertainty. A labeled synthetic dataset is a specific form of synthetic data designed for supervised learning. It consists of artificial input--label pairs. Let $\mathcal{Y}$ denote the label space. A labeled synthetic dataset is defined as
\begin{equation}\label{eq:synlabeleddataset}
    \mathcal{D}^{\mathrm{syn}}
    =
    \{(x_i^{\mathrm{syn}},y_i^{\mathrm{syn}})\}_{i=1}^{N},
    \qquad
    x_i^{\mathrm{syn}}\in\mathcal{X},
    \qquad
    y_i^{\mathrm{syn}}\in\mathcal{Y},
\end{equation}
where each label is assigned by a labeling mechanism $y_i^{\mathrm{syn}} = \mathcal{A}(x_i^{\mathrm{syn}})$, with
$\mathcal{A}:\mathcal{X}\rightarrow\mathcal{Y}$ mapping an individual input observation to a label.\footnote{A labeled synthetic dataset need not involve both synthetic inputs and synthetic labels. In general, either the inputs, the labels, or both may be generated artificially. We study the case in which both are generated by AI because it removes the need for proprietary financial text and manual annotation in constructing task-specific training datasets, providing a direct test of whether fully synthetic datasets can support supervised financial textual analysis.}

Synthetic data are useful in finance because many empirical tasks require observations or labels that are costly, restricted, or unavailable, as illustrated by their use in derivative-pricing simulations, stress-testing scenarios, privacy-preserving microdata, and generative models for financial time series data and implied-volatility surfaces. However, the use of synthetic data in financial text analysis has developed more slowly because high-quality synthetic text requires the generation mechanism $\mathcal{G}_{\theta}(c_i)$ to produce coherent language with controlled target attributes. As \citet{nikolenkoSyntheticDataDeep2021} explains, synthetic text faces challenges that the generator must solve two problems simultaneously: it must produce coherent natural language, and it must preserve predefined target variables, such as topic or sentiment. Earlier augmentation methods, such as lexical replacement or round-trip translation, create additional examples by transforming existing labeled sentences. This assumption is restrictive in financial applications, where small changes in wording can alter sentiment, uncertainty, or the economic interpretation of a disclosure. The usefulness of extended text samples depends on whether the transformation preserves the domain meaning and the original label for textual analysis in finance. 

Recent GLLMs reduce this constraint by replacing label-preserving transformations of existing sentences with prompt-conditioned generation and model-based labeling. For the generation step, let $\theta_G$ denote the parameters of the GLLM generator $\mathcal{G}$ and $c_i^{G}$ denote the generation prompt used to produce the $i$-th synthetic sentence. In the implementation based on GLLMs, $c_i^{G}$ contains the financial-domain instruction and disclosure context, and the same generation prompt is used across generated sentences. A GLLM generates a synthetic sentence $x_i^{\mathrm{syn}}=(w_{i1},\ldots,w_{iL_i})$ according to
\begin{equation}\label{eq:gerativedistribution}
P_{\theta_G}(x_i^{\mathrm{syn}}\mid c_i^{G})
=
\prod_{\ell=1}^{L_i}
P_{\theta_G}(w_{i\ell}\mid w_{i,<\ell},c_i^{G}),
\qquad
x_i^{\mathrm{syn}} = \mathcal{G}_{\theta_G}(c_i^{G}),   
\end{equation}
where $w_{i\ell}$ is the $\ell$-th token in the generated sentence, $w_{i,<\ell}=(w_{i1},\ldots,w_{i,\ell-1})$ denotes the preceding tokens in the same sentence, $L_i$ is the sentence length. Here, $P_{\theta_G}(w_{i\ell}\mid w_{i,<\ell},c_i^G)$ denotes the next-token probability assigned by the generator to token $w_{i\ell}$, conditional on the generation prompt and the preceding tokens. Accordingly, $P_{\theta_G}(x_i^{\mathrm{syn}}\mid c_i^{G})$ denotes the conditional sequence probability assigned to the complete synthetic sentence, obtained as the product of the token-level conditional probabilities. This formulation makes domain-conditioned text generation feasible because the researcher can encode the desired financial context construct directly in $c_i^{G}$, allowing the model to draw text from a conditional distribution targeted to the research task.

 GLLMs are particularly powerful as annotators because their instruction-following and contextual reasoning capabilities allow researchers to encode construct definitions directly in prompts and obtain scalable annotations for tasks that would otherwise require costly human coding. For a generated sentence $x$ and tagging prompt $c^A$, let
$\mathcal{A}_k(x,c^A)$ denote the recorded response of tagger $k$.
We record the returned label if it belongs to the set of valid
task-specific labels $\mathcal{Y}$. We use $\bot$ to denote an
abstention (\texttt{None}) or an invalid response. Thus,
\begin{equation}
\mathcal{A}_k(x,c^A)\in\mathcal{Y}\cup\{\bot\}.
\end{equation}
\citet{dekokChatGPTTextualAnalysis2025} supports this use of GLLMs as scalable textual-analysis tools and shows that GLLMs can perform well in classifying non-answers in earnings conference calls that previously required human coding.

Our construction process differs from two common alternatives. Conventional text augmentation starts from existing labelled real sentences and transforms them into additional examples, retaining or adjusting their original labels. Model-based annotation instead starts from collected real text and assigns labels using an AI model. Our procedure generates new finance-domain sentences and obtains their labels separately through independent cross-model tagging and consensus filtering. It therefore does not require a pre-existing task-specific human-labelled training corpus. This may reduce dependence on data access and manual annotation, although the costs of generation, review, validation, and implementation depend on the task and are not quantified here. Because synthetic sentences are selected on agreement, neither their linguistic representativeness nor their label validity follows automatically from the procedure; these properties must be evaluated for the intended application. 


\subsection{Generate–Tag–Consensus Framework}
\label{sec:consensus-framework}
\begin{figure}[t]
\centering
\begin{adjustbox}{max width=0.85\textwidth}
\begin{tikzpicture}[
    font=\small,
    box/.style={
        draw=black,
        line width=0.6pt,
        rounded corners=1.5pt,
        minimum height=3.6cm,
        text width=3.15cm,
        inner sep=9pt,
        align=center
    },
    arrow/.style={
        -{Latex[length=2.2mm,width=1.5mm]},
        line width=0.7pt
    }
]

\node[box] (generate) {
    {\bfseries Step 1}\\[1mm]
    {\bfseries Generate candidate text}

    \vspace{4mm}

    One GLLM generates candidate financial sentences using a common generation prompt.

    \vspace{4mm}

    {\footnotesize
    Each model serves in turn as the generator.}
};

\node[box, right=8mm of generate] (tag) {
    {\bfseries Step 2}\\[1mm]
    {\bfseries Independent cross-model labeling}

    \vspace{4mm}

    The remaining GLLMs independently assign labels using a common tagging prompt.

    \vspace{4mm}

    {\footnotesize
    The generating model is excluded from labeling.}
};

\node[box, right=8mm of tag] (consensus) {
    {\bfseries Step 3}\\[1mm]
    {\bfseries Apply consensus filter}

    \vspace{4mm}

    Retain a sentence when all independent taggers assign the same valid label.

    \vspace{4mm}

    {\footnotesize
    Disagreements and invalid labels are discarded.}
};

\node[box, right=8mm of consensus] (dataset) {
    {\bfseries Step 4}\\[1mm]
    {\bfseries Construct labeled dataset}

    \vspace{4mm}

    Combine the retained sentences and their consensus labels.

    \vspace{4mm}

    {\footnotesize
    The resulting sample is used to train downstream classifiers.}
};

\draw[arrow] (generate.east) -- (tag.west);
\draw[arrow] (tag.east) -- (consensus.west);
\draw[arrow] (consensus.east) -- (dataset.west);

\end{tikzpicture}
\end{adjustbox}

\caption{Generate--Tag--Consensus Framework}
\label{fig:generate_tag_consensus}

\begin{minipage}{0.97\textwidth}
\footnotesize
\textit{Notes:}
This figure illustrates the generate--tag--consensus framework used to construct the consensus-labeled synthetic dataset for training downstream financial text classifiers. In each generation round, one GLLM produces candidate financial sentences. The remaining GLLMs independently assign labels from a predefined label space. A sentence is retained only when all independent taggers assign the same valid label. Retained sentence--label pairs form the synthetic dataset used
to train downstream classifiers.
\end{minipage}

\end{figure}
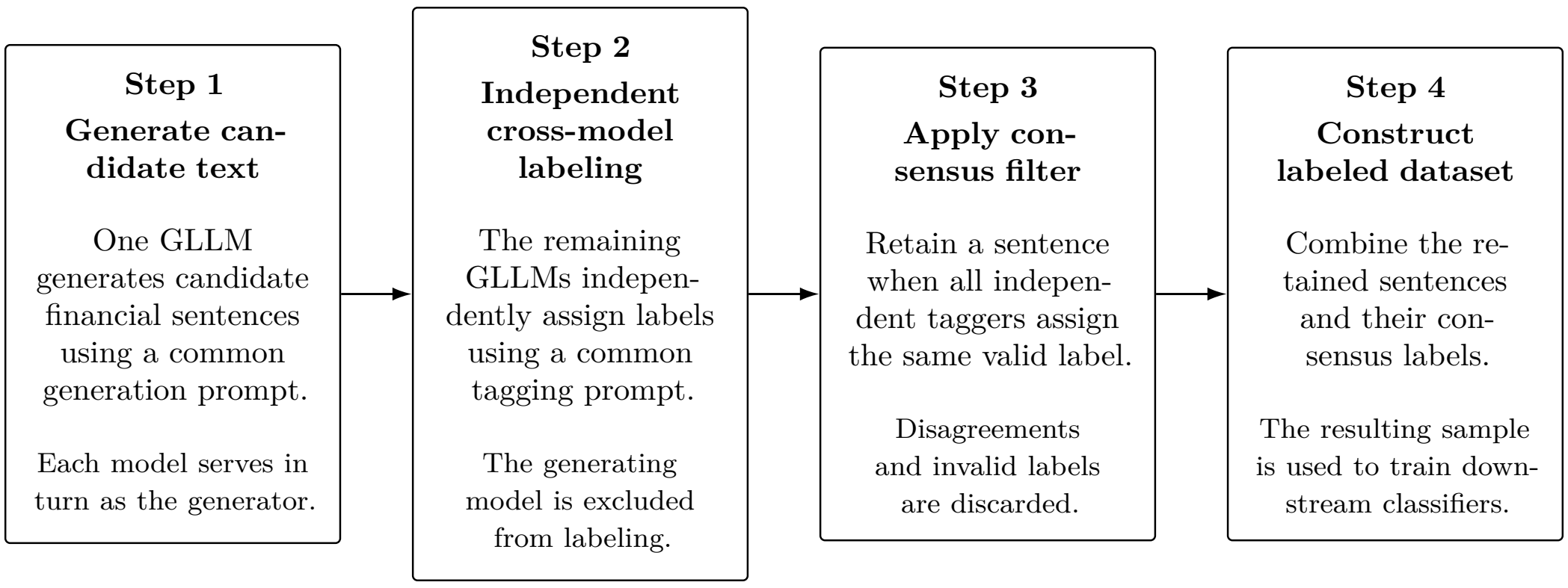

Building on the synthetic generation and annotation mechanisms defined above, the framework is illustrated in \Cref{fig:generate_tag_consensus}. It summarizes a simplified four-step generate–tag–consensus procedure with three GLLMs used to construct a synthetic dataset. First, one GLLM serves as the generator and produces synthetic financial sentences from a generation prompt. Second, the remaining GLLMs serve as taggers and independently classify each generated sentence using a tagging prompt. For example, sentences generated by GLLM $\mathbf{A}$ are passed to GLLM  $\mathbf{B}$ and $\mathbf{C}$ for independent labeling. Third, a sentence is retained only if the independent taggers assign the same label; otherwise, it is discarded. Fourth, the retained sentence--label pairs are used for training downstream classifiers. More generally, the same framework can be applied to construct training sample for text classifier with finite set of GLLMs and any researcher-defined label space.



\subsubsection{Step 1: Synthetic Text Generation}
The first step creates candidate synthetic observations. A GLLM receives a generation prompt to generate financial sentences intended to resemble the type of text used in financial textual analysis. Let $\mathcal{M}$ denote the set of available GLLMs. For a generator $m \in \mathcal{M}$, a generated sentence in \Cref{eq:syndataset} can be written as
\begin{equation}  
x_{i,m}^{\mathrm{syn}} = \mathcal{G}_m(c^G),
\end{equation}
where $\mathcal{G}_m$ denotes the generation mechanism of model $m$, $c^G$ denotes the generation prompt, and $i$ indexes the generated sentences. At this stage, $x_{i,m}^{\mathrm{syn}}$ is treated only as a candidate observation.

\subsubsection{Step 2: Cross-Model Tagging}
The second step assigns labels to the generated sentences. Following the repeated-labeling logic of \cite{shengGetAnotherLabel2008}, we use multiple imperfect labelers to help reduce label noise. To avoid using the same model for both generation and annotation, the generator is excluded from the tagging stage. The remaining models independently classify each generated sentence according to a tagging prompt. For a sentence generated by model $m$, the set of taggers is
\begin{equation}  
\mathcal{T}_m = \mathcal{M}\setminus\{m\}.
\end{equation}  
For a tagger $k \in \mathcal{T}_m$, the assigned label is
\begin{equation}  
\widetilde{y}_{i,m,k}
=
\mathcal{A}_k(x_{i,m}^{\mathrm{syn}},c^A),
\end{equation}  
where $\mathcal{A}_k$ denotes the annotation mechanism of tagger $k$, $c^A$ denotes the tagging prompt, and $\widetilde{y}_{i,m,k}$ is the label assigned by tagger $k$ to the sentence generated by model $m$. This step treats each GLLM as a prompt-conditioned annotator that maps a synthetic text observation into the researcher-defined labels.

\subsubsection{Step 3: Consensus Filtering}
The third step retains a generated sentence only when all taggers assign the same valid task-specific label. For example, if model $\mathbf{A}$ generates sentence $i$ and models $\mathbf{B}$ and $\mathbf{C}$ tag it, we retain the sentence if
\begin{equation}
\widetilde{y}_{i,\mathbf{A},\mathbf{B}}
=
\widetilde{y}_{i,\mathbf{A},\mathbf{C}}
\in\mathcal{Y}.
\end{equation}
We use the common label as the consensus label. If the taggers disagree or either returns \texttt{None} or an invalid response, we exclude the sentence from the training pool. More generally, for a generator $m$, define the retention indicator
\begin{equation}  
R_{i,m}
=
\mathbf{1}\!\left\{
\widetilde{y}_{i,m,k}
=
\widetilde{y}_{i,m,k'}
\in \mathcal{Y}
\ \text{for all }\
k,k' \in \mathcal{T}_m
\right\},
\end{equation}  
where $\mathcal{Y}$ denotes the predefined label space. If $R_{i,m}=1$, the consensus label is defined as
\begin{equation}  
y_{i,m}^{\mathrm{syn}}
=
\widetilde{y}_{i,m,k}
\qquad
\text{for any } k \in \mathcal{T}_m.
\end{equation}  
If $R_{i,m}=0$, the sentence is excluded from the consensus-labeled synthetic dataset. The rule may favour less ambiguous sentences, sacrificing sample size to limit reliance on any single GLLM label.

\subsubsection{Step 4: Consensus-Labeled Synthetic Dataset Construction}
The final step collects the retained sentence--label pairs into the consensus-labeled synthetic pool:
\begin{equation}  
\mathcal{D}_{\mathrm{pool}}^{\mathrm{syn}}
=
\left\{
\left(x_j^{\mathrm{syn}},y_j^{\mathrm{syn}}\right)
\right\}_{j=1}^{N_{\mathrm{pool}}^{\mathrm{syn}}},
\end{equation}  
where $j=1,\ldots,N_{\mathrm{pool}}^{\mathrm{syn}}$ indexes the generated candidate sentences that satisfy $R_{i,m}=1$. Thus, $\mathcal{D}_{\mathrm{pool}}^{\mathrm{syn}}$ denotes the full consensus-labeled synthetic pool from which task-specific training samples can subsequently be drawn. The procedure follows the logic of repeated labeling and weak supervision. \citet{ratnerSnorkelRapidTraining2017} show that training labels can be constructed from multiple imperfect supervision sources when manually labeled gold-standard data are costly to obtain. In our setting, the labeling sources are GLLM taggers, and the retained label is determined by cross-model agreement. The resulting dataset is generated by GLLMs, the labels are assigned through consensus filtering, and the retained observations are used as training data for downstream classifiers. This structure is consistent with the use of synthetic text and model-based annotation for supervised natural language processing (NLP) training \citep{heGenerateAnnotateLearn2022}. The output of the framework is therefore a task-specific labeled dataset rather than a particular classifier, and the downstream model architecture remains a separate implementation choice. \Cref{sec:sentiment-data-construction} describes the construction of the synthetic sentiment training pool and the separate human-labeled synthetic test sample used in the subsequent analyses.

\section{Construction of Synthetic Sentiment Datasets}\label{sec:sentiment-data-construction}
We apply the generate–tag–consensus framework to financial sentiment, which serves as our primary empirical setting. We construct two synthetic datasets. The first is a consensus-labeled synthetic sentiment pool from which balanced fine-tuning samples are drawn. The second is an independently generated synthetic test candidate pool, from which we construct a human-labeled synthetic test sample for model evaluation.

We construct the consensus-labeled synthetic sentiment pool using the framework described in \Cref{sec:consensus-framework}. Four GLLMs are used: GPT-4-Turbo, Gemini~1.5, Claude Sonnet, and Mistral Large\footnote{The GLLMs used in the experiments are GPT-4-Turbo (version \texttt{gpt-4-turbo-2024-04-09}), Gemini 1.5 Pro (version \texttt{gemini-1.5-pro-preview-0409}), Claude 3 Sonnet (version \texttt{claude-3-sonnet-20240229}), and Mistral Large (version \texttt{mistral-large-2402}).}. In each generation round, one model serves as the generator and produces candidate finance-domain sentences. Generation follows the prompt-conditioned distribution in \Cref{eq:gerativedistribution}, with the generation temperature $T_G=1$. This relatively high temperature is intended to encourage lexical and stylistic diversity while preserving finance-domain plausibility.\footnote{Each sentiment generation request asks for 15 sentences, five per intended class. Prompts cover financial disclosure and commentary settings and prohibit identifiable entities. The prompt design, task-specific operational definitions, and complete generation and tagging prompts are reported in \hyperref[ia:prompts]{Internet Appendix~\ref*{ia:prompts}}.} After generation, each candidate sentence is labeled using cross-model tagging. When model $m$ generates a sentence, the remaining models serve as taggers and independently assign one of the sentiment labels
\begin{equation}  
\mathcal{Y}
=
\{\textit{Positive},\textit{Neutral},\textit{Negative}\},
\end{equation}  
or return \texttt{None} if no confident classification is possible. Tagging is conducted with temperature $T_A=0$ to minimize randomness in label assignment. 

We then apply the consensus filtering rule. A sentence is classified as \textit{matched} if all independent taggers assign the same valid sentiment label. The common label is used as the consensus label $y_{i,m}^{\mathrm{syn}}$. A sentence is classified as \textit{unmatched} if the taggers disagree or if no valid consensus label is obtained. Only \textit{matched} observations are retained for the consensus-labeled synthetic pool.\footnote{Before applying the consensus filter, we remove duplicate generated sentences. The initial generation stage yields 35,778 raw sentences, of which 34,817 remain after deduplication.} Applying the consensus rule to these deduplicated sentences classifies 31,499 (90.47\%) as \textit{matched}; the remaining 3,318 (9.53\%) are classified as \textit{unmatched}. The high match rate indicates that the consensus filter retains most generated observations rather than achieving label consistency through severe sample attrition, making the procedure scalable for constructing training data. The generate-tag-consensus procedure is repeated across all generator models until each generator has produced at least 500 unanimously labeled sentences for each sentiment category. This stopping rule ensures that the synthetic pool draws substantively on the generative capacity of every GLLM, instead of being dominated by a small subset of models. It also guarantees a minimum level of generator-level class coverage for each sentiment label.

In addition to the consensus-labeled synthetic sentiment pool used for fine-tuning, we construct a separate synthetic test candidate pool with a different set of GLLMs---Llama~3, PaLM~2, and Command~R+---to ensure that the evaluation does not depend on the specific models used to generate the training data.\footnote{We also remove the duplicate generated sentences. The generation stage yields 7,237 raw sentences, of which 7,166 remain after deduplication.} From this pool, we construct  a human-labeled synthetic test sample for model evaluation. The detailed construction procedure is reported in Appendix \ref{app:constructsynthetictest}. The use of independent GLLMs for test-set generation reduces the possibility that classification performance reflects familiarity with the training generators rather than the learned sentiment mapping. The test sample evaluates classifier performance on generated financial sentences and compares performance across matched and unmatched cases. Specifically, model labels are matched when both GLLM taggers assign the same valid sentiment label before human annotation and unmatched otherwise.\footnote{The GLLMs used to construct the synthetic sentiment pools are selected to provide diversity in the consensus process. Rather than relying on multiple versions of the same model family, we use models developed by different organizations with distinct architectures and alignment procedures. Cross-model agreement is therefore less likely to reflect provider-specific biases and more likely to identify sentences whose labels are robust across independent AI systems. We also avoid agent-based frameworks because our objective is to measure independent agreement across models. Allowing models to interact or revise each other's outputs would make consensus depend on the deliberation process rather than independent judgments. This design also reduces the influence of any single model on the resulting dataset. The specific GLLMs used in this study reflect their availability and our access to them at the time of data construction. The framework is flexible and accommodates newer proprietary or open-source GLLMs in both the generation and tagging stages without altering the underlying generate--tag--consensus procedure. Advances in GLLM capabilities may therefore improve the quality of synthetic training data and downstream classification performance over time.} 





\Cref{tab:synthetic-sentiment-agreement} shows the model-agreement distributions for the two synthetic sentiment pools. Panel A reports the composition of the consensus-labeled synthetic pool after unmatched observations have been removed, while Panel B retains both matched and unmatched observations for subsequent human evaluation. Matched labels are unevenly distributed across sentiment classes. Within the retained consensus-labeled synthetic pool, positive and negative sentences account for 53.29\% and 36.29\% of matched observations, respectively, whereas neutral sentences account for only 10.41\%.  A similar pattern appears in the synthetic test candidate pool, where neutral matched observations account for only 5.94\% of the full candidate pool.  This pattern is consistent with neutral sentiment being more difficult to generate and label consistently under the consensus procedure, although the aggregate class shares do not distinguish between generation and filtering effects. In the synthetic test candidate pool, 94.46\% of observations are matched cases, broadly comparable to the approximately 90\% match rate observed during construction of the consensus-labeled synthetic pool before unmatched observations were discarded. 
\begin{table}
\centering
\caption{Synthetic Sentiment Data: Model-Agreement Distribution}
\label{tab:synthetic-sentiment-agreement}
\begin{threeparttable}
\footnotesize
\setlength{\tabcolsep}{8pt}
\renewcommand{\arraystretch}{1.08}

\begin{tabular*}{0.78\linewidth}{@{\extracolsep{\fill}}lrr@{}}
\toprule
Model-agreement outcome & Observations & Share (\%) \\
\midrule

\multicolumn{3}{l}{\textit{Panel A: Consensus-labeled synthetic pool}} \\
Matched: Positive & 16,787 & 53.29 \\
Matched: Neutral  & 3,280  & 10.41  \\
Matched: Negative & 11,432 & 36.29 \\
Matched total  & 31,499 & 100.00 \\

\addlinespace[0.5em]
\multicolumn{3}{l}{\textit{Panel B: Synthetic test candidate pool }} \\
Matched: Positive & 3,676 & 51.30 \\
Matched: Neutral  & 426   & 5.94  \\
Matched: Negative & 2,667 & 37.22  \\
Matched subtotal  & 6,769 & 94.46 \\
Unmatched         & 397   & 5.54  \\

\bottomrule
\end{tabular*}

\begin{tablenotes}[flushleft]
\footnotesize
\item \textit{Notes:}
This table reports the model-agreement distributions for the two synthetic sentiment pools. Panel A reports the consensus-labeled synthetic pool used for fine-tuning; unmatched observations are discarded, so shares are calculated within retained matched observations and sum to 100\%. Panel B reports the synthetic test candidate pool, which retains both matched and unmatched observations for human evaluation; shares are calculated relative to the full candidate pool. \textit{Matched} observations are sentences for which the independent GLLM taggers assign the same valid sentiment label. \textit{Unmatched} observations are all remaining cases.
\end{tablenotes}

\end{threeparttable}
\end{table}

\Cref{tab:TestSampleSentiment} reports the human-labeled synthetic test sample constructed from the synthetic test candidate pool. The sample contains 105 generated financial sentences, including 60 \textit{matched} observations and 45 \textit{unmatched} observations. Human annotation was conducted through Amazon SageMaker Ground Truth using a pool of ten annotators with finance backgrounds.\footnote{Each sentence was independently labeled by multiple annotators, with the number of annotations varying across sentences. Amazon SageMaker Ground Truth consolidates the individual annotations to obtain the final human label used for model evaluation.} \textit{Matched} observations are cases in which both GLLM taggers assign the same valid sentiment label before human annotation. All other observations are \textit{unmatched}. For each sentence, we calculated the proportion of individual human judgements that agreed with the final human label. Averaging these proportions across sentences gives 88.02\% for the 60 matched sentences and 73.70\% for the 45 unmatched sentences. The 88.02\% and 73.70\% figures measure agreement between individual human annotations and the consolidated human label. Among the 60 matched sentences, we sampled 20 from each model-assigned sentiment class. The consolidated human labels comprise 22 positive, 15 neutral, and 23 negative sentences. These counts imply that at least five of the 60 unanimous model labels differ from the consolidated human label. \cref{sec:sentiment-classification-performance} examines whether the classifiers also performed differently across these groups.

\begin{table}
\centering
\footnotesize
\caption{Human-labeled Synthetic Test Sample} 
\label{tab:TestSampleSentiment}
\setlength{\tabcolsep}{5pt}
\renewcommand{\arraystretch}{1.08}

\begin{tabular*}{0.78\linewidth}{@{\extracolsep{\fill}}llcc@{}}
\toprule
Model-agreement group
& Final human label
& Observations
& Human agreement rate (\%) \\
\midrule

\multirow{3}{*}{Matched}
& Positive & 22 (36.67) & 90.15 \\
& Neutral  & 15 (25.00) & 82.70 \\
& Negative & 23 (38.33) & 89.44 \\
\cmidrule(lr){2-4}
& Subtotal & 60 (100.00) & 88.02 \\

\addlinespace[0.35em]

\multirow{3}{*}{Unmatched}
& Positive & 13 (28.89) & 67.95 \\
& Neutral  & 11 (24.44) & 76.19 \\
& Negative & 21 (46.67) & 75.96 \\
\cmidrule(lr){2-4}
& Subtotal & 45 (100.00) & 73.70 \\

\midrule
Total & & 105 & 81.88 \\
\bottomrule
\end{tabular*}

\vspace{0.6em}
\parbox{0.78\linewidth}{\footnotesize
\textit{Notes:}
This table reports the final human-labeled synthetic test sample selected from the synthetic test candidate pool. The model-agreement group is determined before human labeling. \textit{Matched} observations are sentences for which all independent taggers assign the same valid task-specific label. \textit{Unmatched} observations are all remaining cases. The final human label is used as the test label for model evaluation. For each sentence, the human agreement rate is the proportion of individual human annotations that coincide with the final human label. The reported
agreement rate is the equally weighted average of these sentence-level rates within the
corresponding subgroup. Values in parentheses report percentages within each model-agreement group.}
\end{table}

\section{Sentiment Classification}
\label{sec:sentiment-validation}
This section evaluates whether classifiers fine-tuned on consensus-labeled synthetic sentiment sentences learn class-discriminative mappings for financial sentiment classification. The validation proceeds in two steps. First, we test classification performance on the human-labeled synthetic test sample constructed in \Cref{sec:sentiment-data-construction}. This test provides direct evidence on whether classifiers trained on the synthetic training sample can assign sentiment labels to generated financial sentences in line with human benchmark labels. Second, we evaluate classification performance on the external Financial PhraseBank dataset, which provides an out-of-sample check using real financial sentences.

\subsection{Fine-Tuning Design: Real versus Synthetic Dataset}
\label{sec:finetuning-design}
We use pretrained encoder classifiers as the main downstream implementation because financial sentiment provides an established human-supervised benchmark, FinBERT, against which the usefulness of the synthetic training data can be evaluated. FinBERT therefore serves as a validation setting for the synthetic-data framework rather than as a required component of the framework itself. FinBERT is a benchmark sentence-level financial sentiment classifier developed by \citet{huangFinBERTLargeLanguage2023}, which is fine-tuned on real labeled financial text.\footnote{The sentiment fine-tuning dataset used
by \citet{huangFinBERTLargeLanguage2023} is not publicly available. More generally, the labeled datasets used to fine-tune language models are often unavailable because they require substantial domain expertise and costly human annotation, and are frequently constructed from proprietary text. Consequently, these datasets are rarely released, limiting reproducibility and the ability of subsequent research to build on existing models.} It serves as the primary comparison model because FinBERT$_{\mathrm{syn}}$ starts from the same pretrained encoder. The comparison therefore holds the initial pretrained architecture fixed while varying the task-specific fine-tuning data. FinBERT is pre-trained on a large corpus of financial text, including corporate annual and quarterly filings, analyst reports, and earnings conference call transcripts. The pretrained encoder is then fine-tuned for sentence-level financial sentiment classification, where the model takes a single sentence as input and outputs the probability that the sentence belongs to each sentiment category.\footnote{The sentiment fine-tuning sample in \citet{huangFinBERTLargeLanguage2023} contains 10,000 sentences, of which 8,100 are used for training in their published experiment, whereas our synthetic fine-tuning sample contains 1,500 sentences, of which 1,215 are used for training. The comparison should therefore be interpreted with this difference in training-sample size in mind, since the smaller synthetic sample may partly constrain the relative performance of models fine-tuned on synthetic data. We choose this design to keep the data-construction procedure relatively low-cost and to examine whether the same framework can be extended beyond sentiment to other financial-text classification tasks.} 

The comparison evaluates whether the synthetic training sample induces a sentiment mapping comparable to that learned from the real human-labeled financial training sample. Let
\begin{equation}  
\mathcal{D}_{\mathrm{train}}^{\mathrm{real}}
=
\left\{
(x_i^{\mathrm{real}},y_i^{\mathrm{real}})
\right\}_{i=1}^{N_{\mathrm{train}}^{\mathrm{real}}},
\end{equation}  
denote the real labeled fine-tuning data with $N_{\mathrm{train}}^{\mathrm{real}}$ observations used to construct the benchmark FinBERT sentiment classifier, and let
\begin{equation}  
\mathcal{D}_{\mathrm{train}}^{\mathrm{syn}}
=
\{(x_i^{\mathrm{syn}},y_i^{\mathrm{syn}})\}_{i=1}^{N_{\mathrm{train}}^{\mathrm{syn}}}
\end{equation}  
denote the balanced consensus-labeled synthetic fine-tuning sample drawn from $\mathcal{D}_{\mathrm{pool}}^{\mathrm{syn}}$, with $N_{\mathrm{train}}^{\mathrm{syn}}=1{,}500$ observations.\footnote{We split the 1,500 synthetic sentiment sentences by class into 1,215 observations for parameter estimation, 135 for checkpoint selection within each training run, and 150 for model selection across runs. The 150-sentence subset also informs the choice of the common maximum number of training epochs. \cref{app:finetuningprotocol} describes both selection stages.} Both samples use the same sentiment label space,
\begin{equation}  
\mathcal{Y}
=
\{\textit{Positive},\textit{Neutral},\textit{Negative}\}.
\end{equation}  
The source of the training sample affects how the pretrained encoder is adapted, how the classification layer separates sentiment classes in the learned representation space, and the distribution of predicted sentiment probabilities when the initial pretrained model and the label space are held fixed. Formally, let $E_{\theta}(\cdot)$ denote a pretrained encoder, and let $h_{\theta}(x)=E_{\theta}(x)$ denote the sentence representation produced from input sentence $x$. The classifier maps this representation into class probabilities through a linear classification layer and a softmax function:
\begin{equation}  
p_{\theta,\omega}(y=c\mid x)
=
\frac{
\exp\left(\omega_c h_{\theta}(x)\right)
}{
\sum_{c'\in\mathcal{Y}}
\exp\left(\omega_{c'} h_{\theta}(x)\right)
},
\qquad c\in\mathcal{Y},
\end{equation}  
where $c$ indexes a candidate sentiment class, $\theta$ denotes the encoder parameters, and $\omega$ denotes the classification-layer parameters. For each training regime $m\in\{\mathrm{real},\mathrm{syn}\}$, let $\mathcal{D}_{\mathrm{fit}}^{m}$ denote the observations used to update the model parameters. For synthetic sentiment,
$|\mathcal{D}_{\mathrm{fit}}^{\mathrm{syn}}|=1{,}215$.
The empirical cross-entropy loss is
\begin{equation}
\mathcal{L}_{m}(\theta,\omega)
=
-\frac{1}{|\mathcal{D}_{\mathrm{fit}}^{m}|}
\sum_{(x_i,y_i)\in\mathcal{D}_{\mathrm{fit}}^{m}}
\log p_{\theta,\omega}(y_i\mid x_i).
\end{equation}

Thus, replacing $\mathcal{D}_{\mathrm{fit}}^{\mathrm{real}}$ with $\mathcal{D}_{\mathrm{fit}}^{\mathrm{syn}}$ changes the empirical fine-tuning objective and can therefore yield different adapted encoder parameters $\hat{\theta}^{m}$ and classification-layer parameters $\hat{\omega}^{m}$, resulting in a different mapping from financial sentences to sentiment probabilities. The comparison between FinBERT and \finbert{} therefore provides our primary test of whether a consensus-labeled synthetic training sample can induce a sentiment mapping comparable to that learned from real human-labeled financial text while holding the initial pretrained encoder and label space fixed.

To assess whether the evidence is specific to the FinBERT encoder, we also fine-tune alternative pretrained encoders---BERT
\citep{devlinBERTPretrainingDeep2019}, RoBERTa \citep{liuRoBERTaRobustlyOptimized2019}, FinText-Base, and FinText-Small \citep{rahimikiaReVisitingLargeLanguage2024}---on the same synthetic training sample. These models differ in pretraining corpus, financial-domain adaptation, and model size, allowing us to examine whether the effect from the synthetic training sample is similar across alternative pretrained representations. For sentiment, all encoders use the same 500 sentences per class: 405 for parameter estimation, 45 for checkpoint selection within each run, and 50 for model selection across runs. For each encoder family, the checkpoint selected under the protocol in \Cref{app:finetuningprotocol} is held fixed across the classification tests and downstream economic analyses.\footnote{\Cref{app:finetuningprotocol} reports the fine-tuning protocol, including the epoch-search and model-selection procedures. To ensure a controlled comparison across architectures, all synthetic-supervised models use the same training sample, data splits, learning rate, batch size, epoch-search grid, random-seed design, and model-selection procedure, with only the pretrained encoder varying.} Under fixed preprocessing and deterministic inference conditions, the selected classifier assigns identical labels to identical inputs across repeated applications. This facilitates reproducible measurement without requiring continued access to the original generative models.

\subsection{Sentiment Classification Performance}
\label{sec:sentiment-classification-performance}
This subsection compares FinBERT, the benchmark classifier fine-tuned on real human-labeled financial sentences, with FinBERT$_{\mathrm{syn}}$, which uses the same pretrained FinBERT backbone but is fine-tuned on our synthetic training samples, and evaluates their performance on both the human-labeled synthetic test sample and the external Financial PhraseBank dataset.\footnote{Financial PhraseBank is a human-annotated sentence-level financial-news sentiment dataset introduced by \citet{maloGoodDebtBad2013}. Sentences are labeled as positive, neutral, or negative from an investor's perspective, and the dataset is commonly used as an external test sample for financial sentiment classification. We use the subset with 100\% annotator agreement, which contains 2,264 sentences. This dataset is publicly available; see \href{https://huggingface.co/datasets/takala/financial_phrasebank}{here}.} 
\begin{table}[!htbp]
\centering
\scriptsize
\caption{Sentiment Classification Performance}
\label{tab:FinBERT-Classfication-Performance}
\setlength{\tabcolsep}{4.2pt}
\renewcommand{\arraystretch}{1.08}

\begin{tabular*}{0.78\linewidth}{@{\extracolsep{\fill}}llccccccc@{}}
\toprule
& & \multicolumn{4}{c}{Overall performance (\%)} 
& \multicolumn{3}{c}{Class-level recall (\%)} \\
\cmidrule(lr){3-6}\cmidrule(lr){7-9}
Subsample & Model 
& Accuracy & Precision & Recall & $F_1$
& Positive & Neutral & Negative \\
\midrule

\multicolumn{9}{l}{\textit{Panel A: Synthetic test sample}} \\
\addlinespace[0.2em]

\multirow{2}{*}{Matched}
& FinBERT
& 76.67 & 72.94 & 70.30 & 67.51 & 90.91 & 20.00 & 100.00 \\
& FinBERT$_{\mathrm{syn}}$
& 88.33 & 87.56 & 88.11 & 87.53 & 86.36 & 86.67 & 91.30 \\

\addlinespace[0.25em]
\multirow{2}{*}{Unmatched}
& FinBERT
& 64.44 & 57.90 & 57.66 & 57.51 & 46.15 & 36.36 & 90.48 \\
& FinBERT$_{\mathrm{syn}}$
& 62.22 & 63.63 & 59.90 & 57.91 & 30.77 & 72.73 & 76.19 \\

\addlinespace[0.25em]
\multirow{2}{*}{Total}
& FinBERT
& 71.43 & 66.05 & 65.55 & 64.50 & 74.29 & 26.92 & 95.45 \\
& FinBERT$_{\mathrm{syn}}$
& 77.14 & 77.99 & 76.86 & 76.03 & 65.71 & 80.77 & 84.09 \\

\addlinespace[0.45em]
\multicolumn{9}{l}{\textit{Panel B: Financial PhraseBank}} \\
\addlinespace[0.2em]

\multirow{2}{*}{Full sample}
& FinBERT
& 91.70 & 91.89 & 88.56 & 89.71 & 74.39 & 98.56 & 92.74 \\
& FinBERT$_{\mathrm{syn}}$
& 71.25 & 72.64 & 71.16 & 71.32 & 66.84 & 72.39 & 74.26 \\

\bottomrule
\end{tabular*}

\vspace{0.6em}
\parbox{0.78\linewidth}{\footnotesize
\textit{Notes:}
This table reports sentiment classification performance for FinBERT and FinBERT$_{\mathrm{syn}}$. FinBERT denotes the benchmark model fine-tuned on real human-labeled financial sentences. FinBERT$_{\mathrm{syn}}$ uses the same pretrained FinBERT backbone but is fine-tuned on the consensus-labeled synthetic sentiment corpus. Panel A reports performance on the human-labeled synthetic test sample described in \Cref{tab:TestSampleSentiment}. \textit{Matched} observations are sentences for which all independent taggers assign the same valid task-specific label; \textit{Unmatched} observations are all remaining cases; \textit{Total} denotes the full synthetic test sample, comprising both \textit{Matched} and \textit{Unmatched} observations. Panel B reports performance on the Financial PhraseBank, a human-annotated sentence-level financial-news sentiment dataset introduced by \citet{maloGoodDebtBad2013}. Accuracy is the share of correctly classified observations. Precision, recall, and $F_1$ are macro-averaged across the task-specific classes. The last three columns report class-level recall. The row-normalized confusion matrices are reported in \Cref{tab:sentiment-confusion-matrices}. Classification performance for alternative encoder models is reported in \Cref{tab:alternative-encoders-sentiment-performance}.}
\end{table}

\Cref{tab:FinBERT-Classfication-Performance} reports the sentiment-classification performance of FinBERT and FinBERT$_{\mathrm{syn}}$. Panel A evaluates the models on the human-labeled synthetic test sample. On the 105 human-labeled synthetic test sentences, FinBERT$_{\mathrm{syn}}$ correctly classifies 81 (77.14\%) and FinBERT correctly classifies 75 (71.43\%). Their macro-$F_1$ scores are 76.03\% and 64.50\%, respectively.\footnote{Accuracy is the percentage of all sentences whose predicted label equals the human benchmark label. Precision, recall, and $F_1$ are macro-averaged across classes, meaning that each class receives equal weight regardless of its sample frequency. Precision measures, within each predicted class, the share of predictions that are correct; recall measures, within each human-labeled class, the share of sentences correctly identified by the model; and $F_1$ is the harmonic mean of precision and recall. The class-level recall columns report recall separately for positive, neutral, and negative sentences.} The improvement comes primarily from more balanced class-level recall. FinBERT performs well on positive and negative sentences but has weak neutral recall, at only 26.92\%. By contrast, FinBERT$_{\mathrm{syn}}$ produces substantially more even recall across the three sentiment classes: 65.71\% for positive, 80.77\% for neutral, and 84.09\% for negative sentences. On the human-labelled synthetic test sample, FinBERT$_{\mathrm{syn}}$ correctly classifies 14 more neutral sentences, three fewer positive sentences, and five fewer negative sentences than FinBERT. This comparison does not isolate the effect of class balancing, and the small sample of 105 synthetic sentences limits generalisability to naturally occurring financial text.

\cref{tab:TestSampleSentiment} and \cref{tab:FinBERT-Classfication-Performance} connect human agreement with classifier performance on the same generated sentences. On the 60 matched sentences, where human agreement averaged 88.02\%, synthetic-trained FinBERT correctly classified 53 of 60 (88.33\%) and benchmark FinBERT classified 46 of 60 correctly (76.67\%). On the 45 unmatched sentences, where human agreement averaged 73.70\%, the corresponding figures were 28 of 45 (62.22\%) and 29 of 45 (64.44\%). FinBERT$_{\mathrm{syn}}$ correctly classified seven more matched sentences and one fewer unmatched sentence than FinBERT. Its overall advantage of six sentences (81 versus 75 of 105) therefore depends on the composition of the evaluation sample. Unmatched sentences account for 45 of 105 evaluation observations (42.86\%), compared with 397 of 7,166 sentences (5.54\%) in the candidate pool. We also sampled equal numbers of matched sentences from each model-assigned sentiment class. Within the unmatched group, neutral recall was 72.73\% for FinBERT$_{\mathrm{syn}}$ and 36.36\% for FinBERT.

Panel~B reports results for the 2,264 Financial PhraseBank sentences on which all human annotators agreed. FinBERT correctly classifies 2,076 sentences (91.70\%), compared with 1,613 (71.25\%) for \finbert{}. The corresponding macro-$F_1$ scores are 89.71\% and 71.32\%. Neutral sentences account for 364 of the 463 additional correct classifications by FinBERT (1,371 versus 1,007). Of the 1,391 neutral sentences, \finbert{} labels 365 as positive, compared with 14 for FinBERT (\Cref{tab:sentiment-confusion-matrices}). The performance gap may reflect differences between synthetic and real financial text, the selection induced by consensus filtering, and the smaller synthetic fine-tuning sample. Because the benchmark and synthetic-supervised models differ in both the source and size of their task-specific training samples, this performance gap cannot be attributed exclusively to synthetic rather than human supervision. For \finbert{}, accuracy, precision, recall, and macro-$F_1$ remain clustered around 71--73\%.\footnote{This out-of-sample performance is also consistent with \citet{liSyntheticDataGeneration2023}, who find that synthetic-data methods face a demanding test on Financial PhraseBank, although the comparison is only suggestive because the generation framework, labeling design, model architecture, and training-sample design differ across studies.} These classification differences also affect aggregate tone. Assigning scores of $+1$, $0$, and $-1$ to positive, neutral, and negative sentences, respectively, yields an average tone of $0.118$ using human labels, $0.055$ using FinBERT, and $0.216$ using \finbert{}. Human-labelled neutral sentences account for 93.1\% of the difference in average tone between the two classifiers. These differences highlight the importance of examining whether the two classifiers yield similar associations between tone and returns when applied to earnings calls and firm-specific news.

Overall, \Cref{tab:FinBERT-Classfication-Performance} shows that consensus-labeled synthetic sentences provide useful supervision for financial sentiment classification, with the strongest gains observed on the human-labeled synthetic test sample, particularly in neutral recall. On Financial PhraseBank, however, FinBERT$_{\mathrm{syn}}$ performs below the human-supervised FinBERT benchmark, indicating that synthetic supervision transfers only partially to real financial text. These findings suggest that our generate–tag–consensus framework offers a feasible approach to constructing task-specific labeled data, rather than a complete substitute for human-labeled data. Appendix \Cref{tab:alternative-encoders-sentiment-performance} further shows that the same synthetic training corpus can support different pretrained encoders, although performance on real financial text remains backbone-dependent.


\section{Earnings-Call Market Reactions}
\label{sec:market_reaction_earningscall}
This section examines whether tone measures constructed from FinBERT$_{\mathrm{syn}}$ exhibit return associations similar to those of the benchmark FinBERT model in earnings conference calls. Earnings conference calls provide a natural setting for this validation because they are recurring disclosure events in which managers discuss current performance, explain earnings news, and provide information about future prospects. Prior research shows that the linguistic tone of earnings conference calls contains incremental information for stock returns and trading activity \citep{priceEarningsConferenceCalls2012a}. More recently, \citet{huangFinBERTLargeLanguage2023} show that BERT-type financial language models can extract contextual sentiment from financial text and that this sentiment helps explain how earnings-call disclosures are incorporated into returns. Following this, we use the association between conference-call tone and short-window cumulative abnormal returns as an external economic benchmark, and assess whether FinBERT$_{\mathrm{syn}}$ preserves the return-relevant component of financial sentiment by comparing its tone coefficient with that of benchmark FinBERT.

This market-reaction validation is a joint test of both measurement validity and market pricing. A weak association between tone and returns may arise because the language model fails to capture sentiment relevant to investors, or because investors do not react strongly to the sentiment captured by the model. The estimated tone coefficient may also reflect the fact that earnings calls contain multiple information channels beyond sentence-level sentiment, including managerial non-answers \citep{barthLetMeGet2023}, managerial control over call participation \citep{cohenCastingConferenceCalls2020}, and variation in analyst question quality \citep{yezegelMeasuringAnalystQuestion2024}. Conversely, a strong tone--return association does not imply that textual sentiment is the only channel through which earnings calls affect prices. We therefore interpret the market-reaction tests as indirect evidence on economic validity, complementary to the human-labeled classification benchmarks. Conditional on this joint test being informative, our main economic question is whether tone measures constructed by \finbert{} retain the return association obtained from FinBERT.

The transcript sample comprises firm-quarter earnings conference calls for S\&P 500 firms from 2008 to 2024 obtained from Capital IQ Transcripts.\footnote{The earnings-call transcripts used to pretrain FinBERT span 2004--2019 \citep{huangFinBERTLargeLanguage2023}. Given the partial overlap with our sample period, we interpret the earnings-call analysis as a retrospective assessment of the association between executive tone and announcement returns.} We retain transcripts with complete presentation and Q\&A sections and sufficient data to construct transcript-level executive tone, short-window abnormal returns, and the required control variables. Merging the transcript data with CRSP, Compustat, I/B/E/S, and LSEG yields a final baseline estimation sample of 27,295 firm-call observations. For each call, we measure executive tone from sentences spoken by managers in both the presentation and Q\&A sections. The corresponding sentiment model classifies each sentence as positive, neutral, or negative. Transcript-level executive tone is defined as the number of positive executive sentences minus the number of negative executive sentences, scaled by the total number of executive sentences. Tone measures are standardized before entering the regressions. We estimate the following market-reaction specification:
\begin{equation}
\label{eq:baseline_car}
CAR_{i,t}^{w}
=
\alpha
+
\beta Tone_{i,t}
+
\gamma'X_{i,t}
+
\mu_i
+
\lambda_t
+
\varepsilon_{i,t},
\end{equation}
where $CAR_{i,t}^{w}$ is the cumulative abnormal return around firm $i$'s earnings conference call in quarter $t$ over event window $w$, $Tone_{i,t}$ is the transcript-level executive tone measure from a given model, $X_{i,t}$ includes standard firm-level controls, and $\mu_i$ and $\lambda_t$ denote firm and year-quarter fixed effects, respectively. The primary event window is $CAR[-1,+1]$, with $CAR[-2,+2]$ and $CAR[0,+2]$ reported as robustness windows. Standard errors are clustered at the firm level. In the regressions, we winsorize all continuous variables at the top and bottom 1\%. Detailed variable definitions are reported in \Cref{tab:variable_definitions}.
\begin{table}
\centering
\caption{Summary Statistics}
\label{tab:desc_stats}
\footnotesize
\begin{threeparttable}
\setlength{\tabcolsep}{4pt}
\renewcommand{\arraystretch}{1.08}

\begin{tabular*}{0.78\textwidth}{@{\extracolsep{\fill}}lccccccc@{}}
\toprule
Variable & Mean & SD & P1 & Q1 & Median & Q3 & P99 \\
\midrule
\multicolumn{8}{l}{\textit{Panel A: Market reactions and accounting variables}} \\
$CAR[0,+2]$      & -0.012 & 5.953 & -18.440 & -3.331 & 0.037 & 3.417 & 16.555 \\
$CAR[-1,+1]$     & 0.040 & 5.812 & -17.444 & -3.200 & 0.084 & 3.395 & 16.457 \\
$CAR[-2,+2]$     & 0.071 & 6.212 & -18.749 & -3.460 & 0.145 & 3.665 & 17.488 \\
$Earn$           & 0.017 & 0.020 &  -0.053 &  0.006 & 0.014 & 0.026 &  0.080 \\
$UE$             & 0.073 & 0.372 &  -1.861 &  0.000 & 0.045 & 0.148 &  1.614 \\
$Accruals$       & -0.011 & 0.024 &  -0.106 & -0.021 &-0.010 &-0.000 &  0.062 \\
$EarnVol$        & 0.013 & 0.014 &   0.000 &  0.004 & 0.008 & 0.016 &  0.079 \\
\addlinespace

\multicolumn{8}{l}{\textit{Panel B: Firm characteristics}} \\
$Size$                 & 9.973 & 1.360 & 7.447 & 8.959 & 9.831 & 10.820 & 14.045 \\
$MtoB$       & 2.285 & 1.627 & 0.886 & 1.226 & 1.736 &  2.673 &  9.778 \\
$Leverage$             & 0.253 & 0.168 & 0.000 & 0.129 & 0.238 &  0.350 &  0.857 \\
$IO$               & 0.782 & 0.172 & 0.015 & 0.717 & 0.813 &  0.889 &  1.058 \\
$Analyst$  & 2.831 & 0.409 & 1.609 & 2.565 & 2.890 &  3.091 &  3.611 \\
$Age$                  & 3.481 & 0.679 & 1.674 & 3.033 & 3.593 &  3.967 &  4.570 \\
$CumTurnover$          & 0.596 & 0.407 & 0.176 & 0.340 & 0.473 &  0.703 &  2.533 \\
$PriorAlpha$           & 0.007 & 0.180 &-0.506 &-0.099 & 0.011 &  0.114 &  0.530 \\
$Dividend$             & 0.172 & 0.377 & 0.000 & 0.000 & 0.000 &  0.000 &  1.000 \\
$NASDAQ$               & 0.276 & 0.447 & 0.000 & 0.000 & 0.000 &  1.000 &  1.000 \\
\addlinespace

\multicolumn{8}{l}{\textit{Panel C: Executive tone measures}} \\
Tone: FinBERT                    & 0.252 & 0.109 &-0.012 & 0.177 & 0.253 & 0.329 & 0.498 \\
Tone: FinBERT$_{\mathrm{syn}}$   & 0.248 & 0.116 &-0.014 & 0.167 & 0.246 & 0.329 & 0.523 \\
\bottomrule
\end{tabular*}

\begin{tablenotes}[flushleft]
\footnotesize
\item \textit{Notes:} This table reports summary statistics for the baseline earnings-call sample. $CAR[0,+2]$, $CAR[-1,+1]$, and $CAR[-2,+2]$ are cumulative abnormal returns over the indicated event windows around the earnings conference call date, expressed in percentage points. Tone measures are constructed from executive remarks in the presentation and Q\&A sections of the conference call. All continuous variables are winsorized at the \nth{1} and \nth{99} percentiles.
\end{tablenotes}
\end{threeparttable}
\end{table}
\Cref{tab:desc_stats} reports summary statistics for the baseline estimation sample. FinBERT and FinBERT$_{\mathrm{syn}}$ have similar unconditional distributions: the mean tone is 0.252 for FinBERT and 0.248 for FinBERT$_{\mathrm{syn}}$, while the medians are 0.253 and 0.246, respectively. FinBERT$_{\mathrm{syn}}$ has a slightly larger standard deviation and a higher \nth{99} percentile, indicating somewhat greater upper-tail dispersion. Apart from this difference, its distribution is closely aligned with the benchmark FinBERT measure. Consistent with the summary statistics, untabulated results show a Pearson correlation of 0.935 between FinBERT and FinBERT$_{\mathrm{syn}}$. The correlation indicates that the two models assign similar transcript-level tone in most cases, while still allowing the market-reaction regressions to compare their associations with short-window
abnormal returns.

\begin{table}\centering
\caption{CAR Response to Earnings-Call Tone: FinBERT versus FinBERT$_{\mathrm{syn}}$}
\label{tab:tone_car_finbert_syn_windows}
\scriptsize
\begin{threeparttable}
\begin{tabular*}{\linewidth}{@{\extracolsep{\fill}}lcccccc@{}}
\toprule
& \multicolumn{2}{c}{$CAR[-1,+1]$}
& \multicolumn{2}{c}{$CAR[-2,+2]$}
& \multicolumn{2}{c}{$CAR[0,+2]$} \\
\cmidrule(lr){2-3}\cmidrule(lr){4-5}\cmidrule(lr){6-7}
& FinBERT & \finbert
& FinBERT & \finbert
& FinBERT & \finbert \\
\midrule

$Tone$
& 1.535*** & 1.476***
& 1.596*** & 1.538***
& 1.476*** & 1.419*** \\
& (22.57) & (21.11)
& (22.28) & (21.03)
& (21.08) & (19.80) \\

$Earn$
& 20.712*** & 20.289***
& 23.599*** & 23.144***
& 23.197*** & 22.791*** \\
& (5.19) & (5.14)
& (5.47) & (5.43)
& (5.49) & (5.45) \\

$UE$
& 3.043*** & 3.140***
& 3.052*** & 3.153***
& 2.953*** & 3.047*** \\
& (16.19) & (16.46)
& (14.75) & (15.07)
& (14.93) & (15.22) \\

$Accruals$
& -19.838*** & -19.538***
& -21.683*** & -21.369***
& -21.089*** & -20.800*** \\
& (-9.39) & (-9.43)
& (-9.51) & (-9.55)
& (-9.40) & (-9.44) \\

$EarnVol$
& -5.299 & -3.493
& -4.436 & -2.553
& -6.687 & -4.951 \\
& (-1.07) & (-0.71)
& (-0.79) & (-0.46)
& (-1.25) & (-0.93) \\

$Size$
& -0.668*** & -0.742***
& -0.748*** & -0.825***
& -0.770*** & -0.841*** \\
& (-3.81) & (-4.33)
& (-3.95) & (-4.42)
& (-4.55) & (-5.04) \\

$MtoB$
& -0.425*** & -0.447***
& -0.469*** & -0.492***
& -0.459*** & -0.480*** \\
& (-5.91) & (-6.40)
& (-5.78) & (-6.22)
& (-6.25) & (-6.72) \\

$Leverage$
& 0.896 & 0.876
& 0.638 & 0.617
& 0.639 & 0.620 \\
& (1.49) & (1.46)
& (0.96) & (0.92)
& (1.05) & (1.01) \\

$IO$
& 0.029 & 0.076
& -0.049 & -0.001
& -0.364 & -0.318 \\
& (0.05) & (0.13)
& (-0.08) & (-0.00)
& (-0.60) & (-0.52) \\

$Analyst$
& -0.478** & -0.403*
& -0.536** & -0.459**
& -0.426** & -0.354* \\
& (-2.23) & (-1.89)
& (-2.54) & (-2.17)
& (-2.03) & (-1.69) \\

$Age$
& -0.656 & -0.604
& -0.649 & -0.594
& -0.712 & -0.662 \\
& (-1.33) & (-1.25)
& (-1.17) & (-1.08)
& (-1.46) & (-1.38) \\

$CumTurnover$
& 1.528*** & 1.495***
& 1.567*** & 1.534***
& 1.405*** & 1.373*** \\
& (6.15) & (6.00)
& (5.76) & (5.61)
& (5.64) & (5.50) \\

$PriorAlpha$
& -1.541*** & -1.446***
& -1.636*** & -1.539***
& -1.388*** & -1.297*** \\
& (-6.33) & (-5.93)
& (-6.29) & (-5.92)
& (-5.58) & (-5.21) \\

$Dividend$
& 0.184 & 0.184
& 0.233 & 0.233
& 0.201 & 0.201 \\
& (1.32) & (1.33)
& (1.50) & (1.51)
& (1.36) & (1.36) \\

$NASDAQ$
& -1.563*** & -1.565***
& -1.383*** & -1.390***
& -1.855*** & -1.857*** \\
& (-10.51) & (-10.73)
& (-8.15) & (-8.28)
& (-11.83) & (-12.07) \\

$Intercept$
& 11.165*** & 11.415***
& 11.744*** & 12.006***
& 12.702*** & 12.942*** \\
& (4.98) & (5.14)
& (4.67) & (4.81)
& (5.71) & (5.88) \\

\midrule
Year-Qtr FE
& Yes & Yes & Yes & Yes & Yes & Yes \\
Firm FE
& Yes & Yes & Yes & Yes & Yes & Yes \\
Observations
& 27{,}295 & 27{,}295
& 27{,}295 & 27{,}295
& 27{,}295 & 27{,}295 \\
Adjusted $R^2$
& 0.100 & 0.093
& 0.094 & 0.088
& 0.093 & 0.087 \\
\bottomrule
\end{tabular*}

\begin{tablenotes}[flushleft]
\footnotesize
\item \textit{Notes:} This table reports regressions of cumulative abnormal returns on earnings-call tone. The dependent variables are $CAR[-1,+1]$, $CAR[-2,+2]$, and $CAR[0,+2]$, measured around the earnings conference call date and expressed in percentage points. Tone is constructed from executive remarks in the conference call and is measured separately using FinBERT and FinBERT$_{\mathrm{syn}}$. $Tone$ variables are standardized to have mean zero and unit standard deviation. All regressions include firm and year-quarter fixed effects. $t$-statistics, reported in parentheses, are based on standard errors clustered by firm. All continuous variables are winsorized at the \nth{1} and \nth{99} percentiles. The sample consists of firm-quarter earnings-call observations. \textit{Significance:} *** $p<0.01$, **
$p<0.05$, * $p<0.10$.
\end{tablenotes}
\end{threeparttable}
\end{table}

\Cref{tab:tone_car_finbert_syn_windows} reports the baseline market-reaction results for benchmark FinBERT and FinBERT$_{\mathrm{syn}}$. The dependent variables are cumulative abnormal returns over three event windows: $CAR[-1,+1]$, $CAR[-2,+2]$, and $CAR[0,+2]$. Because Tone is standardized, the coefficient on Tone gives the percentage-point change in
cumulative abnormal returns associated with a one-standard-deviation increase in the corresponding executive tone measure. Both FinBERT and FinBERT$_{\mathrm{syn}}$ tone are positively and significantly associated with short-window abnormal returns. In the primary $CAR[-1,+1]$ window, the FinBERT tone coefficient is 1.535 ($t=22.57$), while the FinBERT$_{\mathrm{syn}}$ coefficient is 1.476 ($t=21.11$). The standalone coefficients are descriptively close, but their similarity does not establish statistical equivalence, and the training regimes differ in sample size as well as source. Each measure nevertheless exhibits a statistically significant association with announcement returns in its respective regression.

The estimates remain close across the two alternative event windows. For $CAR[-2,+2]$, the coefficients are 1.596 for FinBERT and 1.538 for \finbert. For $CAR[0,+2]$, the corresponding coefficients are 1.476 and 1.419. In all cases, the coefficients are significant at the 1\% level, and the synthetic-training estimate remains close to the benchmark estimate. The stability of the results across event windows suggests that the evidence is not driven by a narrow timing convention for measuring market reactions\footnote{\Cref{tab:appendix_syn_tone_stats} reports summary statistics for the tone measures constructed from alternative synthetic-supervised encoders. \Cref{tab:tone_car_other_models_windows} reports robustness tests using alternative pretrained encoder architectures (BERT, RoBERTa,
FinText-Base, and FinText-Small) fine-tuned on the same consensus-labeled synthetic training sample. The table shows that the positive association between earnings-call tone and short-window cumulative abnormal returns is not specific to the FinBERT backbone, indicating that the market-reaction evidence generalizes across
different transformer architectures. \Cref{tab:subsample_interactions} reports subsample analyses by firm size, analyst coverage, and time period. The positive tone–return relation is preserved across these partitions, although its magnitude varies systematically with firm size: the relation is stronger among smaller firms across all encoder specifications. By contrast, the interactions with analyst coverage and the post-2020 indicator are generally small and statistically
insignificant. Together, these robustness tests show that the positive market-reaction evidence is not specific to a particular encoder or sample period, while also documenting economically meaningful heterogeneity across firm size.}. Taken together, the results show that classifiers trained on consensus-labeled synthetic data can produce an executive-tone measure that preserves much of the return association captured by the established human-supervised benchmark.

The earnings-call results distinguish two uses of the synthetic tone measure. When each measure enters the regression separately, both identify a positive association between executive tone and announcement-period abnormal returns across all three event windows. In untabulated regressions that include both measures, the benchmark coefficient remains statistically significant and the synthetic coefficient is statistically insignificant. Given the high correlation between the two tone measures ($r=0.935$), the joint specification assesses whether the limited variation in synthetic tone beyond benchmark tone provides additional information about returns. We find little evidence of such incremental information. Its practical value lies in the standalone application: researchers who lack a suitable labelled training corpus can still construct a tone measure that captures an economically meaningful association in real earnings calls.

\section{News Market Reactions}
\label{sec:market_reaction_news}
To assess whether the economic relevance of synthetic-supervised sentiment extends beyond scheduled corporate disclosures, we examine firm-specific financial news as a complementary empirical setting. Earnings calls are structured events accompanied by other corporate disclosures; by contrast, firm-specific news covers a broader range of information, arrives throughout the trading calendar, and is associated with subsequent stock returns \citep{tetlockGivingContentInvestor2007,chenExpectedReturnsLarge2022,zhouHowMuchCan2024a}. \citet{tetlockSaarTsechanskyMacskassy2008} show that language in firm-specific news conveys information about company fundamentals and returns. Rather than seeking a new trading strategy or a superior text model, we use this distinct information environment to evaluate whether a measure trained on synthetic supervision retains economically informative news-tone rankings relative to the established FinBERT benchmark.

We complement the CAR regressions with portfolio sorts based on news-level tone. Specifically, we sort stocks into quintile portfolios based on firm-day
news tone and measure their one-day open-to-open portfolio returns. The long–short return spread tests whether stocks with more positive firm-day news tone earn higher subsequent returns than stocks with more negative firm-day news tone. This design assesses the cross-sectional return spread between stocks with high and low news tone, allows a nonparametric comparison across news-tone portfolios, and maps the sentiment measure into return spreads. The approach follows prior work that evaluates disclosure sentiment measures using their association with market reactions \citep{frankelDisclosureSentimentMachine2022}. If the tone captured by classifiers trained on the synthetic training sample retains the component of news sentiment associated with subsequent returns, then portfolios sorted on its tone should generate return spreads similar to those obtained from the benchmark FinBERT measure.

\begin{table}
\centering
\caption{Sample Construction of News Data}
\label{tab:sample_construction_news}

\begin{minipage}{0.78\textwidth}
\centering
\begin{threeparttable}
{\fontsize{9.5}{11.5}\selectfont
\begin{tabular*}{\linewidth}{
    @{\extracolsep{\fill}}
    l
    r
    @{}
}
\toprule
Sample stage & Number of observations \\
\midrule
\(\mathrm{News}_{Raw}\)         & 20,761,104 \\
\(\mathrm{News}_{Chained}\)     & 14,599,698 \\
\(\mathrm{News}_{Filtered}\)    &  3,693,711 \\
\(\mathrm{News}_{WithStock}\)   &  1,399,262 \\
\(\mathrm{News}_{Deduplicate}\) &  1,182,441 \\
\addlinespace[2pt]
\hspace{1.5em}Headline only     & 20,430 \\
\hspace{1.5em}Headline + body & 1,162,011 \\
\bottomrule
\end{tabular*}
}

\begin{tablenotes}[flushleft]
\fontsize{10.5}{12.5}\selectfont
\item \textit{Notes:}
This table reports the number of observations remaining after each stage of the news-sample construction procedure. \(\mathrm{News}_{Raw}\) counts the 20,761,104 raw news records received from January 2013 through December 2023. \(\mathrm{News}_{Chained}\) denotes the sample after consolidating raw records into economically meaningful news articles. \(\mathrm{News}_{Filtered}\) retains articles linked to exactly one stock with text lengths from 100 to 100,000 characters, inclusive. \(\mathrm{News}_{WithStock}\) further requires a valid one-day open-to-open stock return and market capitalization. \(\mathrm{News}_{Deduplicate}\) excludes articles whose bag-of-words cosine similarity is at least 0.8 relative to an earlier article published within the prior five business days. The final two rows report the composition of \(\mathrm{News}_{Deduplicate}\) by text availability.
\end{tablenotes}
\end{threeparttable}
\end{minipage}
\end{table}

Our news data come from the Dow Jones Newswires Text News Feed from January 2013 to December 2023. The raw feed contains 20,761,104 records (\(\mathrm{News}_{Raw}\)). Because the newswire feed includes repeated transmissions, fragmented updates, formatting artifacts, and articles that cannot be cleanly assigned to a single firm-level information event, we preprocess the records before using them. \Cref{tab:sample_construction_news} reports the number of observations remaining after each step of the sample construction. We first construct \(\mathrm{News}_{Chained}\) by consolidating raw records that correspond to the same underlying news item. Records with the same internal article identifier and timestamp are merged into a single news item. When the same identifier reappears at a later timestamp, we retain only the earliest occurrence and its associated text and discard the subsequent repeated transmission. This procedure reduces the raw feed to 14,599,698  distinct news articles.\footnote{We clean the article text by removing tables, XML markup, encoded HTML symbols, URLs, email addresses, phone numbers, source and contact lines, and repeated non-informational lines, while preserving the main headline and article body.} Following \cite{chenExpectedReturnsLarge2022} and \cite{rahimikiaReVisitingLargeLanguage2024}, we retain news articles that are linked to exactly one stock and exclude articles with fewer than 100 characters or more than 100,000 characters, which yields 3,693,711 observations (\(\mathrm{News}_{Filtered}\)). The company tags identify the stock to which an article relates. Each classifier scores the tone of the text, and subsequent stock returns provide the outcome against which we assess the resulting firm-level rankings. We next merge \(\mathrm{News}_{Filtered}\) with stock-level market data and require valid one-day open-to-open returns and market capitalization, leaving 1,399,262 observations (\(\mathrm{News}_{WithStock}\)). Finally, we apply a document-level de-duplication procedure. For each article, we compute its bag-of-words cosine similarity to articles released during the prior five business days and exclude the article if its similarity to any earlier article in that window is at least 0.8. The final de-duplicated sample, \(\mathrm{News}_{Deduplicate}\), contains 1,182,441 observations. Of these, 20,430 contain only a headline and 1,162,011 contain both a headline and body text. When constructing tone, we use the headline alone for headline-only articles and combine the headline and body text when both are available.

We use firm-specific news returns to assess whether sentiment measures produced by the benchmark FinBERT model and \finbert{} are associated with subsequent stock returns. This test differs from studies that use pretrained large language models directly to extract signals from financial text for return prediction.\footnote{For example, \citet{chenExpectedReturnsLarge2022} and \citet{rahimikiaReVisitingLargeLanguage2024} exploit the contextual representation power of pretrained large language models without task-specific fine-tuning. Our objective is different: we hold the encoder architecture fixed and examine whether changing the fine-tuning sample from human-labeled real text to consensus-labeled synthetic data alters the economic content of the resulting sentiment measure.} In particular, we examine whether replacing fine-tuning samples with synthetic samples materially changes the news-tone return relation. For each eligible news article, we apply the sentiment classifier at the sentence level and define article-level tone as the number of positive sentences minus the number of negative sentences, divided by the total number of classified sentences. For articles assigned to the same stock and portfolio-formation day, firm-day news tone is the simple average of their article-level tone scores. Thus, each eligible news item receives equal weight in constructing the daily stock-level
signal.\footnote{\Cref{fig:avg_yearly_news_tone_models} reports the average annual number of positive, neutral, and negative news articles, as well as average annual tone, across sentiment classifiers. The figure documents differences in article-level tone distributions across models, which motivates reporting portfolio results separately by classifier.}

We implement a zero-net-investment portfolio-sorting exercise based on the cross-sectional ranking of firm-day news tone. To form the information set for trading day $t$, we assign to day $t$ all eligible news released from 9:00 a.m. on trading day $t-1$ through 9:00 a.m. on trading day $t$. News released between 9:00 a.m. and 9:30 a.m. on day $t$ is excluded to allow a minimum 30-minute buffer before trade execution at the market open \citep{tetlockGivingContentInvestor2007}.\footnote{A general limitation of applying recently developed GLLMs to historical financial data is their potential exposure to information unavailable during the sample period. To mitigate this concern, our prompt design explicitly instructs the generators to exclude specific historical figures, company names, events, and dates from the synthetic sentences (see \hyperref[ia:full-prompts]{Internet Appendix~\ref*{ia:full-prompts}}). Given the
recent availability of these models, we interpret the portfolio
sorts as a retrospective assessment of the economic relevance
of the resulting sentiment measures.} For news released on weekends or market holidays, we map the next available trading day to day $t$ and the previous trading day to day $t-1$.\footnote{
\Cref{fig:news_distribution} reports the distribution of the final news sample by year, calendar month, and clock time. The figure shows broad time-series coverage and visible intraday clustering around regular market-relevant disclosure periods.} At the market open on trading day $t$, taken to be 9:30 a.m., we sort stocks by firm-day news tone and form a long--short portfolio that buys the top 20\% of stocks with the most positive tone and shorts the bottom 20\% of stocks with the most negative tone.

For stock $i$ included in a portfolio formed on day $t$, the one-day open-to-open return is
\begin{equation}
R_{i,t}^{\mathrm{trade}}
=
\frac{
P_{i,t+1}^{\mathrm{open}}-P_{i,t}^{\mathrm{open}}
}{
P_{i,t}^{\mathrm{open}}
}.
\end{equation}
Daily quintile returns are the corresponding equal- or value-weighted averages of $R_{i,t}^{\mathrm{trade}}$ across stocks within each quintile, and the high-minus-low return is the Q5 portfolio return minus the Q1 portfolio return. We report both equal-weighted and value-weighted implementations for the long and short legs.
\begin{table}
\centering
\caption{News-Tone Portfolio Performance: FinBERT versus FinBERT$_{\mathrm{syn}}$}
\label{tab:news_tone_quintile_ew_vw_finbert}
\begin{threeparttable}
\footnotesize
\setlength{\tabcolsep}{6pt}
\renewcommand{\arraystretch}{0.95}
\def\sym#1{\ifmmode^{#1}\else$^{#1}$\fi}

\begin{tabular*}{0.78\linewidth}{@{\extracolsep{\fill}}lcccc@{}}
\toprule
& \multicolumn{2}{c}{Equal-weighted}
& \multicolumn{2}{c}{Value-weighted} \\
\cmidrule(lr){2-3}\cmidrule(lr){4-5}
& FinBERT & FinBERT$_{\mathrm{syn}}$
& FinBERT & FinBERT$_{\mathrm{syn}}$ \\
\midrule

\multicolumn{5}{l}{\textit{Panel A: Quintile portfolio returns}} \\

Q1: Low tone
& -3.76\%  & -6.96\%  & 5.49\% & 1.84\% \\
& (-0.50) & (-0.95) & (0.71) & (0.24) \\

Q2
& 17.52\% \sym{**} & 17.14\% \sym{**}
& 7.46\% & 13.11\% \sym{**} \\
& (2.40) & (2.31) & (1.09) & (1.96) \\

Q3
& 26.07\% \sym{***} & 30.09\% \sym{***}
& 16.55\% \sym{***} & 19.03\% \sym{***} \\
& (3.57) & (4.11) & (2.87) & (3.39) \\

Q4
& 40.05\% \sym{***} & 41.91\% \sym{***}
& 10.23\% \sym{*} & 14.52\% \sym{***} \\
& (5.66) & (5.92) & (1.88) & (2.68) \\

Q5: High tone
& 36.85\% \sym{***} & 34.60\% \sym{***}
& 17.27\% \sym{***} & 11.83\% \sym{*} \\
& (5.55) & (5.22) & (3.18) & (1.76) \\

\addlinespace[0.3em]
\multicolumn{5}{l}{\textit{Panel B: High-minus-low portfolio performance}} \\

H--L return
& 40.61\% \sym{***} & 41.56\% \sym{***}
& 11.79\% \sym{*} & 9.99\% \\
& (8.53) & (8.98) & (1.75) & (1.30) \\

Sharpe ratio
& 2.5995 & 2.7719
& 0.5200 & 0.3839 \\

\addlinespace[0.2em]
CAPM alpha
& 41.01\% \sym{***} & 41.67\% \sym{***}
& 11.76\% \sym{*} & 10.43\% \\
& (8.65) & (8.99) & (1.76) & (1.33) \\

FF3 alpha
& 40.51\% \sym{***} & 41.39\% \sym{***}
& 11.71\% \sym{*} & 10.35\% \\
& (8.72) & (9.02) & (1.74) & (1.30) \\

FF4 alpha
& 40.34\% \sym{***} & 41.27\% \sym{***}
& 11.57\% \sym{*} & 10.27\% \\
& (8.73) & (8.99) & (1.72) & (1.29) \\

FF5 alpha
& 40.06\% \sym{***} & 41.13\% \sym{***}
& 11.18\% \sym{*} & 9.22\% \\
& (8.60) & (8.92) & (1.69) & (1.15) \\

FF5 $R^2$
& 3.10\% & 1.41\%
& 0.54\% & 1.05\% \\

\bottomrule
\end{tabular*}

\begin{tablenotes}[flushleft]
\footnotesize
\item \textit{Notes:} This table reports the performance of equal-weighted and value-weighted quintile portfolios sorted each trading day on firm-level news tone captured by FinBERT and FinBERT$_{\mathrm{syn}}$. Panel A reports annualized quintile returns. Q1 contains stocks with the lowest news tone, and Q5 contains stocks with the highest news tone. Panel B reports the performance of the high-minus-low portfolio, which buys Q5 and shorts Q1, including annualized returns, Sharpe ratios, and annualized factor-adjusted alphas from the CAPM, Fama--French three-factor, four-factor, five-factor models, and the $R^2$ from the five-factor regression. Returns and alphas are annualized by multiplying daily estimates by 252. Parentheses report Newey--West $t$-statistics with four lags. \sym{*}, \sym{**}, and \sym{***} denote statistical significance at the 10\%, 5\%, and 1\% levels, respectively.
\end{tablenotes}

\end{threeparttable}
\end{table}

\Cref{tab:news_tone_quintile_ew_vw_finbert} reports the portfolio results for the benchmark FinBERT model and \finbert. In the equal-weighted specification, news-tone sorts generate large high-minus-low returns. Although returns are not monotonic across all five quintiles, the high-minus-low spread is positive and statistically significant for both sentiment measures. The annualized 5--1 return is 40.61\% for FinBERT and 41.56\% for \finbert, with Newey--West $t$-statistics of 8.53 and 8.98, respectively. The corresponding factor-adjusted alphas remain close to 40\% across the CAPM, FF3, FF4, and FF5 specifications, suggesting that the long--short news-tone spread is not absorbed by standard risk factors. The value-weighted results are smaller, which is consistent with \cite{chenExpectedReturnsLarge2022} and \cite{rahimikiaReVisitingLargeLanguage2024}, who find that return predictability from financial-news signals is stronger in equal-weighted portfolios than in value-weighted portfolios, suggesting that these signals are more pronounced among small-cap than large-cap firms. Their tests use embeddings from financial news to predict cross-sectional stock returns, whereas our test uses sentence-level sentiment classifications as the portfolio signal. The value-weighted results are substantially weaker. The annualized high-minus-low return is 11.79\% for FinBERT and 9.99\% for FinBERT$_{\mathrm{syn}}$, with $t$-statistics of 1.75 and 1.30, respectively \footnote{We also examine whether the news-tone results extend to alternative pretrained encoder architectures. \Cref{tab:news_tone_quintile_ew_vw_other_models} shows that the equal-weighted tone--return relation also appears for alternative encoders, which produce positive and statistically significant return spreads and factor-adjusted alphas. The value-weighted results remain economically positive but are weaker and less precisely estimated.}. 

The news analysis further illustrates the distinction between measured sentiment levels and their economic usefulness. Average annual news tone is 0.13 for FinBERT and 0.27 for \finbert{} (\Cref{fig:avg_yearly_news_tone_models}). Despite this difference, both classifiers generate economically informative cross-sectional rankings, as portfolio formation depends on relative sentiment across firms rather than absolute tone levels. FinBERT$_{\mathrm{syn}}$ generates an equal-weighted high-minus-low news-tone spread similar to that of FinBERT (41.56\% versus 40.61\% annualised), whereas the value-weighted spreads are smaller (9.99\% versus 11.79\%) and the FinBERT$_{\mathrm{syn}}$ result is not statistically significant at conventional levels. The reported $t$-statistics test whether each return spread differs from zero. The evidence therefore supports economically informative news-tone rankings mainly in the equal-weighted setting, not equivalence of the classifiers across all implementations. We interpret the sorts as a complementary market-based assessment of text-measure usefulness, not as evidence of an implementable trading strategy.

\section{Extending the Framework Beyond Sentiment}\label{sec:potentialcategories}
Sentiment is only one example of a broader measurement problem in financial textual analysis. Many financial textual measures require sentence-level labels, but such labels are costly to obtain, construct-specific, and often unavailable outside proprietary datasets. Forward-looking statements provide one example. They are central to voluntary disclosure and investor learning \citep{baginski2017strategy}, yet identifying them is challenging because they vary widely in specificity, quantification, and forecast-like content. As a result, simple keyword-based approaches often produce noisy labels \citep{bozanicManagementEarningsForecasts2018,brownFinancialStatementAdequacy2024}. ESG disclosure represents another important application. For example, \citet{cai2024diversity} manually classify diversity targets in corporate sustainability reports according to whether they are numerical, forward-looking, and directed at rank-and-file employees. Prior work shows that transformer models can classify ESG discussions in CSR reports and MD\&A disclosures, but their implementation depends on human-labeled training data, and performance is especially sensitive when labeled samples are small \citep{huangFinBERTLargeLanguage2023}. This challenge extends from coarse-grained ESG classification to more fine-grained taxonomies, where obtaining sufficiently large and consistently labeled datasets becomes even more difficult. Emotion provides another example. Unlike sentiment, which is often represented on a positive--negative scale, emotions such as fear, anger, optimism, or uncertainty are multidimensional and highly context dependent. The same linguistic expression may convey different emotions depending on the surrounding discourse, making consistent sentence-level annotation difficult and expensive while limiting the availability of large, publicly labeled datasets. Finally, overconfidence is a behaviorally nuanced construct that is difficult to observe directly. Prior work therefore infers managerial overconfidence indirectly using behavioral proxies, such as CEOs’ option-exercise decisions, acquisition activity, and investment behavior \citep{malmendierCEOOverconfidenceCorporate2005,malmendierWhoMakesAcquisitions2008}. Our textual task does not attempt to identify a manager’s latent overconfidence trait. Instead, it classifies sentence-level expressions of overconfidence, defined as language exhibiting unusually strong certainty, inflated assessments of ability or outcomes, or underweighting of relevant risks.

These examples share a common empirical constraint: the underlying constructs are latent, while manual annotation at scale is expensive. Synthetic text generation can reduce the dependence on scarce labeled samples. Following the consensus-based generation framework in \Cref{sec:syndataconstruct}, we construct additional financial synthetic corpora for forward-looking statement detection, ESG classification (4- and 11-category), emotion categorization, and overconfidence identification. The generate--tag--consensus framework provides a transparent and replicable way to construct training samples where conventional labeled data are scarce.\footnote{See \hyperref[ia:prompts]{Internet Appendix~\ref*{ia:prompts}} for the prompt design, complete generation and tagging prompts, and label sets for these tasks. In \cref{app:potentialcategories}, \cref{tab:synthetic-panel-a2} reports the model-agreement distribution for the additional tasks, and \Cref{tab:all_tasks_benchmark_counts_agreement} reports the human-labeled synthetic test samples.} As in \Cref{sec:sentiment-classification-performance}, we use the human-labeled synthetic test samples to evaluate whether models fine-tuned on consensus-labeled synthetic text learn task-specific mappings from financial sentences to class probabilities. \Cref{tab:finbert-bert-ESG} reports classification performance for forward-looking statement detection, ESG4, ESG11, emotion classification, and overconfidence identification. In Panels A and B, we report results for forward-looking statement detection and ESG4 classification, the two tasks for which benchmark task-specific FinBERT models are available. These panels compare FinBERT$_{\mathrm{syn}}$ with the corresponding fine-tuned models of \citet{huangFinBERTLargeLanguage2023}.\footnote{FinBERT-FLS is a FinBERT model fine-tuned on manually annotated sentences from the Management Discussion and Analysis sections of annual reports filed by Russell 3000 firms. FinBERT-ESG is a FinBERT model fine-tuned on 2,000 manually annotated sentences from firms' ESG reports and annual reports.}


\begin{table}
\centering
\caption{Classification Performance in Additional Synthetic Tasks}
\label{tab:finbert-bert-ESG}
\begin{threeparttable}
\footnotesize
\setlength{\tabcolsep}{7pt}
\renewcommand{\arraystretch}{1.03}

\begin{tabular*}{0.78\linewidth}{@{\extracolsep{\fill}}lcccc@{}}
\toprule
Model & Accuracy & Precision & Recall & $F_1$ \\
\midrule

\multicolumn{5}{l}{\textit{Panel A: Forward-looking statements}} \\
FinBERT
& 51.43 & 69.47 & 52.57 & 48.19 \\
\finbert{}
& 79.05 & 80.01 & 79.23 & 79.57 \\

\addlinespace[0.3em]
\multicolumn{5}{l}{\textit{Panel B: ESG4}} \\
FinBERT
& 73.75 & 70.84 & 71.13 & 70.38 \\
\finbert{}
& 76.88 & 75.07 & 73.07 & 73.11 \\

\addlinespace[0.3em]
\multicolumn{5}{l}{\textit{Panel C: ESG11}} \\
\finbert{}
& 73.70 & 76.24 & 73.87 & 72.94 \\

\addlinespace[0.3em]
\multicolumn{5}{l}{\textit{Panel D: Emotion}} \\
\finbert{}
& 62.29 & 62.77 & 63.74 & 62.30 \\

\addlinespace[0.3em]
\multicolumn{5}{l}{\textit{Panel E: Overconfidence}} \\
\finbert{}
& 71.67 & 70.20 & 72.50 & 70.27\\

\bottomrule
\end{tabular*}

\begin{tablenotes}[flushleft]
\footnotesize
\item \textit{Notes:} This table reports classification performance on the full human-labeled synthetic test samples for forward-looking statement detection, ESG4 classification, ESG11 classification, emotion classification, and overconfidence identification. All entries are reported in percent. Panels A and B compare \finbert{}, trained on task-specific consensus-labeled synthetic data, with the corresponding task-specific FinBERT models of \citet{huangFinBERTLargeLanguage2023}, which are fine-tuned on manually annotated financial text. Panels C--E report the performance of \finbert{} on tasks for which no comparable benchmark model trained on human-labeled financial data is publicly available. Accuracy is the share of correctly classified observations.
Precision, recall, and $F_1$ are macro-averaged across task-specific classes. Classification performance for alternative encoder models is reported in
\Cref{tab:alternative-encoders-additional-tasks}.
\end{tablenotes}

\end{threeparttable}
\end{table}

On the 105 human-labeled synthetic sentences in Panel~A, FinBERT-FLS correctly classifies 54 (51.43\%) and FinBERT$_{\mathrm{syn}}$ correctly classifies 83 (79.05\%). Their macro-$F_1$ scores are 48.19\% and 79.57\%, respectively. The benchmark labeling protocol reserves ‘Not FLS' for statements without a future orientation. Our tagging prompt defines ‘Not FLS' relative to the focal company's future. A generic forecast, such as a prediction about an industry, can therefore satisfy our prompt's definitions of both ‘Non-specific FLS' and ‘Not FLS'. This difference in label definitions may contribute to the observed performance gap. Moving to the next task, Panel B reports results for ESG4 classification. \finbert{} achieves higher scores than the benchmark FinBERT model across all four evaluation metrics on the human-labelled synthetic test sample. Accuracy increases from 73.75\% to 76.88\%, while $F_1$ improves from 70.38\% to 73.11\%. These results provide further evidence that consensus-labelled synthetic data can support effective ESG sentence classification, with performance comparable to that of a financial model trained on human-labelled data in this evaluation sample. The remaining panels provide evidence on the feasibility of synthetic supervision. For ESG11 in Panel C, \finbert{} achieves 73.70\% accuracy and a 72.94\% $F_1$ score. In Panel D, the model attains an accuracy of 62.29\% and an $F_1$ score of 62.30\% on the emotion classification task. In Panel E, it achieves 71.67\% accuracy and 70.27\% $F_1$ score for overconfidence identification. Because these tasks do not have directly comparable classifiers trained on human-labeled financial data, we interpret these results as classification-based feasibility evidence. They indicate that the corresponding synthetic training samples contain task-specific signal that can be learned by supervised classifiers, rather than establishing equivalence to human-labeled supervision or external validity on real financial text.

Taken together, \Cref{tab:finbert-bert-ESG} supports the procedural adaptability of the generate--tag--consensus approach across several task-specific label spaces. The favourable forward-looking statement and ESG4 comparisons are obtained on human-labelled synthetic evaluation samples, while ESG11, emotion, and overconfidence do not have directly comparable human-supervised benchmarks. Accordingly, the extension exercises establish feasibility of constructing and fitting these classifiers, rather than general real-text validity or economic usefulness outside sentiment.

\section{Conclusion}\label{sec:conclusion}
This paper examines whether consensus-labelled synthetic financial sentences can support supervised text measurement when suitable human-labelled training data are scarce, costly or proprietary. We document a generate--tag--consensus procedure that constructs both financial sentences and their task-specific labels, retaining examples with valid agreement among independent taggers. Unanimous tagging also selects which examples enter training. In our generated test sample, sentences that met this criterion elicited greater agreement among human readers and were easier for both classifiers to classify correctly. Applications in which disputed language matters therefore require separate evidence on those cases. The procedure combines established generation and annotation techniques in a financial measurement setting, rather than introducing a new learning architecture or consensus algorithm.

The sentiment evidence distinguishes classification performance from downstream economic usefulness. FinBERT$_{\mathrm{syn}}$ performs below the human-supervised FinBERT benchmark on the external Financial PhraseBank dataset, but the two tone measures show descriptively similar standalone associations with earnings-call announcement returns and similar equal-weighted return spreads when applied to firm-specific news. The value-weighted news evidence is weaker. Neither these comparisons nor the jointly specified earnings-call regressions establish equivalence or incremental information beyond FinBERT. Furthermore, differences in the source and size of the fine-tuning samples prevent an isolated causal interpretation of synthetic supervision. The more modest conclusion is that a synthetic-supervised classifier can retain useful standalone economic associations despite imperfect external classification accuracy.

The study makes two contributions. It demonstrates a practical and replicable approach to constructing task-specific synthetic training data for financial text analysis when suitable human-labelled data are difficult to obtain, and it evaluates the economic relevance of the resulting text measures in two distinct real-world applications involving earnings calls and firm-specific news. Extensions to ESG, forward-looking statements, emotion and expressions of overconfidence, evaluated on human-labelled synthetic test samples, further illustrate the adaptability of the approach across a broader range of financial text classification tasks. Across applications, the appropriate assessment depends on the research question and the consequences of measurement error.

Synthetic supervision is especially relevant where labelled financial text is difficult to access or annotate and researchers need an initial task-specific classifier. The resulting classifiers also facilitate replication and subsequent extensions of empirical studies by preserving a consistent measurement rule even if the original generative models change or become unavailable. It may reduce reliance on a proprietary training corpus, but its cost advantage is not quantified here and it does not remove the need for independent validation. Researchers should evaluate performance against human-labelled real text where feasible and examine whether the resulting measures behave plausibly in the intended empirical setting. Where reliable human-labelled training data already exist, our results do not establish that synthetic supervision should replace them. For accounting researchers, these findings suggest that the suitability of AI-generated measures depends on the construct being measured, the level of aggregation, and the empirical inference researchers seek to draw. Future research can assess matched-size training comparisons, systematic variation in generation and filtering choices, and real-text validation for the additional classification tasks.

\newpage
\bibliographystyle{apalike}
\bibliography{SyntheticData}

\newpage
\appendix
\section*{Appendix} \label{app:main}
\renewcommand{\thesection}{\Alph{section}}
\renewcommand{\thetable}{\Alph{section}\arabic{table}}
\renewcommand{\thefigure}{\Alph{section}\arabic{figure}}
\setcounter{table}{0}
\setcounter{figure}{0}
\section{Construction of the Human-labeled Synthetic Test Samples}
\label{app:constructsynthetictest}
This appendix describes the construction of the human-labeled synthetic test samples used for model evaluation across the six textual-analysis tasks considered in this paper: sentiment, forward-looking statements, ESG4, ESG11, emotion, and overconfidence. The test-sample construction follows the generation and cross-model tagging stages of the framework described in Section \ref{sec:syndataconstruct}, but serves a different purpose from the synthetic fine-tuning data. The synthetic training sample is designed to provide high-confidence consensus labels for supervised training. The test sample is designed to select synthetic financial sentences for human annotation so that model performance can be evaluated on both matched and unmatched cases.

\subsection{Synthetic Test Candidate Pool}
For each task, we construct a synthetic test candidate pool separately from the corresponding synthetic fine-tuning corpus. The test candidate pools are generated using a different set of GLLMs from those used to construct the fine-tuning data: Llama~3, PaLM~2, and Command~R+. This separation reduces mechanical overlap between the training and test datasets. 

The construction procedure is applied separately to each task. In each generation round, one GLLM serves as the generator and produces candidate financial sentences using the corresponding task-specific generation prompt. Each generated sentence is then passed to the other two GLLMs, which independently assign labels using the corresponding task-specific tagging prompt. The common prompt structure and complete task-specific generation and tagging prompts are reported in \hyperref[ia:prompts]{Internet Appendix~\ref*{ia:prompts}}, \cref{ia:prompt-design} and \cref{ia:full-prompts}, respectively. A sentence is classified as \textit{matched} when the taggers assign the same valid task-specific label.  A sentence is classified as \textit{unmatched} when the taggers fail to assign the same valid task-specific label, either because they disagree or because no valid consensus label is obtained.

For the sentiment task, the generation process is repeated across all generator models until each generator has produced at least 200 matched observations for each sentiment label and at least 200 observations in each label-specific unmatched candidate pool defined below, subject to a prespecified maximum number of generation iterations. For matched neutral sentences, the target is not fully reached before the maximum iteration limit is met, which is why the number of matched neutral observations in the synthetic test candidate pool is below 600. The final candidate pool contains 426 matched neutral sentences and 397 distinct unmatched sentences. Because each sentence was evaluated by two taggers, the 397 unmatched sentences can contribute at most 794 memberships across the label-specific unmatched pools. Across the three generators and three sentiment labels, the combined target was 1,800 unmatched pool memberships. The final pool therefore falls short of this target as well as the target of 600 matched neutral sentences. The sentiment model-agreement distribution is reported in \Cref{tab:synthetic-sentiment-agreement}. The other tasks are generated separately using their corresponding task-specific label spaces to obtain sufficiently large candidate pools for the sampling procedure described in the next subsection.

The GLLM-assigned labels are used only to define the matched and unmatched samples and are not used as the final test labels. The final labels used for model evaluation are obtained from human annotation as described below.

Before sampling, each synthetic test candidate pool is cleaned by stripping quotation marks and whitespace, removing exact duplicates, dropping missing sentences, and removing near-duplicates. Near-duplicates are identified using cosine similarity from a bag-of-words count-vector representation. For sentences $i$ and $j$, let $v_i$ and $v_j$ denote their count-vector representations. We compute
\begin{equation}  
\operatorname{sim}(i,j)
=
\frac{v_i^{\prime}v_j}{\|v_i\|\|v_j\|}.
\end{equation}  
If $\operatorname{sim}(i,j)>0.90$, one sentence from the pair is removed.

\subsection{Sampling Rule for Human Annotation}
We apply a common sampling rule across tasks, with the target sample size determined by the number of admissible labels, $K_{\tau}$. Accordingly, $K_{\tau}=3$ for sentiment and forward-looking statements, $K_{\tau}=4$ for ESG4, $K_{\tau}=11$ for ESG11, $K_{\tau}=8$ for emotion, and $K_{\tau}=2$ for overconfidence. The task-specific label sets are reported in \hyperref[tab:ia-prompt-tasks-labels]{Table~\ref*{tab:ia-prompt-tasks-labels}} of the \hyperref[ia:prompts]{Internet Appendix}.

For the matched component, we randomly draw 20 observations from each GLLM-consensus label class. The target number of matched observations for task $\tau$ is therefore
\begin{equation}
N_{\tau}^{\mathrm{match}}
=
20K_{\tau}.
\end{equation}For the unmatched component, we construct $K_{\tau}$ label-specific candidate pools. For each admissible label, the corresponding pool contains unmatched observations for which at least one tagger assigns that label. From each label-specific unmatched pool, we draw
\begin{equation}
\operatorname{round}
\left(
0.25N_{\tau}^{\mathrm{match}}
\right)
=
5K_{\tau}
\end{equation}
observations. The target number of unmatched observations is therefore
\begin{equation}
N_{\tau}^{\mathrm{unmatch}}
=
5K_{\tau}^{2}.
\end{equation}
The resulting target size of the human-labeled synthetic test sample is
\begin{equation}
N_{\tau}^{\mathrm{test}}
=
N_{\tau}^{\mathrm{match}}
+
N_{\tau}^{\mathrm{unmatch}}
=
20K_{\tau}
+
5K_{\tau}^{2}.
\end{equation}
These sampling strata are defined using the GLLM tagging outcomes prior to human annotation. Consequently, the distribution of final human labels need not be balanced within the matched or unmatched components.

For sentiment, where $K_{\tau}=3$, the sampling rule gives $N_{\tau}^{\mathrm{match}}=60$ and $N_{\tau}^{\mathrm{unmatch}}=45$, for a target sample of 105 sentences. The corresponding matched and unmatched targets are 60 and 45 for forward-looking statements, 80 and 80 for ESG4, 220 and 605 for ESG11, 160 and 320 for emotion, and 40 and 20 for overconfidence\footnote{In the more complex eleven-category ESG11 task, some unmatched sentences contained garbled text and were excluded. We replaced these observations with newly generated sentences that satisfied the cross-model agreement criterion, resulting in 243 matched and 582 unmatched sentences while preserving the target total of 825.}. The realized composition of the sentiment test sample is reported in \Cref{tab:TestSampleSentiment}, and those of the additional tasks are reported in Appendix \ref{app:potentialcategories}. After combining the matched and unmatched subsets, we randomly shuffle the pooled sample before human annotation. This randomization prevents annotators from seeing long blocks of observations from the same model-agreement group or task-specific label class. Human annotation is conducted through Amazon SageMaker using a pool of ten annotators with finance backgrounds. The number of individual annotations received by a sentence can vary across observations. We use the consolidated label produced through the SageMaker annotation procedure as the final human label, which serves as the test label for model evaluation.

To summarize consistency among the individual human annotations, let $n_i$ denote the number of valid human annotations received by sentence $i$, let $y_{i,h}^{H}$ denote the label assigned to sentence $i$ by its $h$th human annotator, for $h=1,\ldots,n_i$, and let $y_i^{H}$ denote the final consolidated human label for sentence $i$. We define sentence-level human agreement as

\begin{equation}
A_i^{H}
=
\frac{1}{n_i}
\sum_{h=1}^{n_i}
\mathbf{1}
\left\{
y_{i,h}^{H}=y_i^{H}
\right\}.
\end{equation}

The human agreement rate reported for a subgroup is the equally weighted average of $A_i^{H}$ across sentences in that subgroup. This agreement measure is calculated ex post for descriptive purposes and does not determine the final consolidated human label.

\section{Fine-Tuning Protocol}
\label{app:finetuningprotocol}
This appendix describes the sampling, fine-tuning, hyperparameter-selection, and model-selection procedures used to construct the synthetic-supervised classifiers. We use sentiment as the main setting for selecting a common fine-tuning configuration and subsequently apply the same class-balanced sampling rule and fine-tuning settings to the additional classification tasks.

For each task $\tau$, we construct a balanced task-specific consensus-labeled synthetic fine-tuning sample from the corresponding consensus-labeled synthetic pool, $\mathcal{D}_{\mathrm{pool},\tau}^{\mathrm{syn}}$. Within each task-specific consensus-label class, we randomly sample 500 retained observations without replacement using a fixed sampling seed. Let $K_\tau$ denote the number of admissible classes for task $\tau$. The resulting fine-tuning sample therefore contains
\begin{equation}
N_{\mathrm{train},\tau}^{\mathrm{syn}}
=
500K_\tau
\end{equation}
observations and is denoted by
$\mathcal{D}_{\mathrm{train},\tau}^{\mathrm{syn}}$.

We partition each task-specific fine-tuning sample using stratified sampling into training, validation, and internal model-selection subsets, containing 81\%, 9\%, and 10\% of the observations, respectively. Because the original sample is balanced across classes, the stratified split preserves this class balance within each subset. For sentiment, the 1,500-sentence sample is therefore
divided into 1,215 training observations, 135 validation observations, and 150 internal model-selection observations. The same sampled observations and data split are held fixed across synthetic-supervised encoder architectures within each task.

The benchmark FinBERT classifier is \texttt{finbert-tone}, the sentence-level financial sentiment classifier fine-tuned from \texttt{finbert-pretrain} proposed by \citet{huangFinBERTLargeLanguage2023}. Our \finbert{} is a classifier that fine-tunes \texttt{finbert-pretrain} on a synthetic sentiment training sample. Additional robustness models are initialized from \texttt{bert-base-uncased}, \texttt{roberta-base}, \texttt{FinText-Base-2023}, and \texttt{FinText-Small-2023} and fine-tuned on the same synthetic sentiment training sample.\footnote{The pretrained BERT and RoBERTa models are available at \href{https://huggingface.co/google-bert/bert-base-uncased}{\texttt{bert-base-uncased}} and \href{https://huggingface.co/FacebookAI/roberta-base}{\texttt{roberta-base}}, respectively. The pretrained FinText models are not publicly available online.} These additional models are included to test whether the conclusions are specific to the FinBERT architecture or instead generalize across general-language, finance-pretrained, and differently sized encoders.

To ensure comparability across synthetic-supervised encoders, we use the same training--validation split, optimizer settings, learning rate, batch size, epoch-search grid, and random-seed design across pretrained backbones. We set the learning rate to $2\times10^{-5}$ and use a batch size of 32. For the sentiment task, we consider maximum training budgets of
\[
E\in\{3,5,7,10\}
\]
epochs. For each encoder--epoch specification, we estimate ten models using the same fixed set of random seeds across encoder architectures. The repeated runs capture variation arising from classifier initialization, mini-batch ordering, and dropout. Within each encoder--epoch--seed run, model parameters are estimated using the training subset, and the validation subset is used for checkpoint selection. The checkpoint with the highest validation accuracy within the run is retained. The retained checkpoint is then evaluated on the internal model-selection subset.

\begin{figure}[H]
\centering
\includegraphics[width=0.7\linewidth]{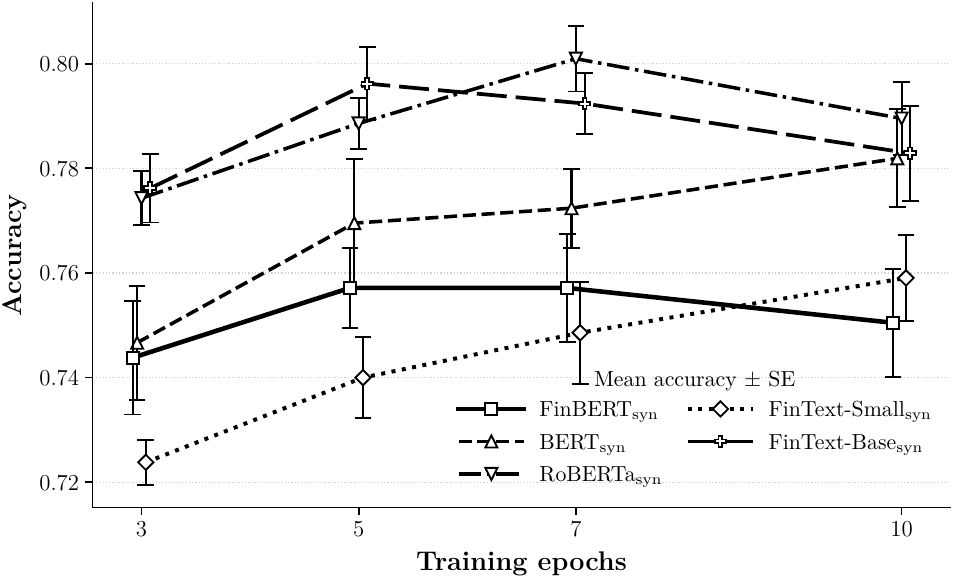}
\caption{Epoch Search for Synthetic Fine-Tuning}
\label{fig:epoch-search-synthetic}
\caption*{\footnotesize \textit{Note:} The figure reports mean classification accuracy on the internal model-selection subset across ten random-seed runs for maximum training horizons of 3, 5, 7, and 10 epochs. Error bars denote one standard error across seeds. Within each run, the checkpoint with the highest validation accuracy is evaluated on the internal model-selection subset. Markers and error bars are slightly horizontally offset for visual clarity; all estimates correspond to the labeled training epochs.}
\end{figure}

\Cref{fig:epoch-search-synthetic} reports mean classification accuracy on the internal model-selection subset across the ten random-seed runs for each encoder and maximum training budget. Error bars denote one standard error across seeds. Performance generally improves when the maximum training budget increases from three to five epochs, while additional training produces smaller and more model-specific changes. We therefore use five epochs as the common maximum training budget for the synthetic-supervised models rather than choosing an encoder-specific training horizon.

After fixing the five-epoch specification, we use the ten random-seed runs to assess the stability of the fine-tuning results.\footnote{\cref{fig:epoch-search-synthetic} reports mean accuracy on the internal model-selection subset and its standard error across the ten runs.} For the reported classification tables, confusion matrices, and downstream tone measures, we use a single selected classifier for each encoder. For each synthetic-supervised encoder, we select the saved checkpoint with the highest accuracy on the internal model-selection subset across the ten five-epoch runs. The selected checkpoint is held fixed in all subsequent classification tests and downstream economic analyses.

For the additional classification tasks—forward-looking statements, ESG4, ESG11, emotion, and overconfidence—we do not repeat the epoch search. Instead, we apply the common five-epoch configuration and the same sampling, data-splitting, optimization, random-seed, and model-selection procedures described above. The selected model for each encoder is then evaluated on the corresponding human-labeled synthetic test sample.

\vspace*{\fill}

\vspace*{\fill}
\clearpage

\section{Classification Performance Across Encoders}
\setcounter{table}{0}
\setcounter{figure}{0}
\label{app:sentiment_encoder_performance}
This appendix examines whether the class-discriminative signal provided by the synthetic training sample for sentence-level financial sentiment classification is specific to the FinBERT backbone. \Cref{tab:sentiment-confusion-matrices} reports row-normalized confusion matrices for the main FinBERT comparison. \Cref{tab:alternative-encoders-sentiment-performance} and \Cref{tab:bert-roberta-fintext-confusion} examine whether the results are sensitive to the choice of pretrained encoder.

\Cref{tab:sentiment-confusion-matrices} shows that the main improvement of FinBERT$_{\mathrm{syn}}$ on the synthetic test sample comes from more balanced classification across sentiment classes. The benchmark FinBERT model performs well on positive and negative sentences but has weak neutral recall. In the total synthetic test sample, FinBERT correctly classifies only 26.92\% of neutral sentences, with many neutral cases classified as negative. By contrast, FinBERT$_{\mathrm{syn}}$ raises neutral recall to 80.77\%, while maintaining high recall for positive and negative sentences. This pattern supports the main interpretation that consensus-labeled synthetic sentences supply class-relevant training signal, particularly for the neutral class, which is usually harder to separate from weakly positive or weakly negative financial language. The matched--unmatched split also behaves as intended. For both FinBERT and FinBERT$_{\mathrm{syn}}$, classification is generally stronger in the matched subsample than in the unmatched subsample. This suggests that GLLM agreement before human labeling tends to identify less ambiguous cases. The unmatched subsample is therefore a stress test: it evaluates whether the classifier can generalize beyond high-consensus sentences.

\Cref{tab:alternative-encoders-sentiment-performance} extends the analysis to alternative encoder backbones fine-tuned on the same synthetic training sample. The purpose is to test whether the usefulness of the synthetic training sample is specific to FinBERT. The results indicate that it is not. On the synthetic test sample, all four alternative synthetic fine-tuned encoders perform well. Total-sample accuracy ranges from 78.10\% to 82.86\%, and macro-$F_1$ values are also strong. Because the training sample is held fixed, these differences reflect variation in pretrained representation, domain adaptation, and model size. External validation on the Financial PhraseBank is more demanding and shows greater variation across backbones. RoBERTa$_{\mathrm{syn}}$ performs best among the alternative encoders, while BERT$_{\mathrm{syn}}$, FinText-Small$_{\mathrm{syn}}$, and FinText-Base$_{\mathrm{syn}}$ perform less well. This dispersion indicates that a synthetic training sample alone does not eliminate the role of pretrained representations. Generalization from synthetic financial sentences to real financial sentences remains affected by the encoder architecture and pretraining corpus.

\Cref{tab:bert-roberta-fintext-confusion} reports row-normalized confusion matrices for the total synthetic test sample and the Financial PhraseBank test sample. The synthetic test results show broadly balanced recall across sentiment classes for all alternative encoders, supporting the usefulness of the synthetic training sample across pretrained backbones. On Financial PhraseBank, performance varies more strongly across models, mainly because of differences in neutral-sentence classification. This indicates that external generalization from the synthetic training sample to real financial text remains sensitive to pretrained representations and model architecture. Overall, the synthetic training sample contains usable sentiment-label information rather than model-specific noise. The conclusions are not driven solely by the FinBERT backbone: alternative pretrained encoders also learn sentiment distinctions from the same synthetic training sample, although external performance remains architecture-dependent.

\clearpage
\vspace*{\fill}
\begin{table}[!htbp]
\centering
\scriptsize
\caption{Row-Normalized Confusion Matrices}
\label{tab:sentiment-confusion-matrices}
\setlength{\tabcolsep}{2pt}
\renewcommand{\arraystretch}{0.90}

\begin{tabular*}{\linewidth}{@{\extracolsep{\fill}}lllccc@{}}
\toprule
Subsample & Model & True label
& \multicolumn{3}{c}{Predicted label} \\
\cmidrule(lr){4-6}
& & & Positive & Neutral & Negative \\
\midrule

\multicolumn{6}{l}{\textit{Panel A: Synthetic test sample}} \\
\addlinespace[0.2em]

\multirow{6}{*}{Matched}
& \multirow{3}{*}{FinBERT}
& Positive & \textbf{90.91 (20)} & 9.09 (2) & 0.00 (0) \\
& & Neutral  & 20.00 (3) & \textbf{20.00 (3)} & 60.00 (9) \\
& & Negative & 0.00 (0) & 0.00 (0) & \textbf{100.00 (23)} \\
\cmidrule(lr){2-6}
& \multirow{3}{*}{FinBERT$_{\mathrm{syn}}$}
& Positive & \textbf{86.36 (19)} & 13.64 (3) & 0.00 (0) \\
& & Neutral  & 6.67 (1) & \textbf{86.67 (13)} & 6.67 (1) \\
& & Negative & 0.00 (0) & 8.70 (2) & \textbf{91.30 (21)} \\

\addlinespace[0.5em]
\multirow{6}{*}{Unmatched}
& \multirow{3}{*}{FinBERT}
& Positive & \textbf{46.15 (6)} & 38.46 (5) & 15.38 (2) \\
& & Neutral  & 36.36 (4) & \textbf{36.36 (4)} & 27.27 (3) \\
& & Negative & 4.76 (1) & 4.76 (1) & \textbf{90.48 (19)} \\
\cmidrule(lr){2-6}
& \multirow{3}{*}{FinBERT$_{\mathrm{syn}}$}
& Positive & \textbf{30.77 (4)} & 53.85 (7) & 15.38 (2) \\
& & Neutral  & 18.18 (2) & \textbf{72.73 (8)} & 9.09 (1) \\
& & Negative & 0.00 (0) & 23.81 (5) & \textbf{76.19 (16)} \\

\addlinespace[0.5em]
\multirow{6}{*}{Total}
& \multirow{3}{*}{FinBERT}
& Positive & \textbf{74.29 (26)} & 20.00 (7) & 5.71 (2) \\
& & Neutral  & 26.92 (7) & \textbf{26.92 (7)} & 46.15 (12) \\
& & Negative & 2.27 (1) & 2.27 (1) & \textbf{95.45 (42)} \\
\cmidrule(lr){2-6}
& \multirow{3}{*}{FinBERT$_{\mathrm{syn}}$}
& Positive & \textbf{65.71 (23)} & 28.57 (10) & 5.71 (2) \\
& & Neutral  & 11.54 (3) & \textbf{80.77 (21)} & 7.69 (2) \\
& & Negative & 0.00 (0) & 15.91 (7) & \textbf{84.09 (37)} \\

\addlinespace[0.6em]
\multicolumn{6}{l}{\textit{Panel B: Financial PhraseBank}} \\
\addlinespace[0.2em]

\multirow{6}{*}{Full sample}
& \multirow{3}{*}{FinBERT}
& Positive & \textbf{74.39} (424) & 20.35 (116) & 5.26 (30) \\
& & Neutral  & 1.01 (14) & \textbf{98.56} (1371) & 0.43 (6) \\
& & Negative & 1.32 (4) & 5.94 (18) & \textbf{92.74} (281) \\
\cmidrule(lr){2-6}
& \multirow{3}{*}{FinBERT$_{\mathrm{syn}}$}
& Positive & \textbf{66.84} (381) & 30.53 (174) & 2.63 (15) \\
& & Neutral  & 26.24 (365) & \textbf{72.39} (1007) & 1.37 (19) \\
& & Negative & 0.33 (1) & 25.41 (77) & \textbf{74.26} (225) \\

\bottomrule
\end{tabular*}
\parbox{\linewidth}{\footnotesize
\vspace{0.6em}
\textit{Notes:}
This table reports row-normalized confusion matrices for the sentiment classification tests. Panel A reports results for the human-labeled synthetic test sample, separated into matched, unmatched, and total observations. \textit{Matched} are sentences for which all independent taggers assign the same valid task-specific label; \textit{Unmatched} observations are all remaining cases; \textit{Total} observations comprise the full human-labeled synthetic test sample, including both \textit{Matched} and \textit{Unmatched} observations. Panel B reports results for the Financial PhraseBank sample. Each cell reports the row percentage, with the number of observations in parentheses. Bold values indicate correct classifications.}
\end{table}
\vspace*{\fill}

\begin{table}[!htbp]
\centering
\scriptsize
\caption{Classification Performance of Alternative Models}
\label{tab:alternative-encoders-sentiment-performance}
\setlength{\tabcolsep}{4.2pt}
\renewcommand{\arraystretch}{1.08}

\begin{tabular*}{\linewidth}{@{\extracolsep{\fill}}llccccccc@{}}
\toprule
& & \multicolumn{4}{c}{Overall performance (\%)} 
& \multicolumn{3}{c}{Class-level recall (\%)} \\
\cmidrule(lr){3-6}\cmidrule(lr){7-9}
Subsample & Model 
& Accuracy & Precision & Recall & $F_1$
& Positive & Neutral & Negative \\
\midrule

\multicolumn{9}{l}{\textit{Panel A: Synthetic test sample}} \\
\addlinespace[0.2em]

\multirow{4}{*}{Matched}
& BERT$_{\mathrm{syn}}$         
& 95.00 & 94.44 & 95.45 & 94.53 & 86.36 & 100.00 & 100.00 \\
& RoBERTa$_{\mathrm{syn}}$      
& 91.67 & 90.69 & 91.01 & 90.74 & 86.36 & 86.67 & 100.00 \\
& FinText-Small$_{\mathrm{syn}}$ 
& 91.67 & 90.89 & 90.37 & 90.58 & 95.45 & 80.00 & 95.65 \\
& FinText-Base$_{\mathrm{syn}}$  
& 95.00 & 94.25 & 94.75 & 94.45 & 90.91 & 93.33 & 100.00 \\

\addlinespace[0.3em]
\multirow{4}{*}{Unmatched}
& BERT$_{\mathrm{syn}}$         
& 66.67 & 72.34 & 66.93 & 64.06 & 38.46 & 90.91 & 71.43 \\
& RoBERTa$_{\mathrm{syn}}$      
& 60.00 & 62.97 & 57.33 & 54.87 & 23.08 & 72.73 & 76.19 \\
& FinText-Small$_{\mathrm{syn}}$ 
& 60.00 & 65.10 & 59.29 & 58.05 & 38.46 & 72.73 & 66.67 \\
& FinText-Base$_{\mathrm{syn}}$  
& 66.67 & 69.71 & 65.02 & 64.32 & 46.15 & 72.73 & 76.19 \\

\addlinespace[0.3em]
\multirow{4}{*}{Total}
& BERT$_{\mathrm{syn}}$         
& 82.86 & 84.50 & 83.70 & 82.08 & 68.57 & 96.15 & 86.36 \\
& RoBERTa$_{\mathrm{syn}}$      
& 78.10 & 78.99 & 77.42 & 76.57 & 62.86 & 80.77 & 88.64 \\
& FinText-Small$_{\mathrm{syn}}$ 
& 78.10 & 78.18 & 77.68 & 77.09 & 74.29 & 76.92 & 81.82 \\
& FinText-Base$_{\mathrm{syn}}$  
& 82.86 & 82.76 & 82.51 & 81.69 & 74.29 & 84.62 & 88.64 \\

\addlinespace[0.5em]
\multicolumn{9}{l}{\textit{Panel B: Financial PhraseBank}} \\
\addlinespace[0.2em]

\multirow{4}{*}{Full sample}
& BERT$_{\mathrm{syn}}$         
& 58.70 & 62.90 & 64.82 & 61.51 & 67.89 & 51.33 & 75.25 \\
& RoBERTa$_{\mathrm{syn}}$      
& 82.60 & 82.02 & 84.18 & 82.94 & 75.44 & 83.03 & 94.06 \\
& FinText-Small$_{\mathrm{syn}}$ 
& 62.59 & 68.43 & 71.67 & 65.57 & 82.81 & 50.04 & 82.18 \\
& FinText-Base$_{\mathrm{syn}}$  
& 64.66 & 72.47 & 77.81 & 69.47 & 89.47 & 47.59 & 96.37 \\

\bottomrule
\end{tabular*}
\parbox{\linewidth}{\footnotesize
\vspace{0.5em}
\textit{Notes:}
This table reports sentiment classification performance for alternative encoder models fine-tuned on the consensus-labeled synthetic sentiment corpus. Panel A reports performance on the human-labeled synthetic test sample described in \Cref{tab:TestSampleSentiment}. \textit{Matched} are sentences for which all independent taggers assign the same valid task-specific label; \textit{Unmatched} observations are all remaining cases; \textit{Total} observations comprise the full human-labeled synthetic test sample, including both \textit{Matched} and \textit{Unmatched} observations. Panel B reports performance on the Financial PhraseBank, which provides an external real-text benchmark. Accuracy is the share of correctly classified observations. Precision, recall, and $F_1$ are macro-averaged across the task-specific classes. Row-normalized confusion matrices are reported in \Cref{tab:bert-roberta-fintext-confusion}.}
\end{table}

\begin{table}[!htbp]
\centering
\scriptsize
\caption{Confusion Matrices for Alternative Sentiment Models}
\label{tab:bert-roberta-fintext-confusion}
\setlength{\tabcolsep}{4.8pt}
\renewcommand{\arraystretch}{1.06}

\begin{tabular*}{\linewidth}{@{\extracolsep{\fill}}llccc@{}}
\toprule
Model & True label
& \multicolumn{3}{c}{Predicted label} \\
\cmidrule(lr){3-5}
& & Positive & Neutral & Negative \\
\midrule

\multicolumn{5}{l}{\textit{Panel A: Full synthetic test sample}} \\
\addlinespace[0.2em]

\multirow{3}{*}{BERT$_{\mathrm{syn}}$}
& Positive & \textbf{68.57 (24)} & 28.57 (10) & 2.86 (1) \\
& Neutral  & 0.00 (0) & \textbf{96.15 (25)} & 3.85 (1) \\
& Negative & 2.27 (1) & 11.36 (5) & \textbf{86.36 (38)} \\

\addlinespace[0.25em]
\multirow{3}{*}{RoBERTa$_{\mathrm{syn}}$}
& Positive & \textbf{62.86 (22)} & 37.14 (13) & 0.00 (0) \\
& Neutral  & 11.54 (3) & \textbf{80.77 (21)} & 7.69 (2) \\
& Negative & 0.00 (0) & 11.36 (5) & \textbf{88.64 (39)} \\

\addlinespace[0.25em]
\multirow{3}{*}{FinText-Small$_{\mathrm{syn}}$}
& Positive & \textbf{74.29 (26)} & 22.86 (8) & 2.86 (1) \\
& Neutral  & 15.38 (4) & \textbf{76.92 (20)} & 7.69 (2) \\
& Negative & 0.00 (0) & 18.18 (8) & \textbf{81.82 (36)} \\

\addlinespace[0.25em]
\multirow{3}{*}{FinText-Base$_{\mathrm{syn}}$}
& Positive & \textbf{74.29 (26)} & 25.71 (9) & 0.00 (0) \\
& Neutral  & 11.54 (3) & \textbf{84.62 (22)} & 3.85 (1) \\
& Negative & 0.00 (0) & 11.36 (5) & \textbf{88.64 (39)} \\

\addlinespace[0.5em]
\multicolumn{5}{l}{\textit{Panel B: Financial PhraseBank}} \\
\addlinespace[0.2em]

\multirow{3}{*}{BERT$_{\mathrm{syn}}$}
& Positive & \textbf{67.89 (387)} & 25.61 (146) & 6.49 (37) \\
& Neutral  & 45.51 (633) & \textbf{51.33 (714)} & 3.16 (44) \\
& Negative & 4.29 (13) & 20.46 (62) & \textbf{75.25 (228)} \\

\addlinespace[0.25em]
\multirow{3}{*}{RoBERTa$_{\mathrm{syn}}$}
& Positive & \textbf{75.44 (430)} & 22.11 (126) & 2.46 (14) \\
& Neutral  & 16.03 (223) & \textbf{83.03 (1155)} & 0.93 (13) \\
& Negative & 0.66 (2) & 5.28 (16) & \textbf{94.06 (285)} \\

\addlinespace[0.25em]
\multirow{3}{*}{FinText-Small$_{\mathrm{syn}}$}
& Positive & \textbf{82.81 (472)} & 8.25 (47) & 8.95 (51) \\
& Neutral  & 47.16 (656) & \textbf{50.04 (696)} & 2.80 (39) \\
& Negative & 11.22 (34) & 6.60 (20) & \textbf{82.18 (249)} \\

\addlinespace[0.25em]
\multirow{3}{*}{FinText-Base$_{\mathrm{syn}}$}
& Positive & \textbf{89.47 (510)} & 4.74 (27) & 5.79 (33) \\
& Neutral  & 49.53 (689) & \textbf{47.59 (662)} & 2.88 (40) \\
& Negative & 0.99 (3) & 2.64 (8) & \textbf{96.37 (292)} \\

\bottomrule
\end{tabular*}

\vspace{0.5em}
\parbox{\linewidth}{\footnotesize
\textit{Notes:}
This table reports row-normalized confusion matrices for alternative encoder models fine-tuned on the consensus-labeled synthetic sentiment training sample. Panel A reports results on the human-labeled synthetic full test sample. Panel B reports results on the Financial PhraseBank sample. Each cell reports the row percentage, with the number of observations in parentheses. Bold values indicate correct classifications.
}
\end{table}

\clearpage
\section{Earnings-Call Market Reactions: Alternative Encoders}
\label{app:alternative_encoders_earnings}

This appendix examines whether the earnings-call market-reaction evidence is specific to the FinBERT architecture or extends to other encoders. We apply the same earnings call validation framework to BERT$_{\mathrm{syn}}$, RoBERTa$_{\mathrm{syn}}$, FinText-Base$_{\mathrm{syn}}$, and FinText-Small$_{\mathrm{syn}}$. The purpose is to assess whether synthetic training samples help classifiers to preserve the positive tone--return relation documented in the main tests across different pretrained backbones.

\Cref{tab:variable_definitions} defines the variables used in the regressions, and \Cref{tab:appendix_syn_tone_stats} reports descriptive statistics for the tone measures captured by alternative encoders. The benchmark FinBERT tone measure is highly correlated with FinBERT$_{\mathrm{syn}}$ tone, with a Pearson correlation of 0.935. The alternative synthetic-supervised tone measures are also highly correlated with FinBERT$_{\mathrm{syn}}$: the correlations are 0.936 for BERT$_{\mathrm{syn}}$, 0.970 for RoBERTa$_{\mathrm{syn}}$, 0.980 for FinText-Base$_{\mathrm{syn}}$, and 0.971 for FinText-Small$_{\mathrm{syn}}$. These correlations indicate that the alternative encoders capture closely related transcript-level sentiment variation, while still allowing the market-reaction tests to examine whether this common sentiment component carries pricing content across architectures.

\Cref{tab:tone_car_other_models_windows} reports the corresponding market-reaction regressions. Across BERT$_{\mathrm{syn}}$, RoBERTa$_{\mathrm{syn}}$, FinText-Base$_{\mathrm{syn}}$, and FinText-Small$_{\mathrm{syn}}$, executive tone is positively and significantly associated with short-window cumulative abnormal returns in all three event windows. For the primary $CAR[-1,+1]$ window, the estimated tone coefficients range from 1.312 to 1.496 and are all significant at the 1\% level. These results are stable across other event windows, indicating that the positive relation between executive tone and market reactions captured by the classifiers trained on the synthetic training sample is not specific to the FinBERT backbone.

\Cref{tab:subsample_interactions} reports subsample-stability tests by firm size, analyst coverage, and time period. Across all encoder specifications, the baseline tone coefficient is positive and statistically significant. The interaction with firm size is negative and significant, indicating that the tone--return relation is stronger among smaller firms, where the information environment is likely weaker. The post-2020 indicator tests whether the tone--return relation remains stable following the substantial shift in market conditions and corporate information environments associated with the COVID-19 period. The interactions with analyst coverage and the post-2020 indicator are generally small and statistically insignificant. Taken together, the subsample evidence shows that models fine-tuned on the synthetic training sample exhibit the same qualitative tone–return pattern as the benchmark FinBERT. The positive relation persists across firm-size, analyst-coverage, and time-period partitions, while its magnitude is systematically stronger among smaller firms.

\begin{table}[p]
\centering
\caption{Variable Definitions}
\label{tab:variable_definitions}
\footnotesize
\begin{threeparttable}
\setlength{\tabcolsep}{6pt}
\renewcommand{\arraystretch}{1.12}

\begin{tabularx}{\textwidth}{@{}lX@{}}
\toprule
Variable & Definition \\
\midrule
$Tone_j$ &
Tone of the earnings conference call measured from sentences spoken by executives during the presentation and Q\&A sections. For model $j \in \{\text{FinBERT}, \text{FinBERT}_{\mathrm{syn}}, \text{BERT}_{\mathrm{syn}}, \text{RoBERTa}_{\mathrm{syn}}, \text{FinText-Base}_{\mathrm{syn}}, \text{FinText-Small}_{\mathrm{syn}}\}$, each executive sentence is classified as positive, neutral, or negative using the sentiment class with the highest predicted probability. Tone is computed as
\[
Tone_j = \frac{N_j^{+}-N_j^{-}}{N_j},
\]
where $N_j^{+}$ and $N_j^{-}$ are the numbers of positive and negative executive sentences, and $N_j$ is the total number of executive sentences. \\

$CAR$ &
Cumulative abnormal return around the earnings conference call date, multiplied by 100. Abnormal return is measured as the raw return minus the value-weighted market return. \\

$Earn$ &
Income before extraordinary items in a quarter, scaled by book value of assets at the beginning of the quarter. \\

$UE$ &
Actual quarterly earnings per share minus the analyst consensus earnings-per-share forecast issued immediately before the earnings announcement date, scaled by the share price at the end of the fiscal quarter and multiplied by 100. Actual earnings per share and analyst forecasts are from I/B/E/S. \\

$Accruals$ &
Net income minus cash flow from operations during the quarter, scaled by book value of assets at the beginning of the quarter. \\

$EarnVol$ &
Standard deviation of return on assets over the prior 16 quarters, where return on assets is quarterly earnings scaled by total assets at the beginning of the quarter. \\

$Size$ &
Natural logarithm of book value of total assets at the end of the quarter. \\

$MtoB$ &
Market value of equity plus book value of total liabilities, scaled by book value of total assets at the end of the quarter. \\

$Leverage$ &
Long-term debt divided by total assets at the end of the quarter. \\

$IO$ &
Fraction of outstanding shares held by institutional investors. Institutional ownership data are from Thomson Reuters 13F filings. \\

$Analyst$ &
Natural logarithm of one plus the number of analysts following the firm. \\

$Age$ &
Natural logarithm of one plus the number of years since the firm first appeared in the CRSP monthly file. \\

$CumTurnover$ &
Cumulative share turnover over the window $[-65,-6]$ relative to the conference call date. Daily turnover is shares traded divided by shares outstanding. \\

$PriorAlpha$ &
The intercept from a firm-specific Fama--French three-factor regression estimated using daily returns over the window $[-65,-6]$ relative to the conference call date, multiplied by 100. \\

$Dividend$ &
Indicator variable equal to one if the firm declares a dividend within the three-day window surrounding the conference call date, and zero otherwise. \\

$NASDAQ$ &
Indicator variable equal to one if the firm is listed on NASDAQ, and zero otherwise. \\
\bottomrule
\end{tabularx}

\begin{tablenotes}[flushleft]
\footnotesize
\item \textit{Notes:} This table defines the variables used in the earnings-call market-reaction regressions. Variables are measured at the firm-quarter level unless otherwise stated.
\end{tablenotes}
\end{threeparttable}
\end{table}

\clearpage
\vspace*{\fill}
\begin{table}[H]
\centering
\caption{Summary Statistics for Synthetic-Supervised Alternative Tone Measures}
\label{tab:appendix_syn_tone_stats}
\footnotesize
\begin{threeparttable}
\setlength{\tabcolsep}{4pt}
\renewcommand{\arraystretch}{1.08}

\begin{tabular*}{\textwidth}{@{\extracolsep{\fill}}lccccccc@{}}
\toprule
Model & Mean & SD & P1 & Q1 & Median & Q3 & P99 \\
\midrule
BERT$_{\mathrm{syn}}$      & 0.287 & 0.103 & 0.046 & 0.216 & 0.287 & 0.358 & 0.530  \\
RoBERTa$_{\mathrm{syn}}$   & 0.230 & 0.115 &-0.036 & 0.151 & 0.230 & 0.309 & 0.509  \\
FinText-Base$_{\mathrm{syn}}$  
& 0.288 & 0.122 & 0.000 & 0.203 & 0.288 & 0.374 & 0.572   \\
FinText-Small$_{\mathrm{syn}}$  
& 0.209 & 0.114 &-0.052 & 0.129 & 0.207 & 0.288 & 0.483  \\
\bottomrule
\end{tabular*}

\begin{tablenotes}[flushleft]
\footnotesize
\item \textit{Notes:} This table reports descriptive statistics for tone measures based on alternative encoders trained on the synthetic training sample. The sample consists of 27,295 earnings conference calls for each tone measure. Tone measures are constructed from executive speech in the presentation and Q\&A sections of earnings conference calls and are measured as the number of positive executive sentences minus the number of negative executive sentences, scaled by the total number of executive sentences. All continuous variables are winsorized at the \nth{1} and \nth{99} percentiles. 
\end{tablenotes}
\end{threeparttable}
\end{table}

\vspace*{\fill}
\clearpage

\begin{table}\centering
\caption{CAR Response to Earnings Call Sentiment: Alternative Models}
\label{tab:tone_car_other_models_windows}
\footnotesize
\begin{threeparttable}
\begin{tabular}{llccc}
\toprule
Model & Statistic
& $CAR[-1,+1]$
& $CAR[-2,+2]$
& $CAR[0,+2]$ \\
\midrule

BERT$_{\mathrm{syn}}$
& Tone
& 1.401*** & 1.457*** & 1.364*** \\
& $t$-stat
& (19.17) & (18.92) & (18.28) \\
& Adjusted $R^2$
& 0.090 & 0.085 & 0.084 \\

\addlinespace

RoBERTa$_{\mathrm{syn}}$
& Tone
& 1.455*** & 1.513*** & 1.397*** \\
& $t$-stat
& (20.83) & (20.61) & (19.43) \\
& Adjusted $R^2$
& 0.093 & 0.088 & 0.087 \\

\addlinespace

FinText-Base$_{\mathrm{syn}}$
& Tone
& 1.496*** & 1.559*** & 1.438*** \\
& $t$-stat
& (21.40) & (21.38) & (20.15) \\
& Adjusted $R^2$
& 0.094 & 0.089 & 0.088 \\

\addlinespace

FinText-Small$_{\mathrm{syn}}$
& Tone
& 1.312*** & 1.370*** & 1.262*** \\
& $t$-stat
& (18.37) & (18.38) & (17.34) \\
& Adjusted $R^2$
& 0.086 & 0.082 & 0.081 \\

\midrule
Controls        & & Yes & Yes & Yes \\
Year-Qtr FE     & & Yes & Yes & Yes \\
Firm FE         & & Yes & Yes & Yes \\
Observations    & & 27{,}295 & 27{,}295 & 27{,}295 \\
\bottomrule
\end{tabular}

\begin{tablenotes}[flushleft]
\footnotesize
\item \textit{Notes:} This table reports the coefficient on earnings-call sentiment for BERT$_{\mathrm{syn}}$, RoBERTa$_{\mathrm{syn}}$, FinText-Base$_{\mathrm{syn}}$, and FinText-Small$_{\mathrm{syn}}$ across three event windows. The dependent variables are cumulative abnormal returns around the earnings conference call date. Control variables include earnings, unexpected earnings, accruals, earnings volatility, size, market-to-book, leverage, institutional ownership, analyst following, firm age, cumulative turnover, prior alpha, dividend indicator, and NASDAQ indicator. All regressions include year-quarter and firm fixed effects. $t$-statistics based on standard errors clustered at the firm level are reported in parentheses. Tone variables are constructed from executive speech in earnings conference calls and are normalized to have mean zero and unit standard deviation. All continuous variables are winsorized at the \nth{1} and \nth{99} percentiles. 
\textit{Significance:} *** $p<0.01$, ** $p<0.05$, * $p<0.10$.
\end{tablenotes}
\end{threeparttable}
\end{table}

\begin{table}
\centering
\caption{Subsample Stability of the Tone--Return Relation}
\label{tab:subsample_interactions}
\scriptsize
\begin{threeparttable}
\setlength{\tabcolsep}{4.5pt}
\renewcommand{\arraystretch}{1.08}

\begin{tabular*}{\textwidth}{@{\extracolsep{\fill}}lcccccc@{}}
\toprule
& FinBERT
& \finbert
& BERT$_{\mathrm{syn}}$
& RoBERTa$_{\mathrm{syn}}$
& FinText-Base$_{\mathrm{syn}}$
& FinText-Small$_{\mathrm{syn}}$ \\
\midrule

\multicolumn{7}{l}{\textit{Panel A: Firm size}} \\
$Tone$
& 1.779***
& 1.701***
& 1.674***
& 1.700***
& 1.729***
& 1.530*** \\
&
(20.79)
& (18.81)
& (17.79)
& (19.10)
& (19.13)
& (16.54) \\

$Tone$ $\times$ $Big$
& -0.513***
& -0.464***
& -0.545***
& -0.502***
& -0.480***
& -0.443*** \\
&
(-4.73)
& (-4.17)
& (-4.87)
& (-4.51)
& (-4.34)
& (-3.93) \\

\addlinespace

\multicolumn{7}{l}{\textit{Panel B: Analyst coverage}} \\
Tone
& 1.617***
& 1.556***
& 1.488***
& 1.547***
& 1.570***
& 1.404*** \\
&
(19.84)
& (18.54)
& (17.35)
& (18.34)
& (18.74)
& (16.43) \\

$Tone$ $\times$ $HighCov$
& -0.149
& -0.147
& -0.159
& -0.168*
& -0.135
& -0.170* \\
&
(-1.48)
& (-1.47)
& (-1.58)
& (-1.68)
& (-1.36)
& (-1.72) \\

\addlinespace

\multicolumn{7}{l}{\textit{Panel C: Time period}} \\
Tone
& 1.570***
& 1.506***
& 1.453***
& 1.496***
& 1.530***
& 1.360*** \\
&
(21.32)
& (20.03)
& (18.70)
& (19.82)
& (20.35)
& (17.61) \\

$Tone$ $\times$ $Post2020$
& -0.121
& -0.107
& -0.179*
& -0.141
& -0.118
& -0.159* \\
&
(-1.31)
& (-1.17)
& (-1.82)
& (-1.54)
& (-1.26)
& (-1.74) \\

\midrule
Controls
& Yes & Yes & Yes & Yes & Yes & Yes \\
Firm FE
& Yes & Yes & Yes & Yes & Yes & Yes \\
Year-quarter FE
& Yes & Yes & Yes & Yes & Yes & Yes \\
Observations
& 27,295 & 27,295 & 27,295 & 27,295 & 27,295 & 27,295 \\
\bottomrule
\end{tabular*}

\begin{tablenotes}[flushleft]
\footnotesize
\item \textit{Notes:}
This table reports subsample-stability tests for the tone--return relation. Each column estimates an interaction regression of $CAR[-1,+1]$ on a standardized
executive tone measure, the interaction between tone and the indicated subsample indicator, controls, firm fixed effects, and year-quarter fixed effects.
$Big$ equals one for observations at or above the year-quarter median of log book value of total assets. $HighCov$ equals one for observations at or above the year-quarter median of log analyst following. $Post2020$ equals one for conference calls on or after January 1, 2020. The row labeled Tone reports the tone coefficient for the baseline group, and the interaction row reports the incremental coefficient for the indicated group. The main effects of $Big$ and $HighCov$ are included in the corresponding regressions but omitted from the table for brevity. The main effect of $Post2020$ is absorbed by the year-quarter fixed effects. $t$-statistics based on standard errors clustered at the firm level are reported in parentheses.
\textit{Significance:} *** $p<0.01$, ** $p<0.05$, * $p<0.10$.
\end{tablenotes}

\end{threeparttable}
\end{table}

\newpage
\clearpage
\section{News Market Reactions: Alternative Encoders}
\label{app:alternative_encoders_news}
This appendix examines whether the news-based market-reaction evidence is specific to the FinBERT architecture or extends to other encoders. Using the news sample and portfolio-sorting design as in the main analysis, we construct firm-level news-tone measures from BERT$_{\mathrm{syn}}$, RoBERTa$_{\mathrm{syn}}$,
FinText-Base$_{\mathrm{syn}}$, and FinText-Small$_{\mathrm{syn}}$. The purpose is to assess whether classifiers trained on the synthetic dataset preserve economically relevant sentiment signals across different pretrained backbones. 

\begin{figure}[H]
\centering
\includegraphics[width=0.75\textwidth]{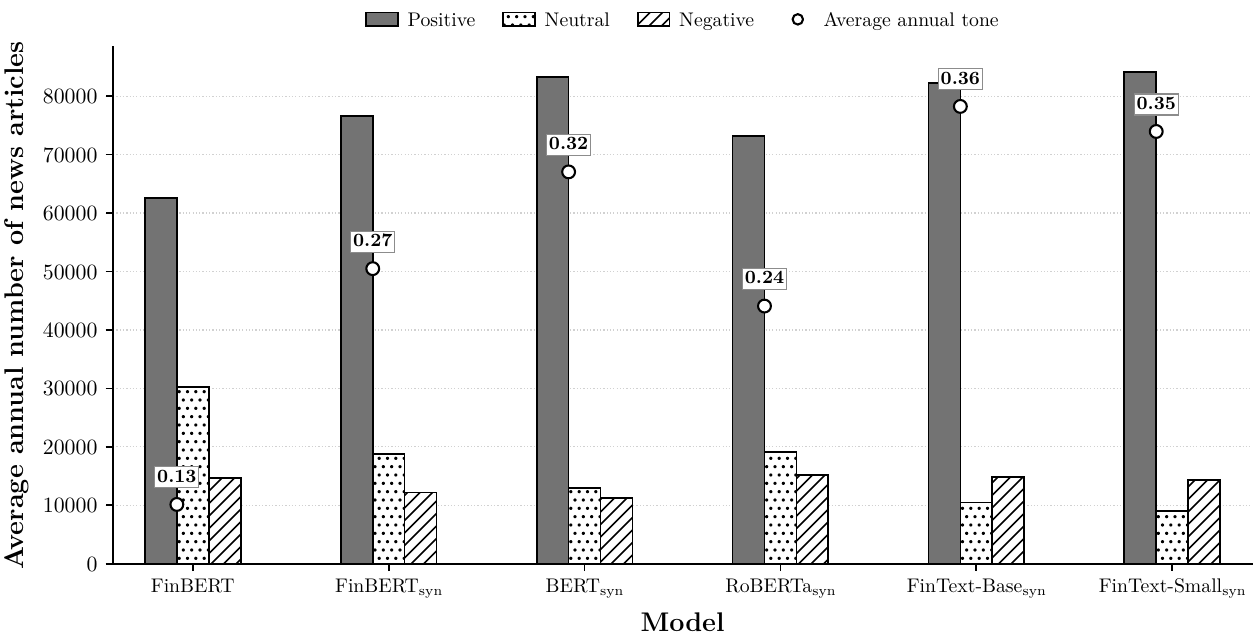}
\caption{Average annual number of positive, neutral, and negative news articles and average yearly tone across sentiment classifiers}
\label{fig:avg_yearly_news_tone_models}

\vspace{0.2cm}
\begin{minipage}{1\textwidth}
\footnotesize
\textit{Notes:} This figure reports the average annual number of news articles classified as positive, neutral, or negative across sentiment classifiers. News articles are categorized by their article-level tone: positive if tone is greater than zero, neutral if tone equals zero, and negative if tone is less than zero. Bars report the average yearly number of articles in each sentiment category, and circle markers report the average yearly tone.
\end{minipage}
\end{figure}

\begin{figure}[H]
\centering

\begin{subfigure}[b]{0.65\textwidth}
\centering
\includegraphics[width=0.8\textwidth]{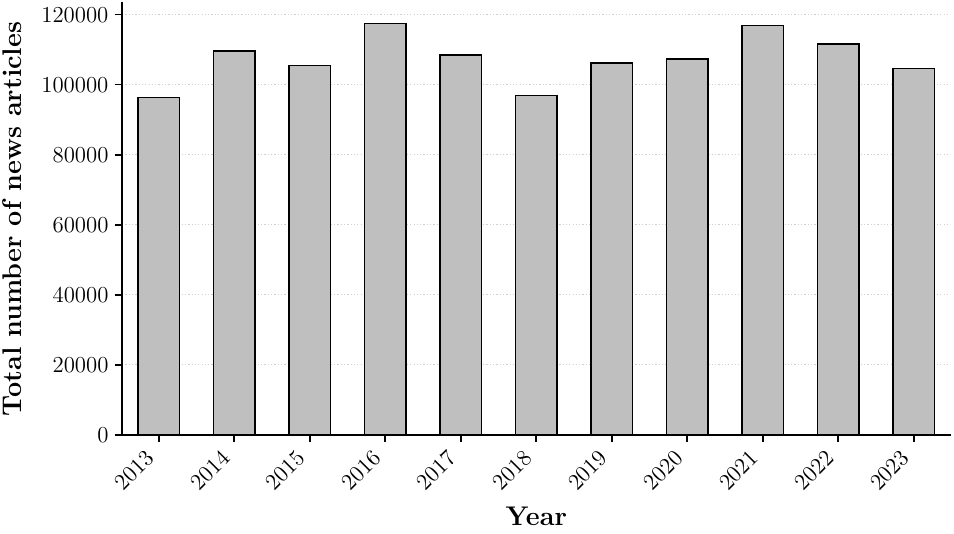}
\caption{Total number of news articles by year}
\label{fig:news_by_year}
\end{subfigure}

\vspace{0.6em}

\begin{subfigure}[b]{0.65\textwidth}
\centering
\includegraphics[width=0.8\textwidth]{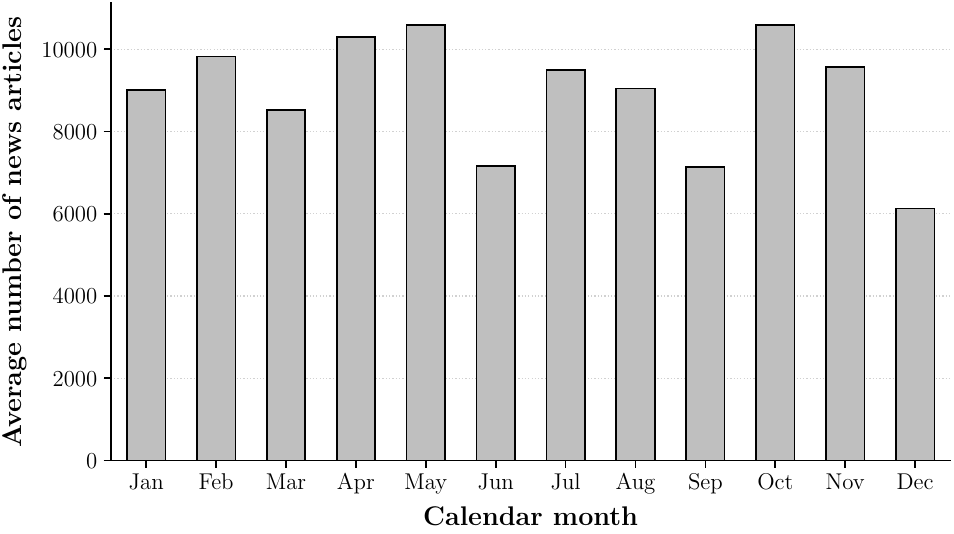}
\caption{Average number of news articles by calendar month}
\label{fig:news_by_month}
\end{subfigure}

\vspace{0.6em}

\begin{subfigure}[b]{0.65\textwidth}
\centering
\includegraphics[width=0.8\textwidth]{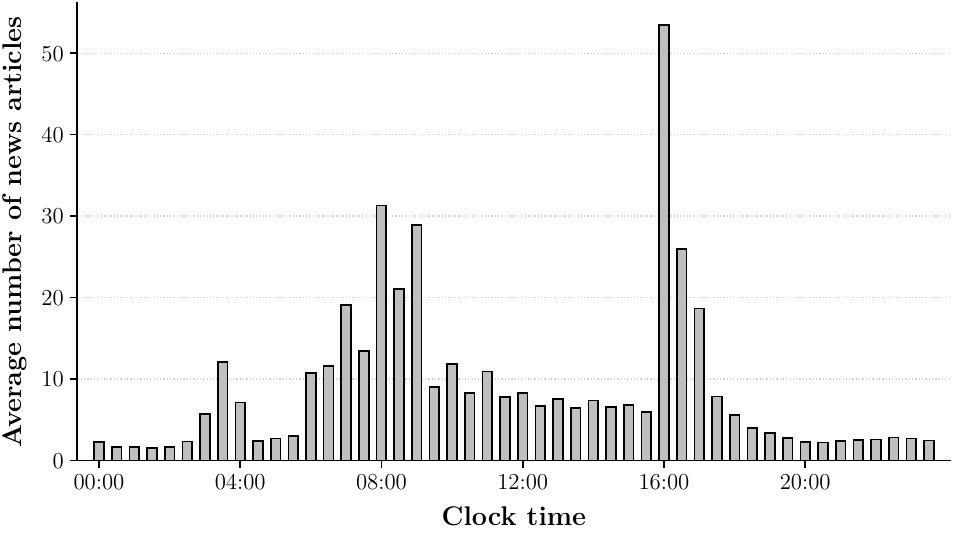}
\caption{Average number of news articles by clock time}
\label{fig:news_by_clocktime}
\end{subfigure}

\vspace*{\fill}
\caption{Distribution of Dow Jones news articles over time}
\label{fig:news_distribution}

\vspace{0.2cm}
\begin{minipage}{1\textwidth}
\footnotesize
\textit{Notes:} This figure describes the time-series and intraday distribution of the news sample. Panel (a) reports the total number of news articles by year. Panel (b) reports the average number of news articles by calendar month. Panel (c) reports the average number of news articles by half-hour clock-time interval.
\end{minipage}
\end{figure}

\Cref{fig:avg_yearly_news_tone_models} shows that the sentiment classifiers differ in their article-level tone distributions. FinBERT produces the most conservative average yearly tone, whereas several encoders classify a larger share of articles as positive. These differences imply that the return tests are not mechanically driven by identical sentiment classifications across models. Moreover, \Cref{fig:news_distribution} shows that the news sample has broad coverage from 2013 to 2023, with yearly news counts remaining relatively stable and no single year dominating the sample. The monthly distribution shows moderate seasonality, while the clock-time distribution indicates strong intraday clustering around market-relevant disclosure periods, especially during the trading day and near the market close. 

\Cref{tab:news_tone_quintile_ew_vw_other_models} reports the portfolio-performance evidence for alternative encoders. Across BERT, RoBERTa, FinText-Small, and FinText-Base, equal-weighted portfolios sorted on firm-level news tone display a clear return spread between the highest- and lowest-tone quintiles. The long--short equal-weighted returns are large and statistically significant for all four models, and the corresponding factor-adjusted alphas remain positive and significant across the one-, three-, four-, and five-factor specifications. By contrast, the value-weighted high-minus-low spreads are positive but not
statistically significant across the alternative encoders. The news-based validation evidence is therefore concentrated in the equal-weighted specifications.

\clearpage
\vspace*{\fill}

\vspace*{\fill}
\clearpage

\clearpage
\vspace*{\fill}

\vspace*{\fill}
\clearpage
\vspace*{\fill}

\begin{table}[!htbp]
\centering
\caption{News-Tone Portfolio Performance: Alternative Models}
\label{tab:news_tone_quintile_ew_vw_other_models}
\begin{threeparttable}
\scriptsize
\setlength{\tabcolsep}{4pt}
\renewcommand{\arraystretch}{0.95}
\def\sym#1{\ifmmode^{#1}\else$^{#1}$\fi}

\begin{tabular*}{\linewidth}{@{\extracolsep{\fill}}lcccccccc@{}}
\toprule
& \multicolumn{2}{c}{BERT$_{\mathrm{syn}}$}
& \multicolumn{2}{c}{RoBERTa$_{\mathrm{syn}}$}
& \multicolumn{2}{c}{FinText-Small$_{\mathrm{syn}}$}
& \multicolumn{2}{c}{FinText-Base$_{\mathrm{syn}}$} \\
\cmidrule(lr){2-3}\cmidrule(lr){4-5}
\cmidrule(lr){6-7}\cmidrule(lr){8-9}
& EW & VW & EW & VW & EW & VW & EW & VW \\
\midrule

\multicolumn{9}{l}{\textit{Panel A: Quintile portfolio returns}} \\

Q1: Low tone
& -10.76\% & 4.86\%
& -14.44\% \sym{*} & 1.40\%
& -6.91\% & 4.80\%
& -11.99\% & 4.26\% \\
& (-1.45) & (0.63)
& (-1.93) & (0.19)
& (-0.93) & (0.63)
& (-1.60) & (0.57) \\

Q2
& 16.37\% \sym{**} & 15.73\% \sym{***}
& 19.77\% \sym{***} & 10.70\%
& 15.23\% \sym{**} & 17.88\% \sym{***}
& 15.99\% \sym{**} & 16.13\% \sym{***} \\
& (2.22) & (2.60)
& (2.70) & (1.63)
& (2.12) & (3.00)
& (2.25) & (2.63) \\

Q3
& 37.63\% \sym{***} & 16.29\% \sym{***}
& 31.83\% \sym{***} & 16.90\% \sym{***}
& 34.76\% \sym{***} & 14.29\% \sym{**}
& 36.40\% \sym{***} & 13.42\% \sym{**} \\
& (5.13) & (2.95)
& (4.46) & (2.91)
& (4.64) & (2.58)
& (4.84) & (2.35) \\

Q4
& 41.21\% \sym{***} & 15.88\% \sym{***}
& 47.38\% \sym{***} & 15.10\% \sym{***}
& 42.04\% \sym{***} & 15.13\% \sym{***}
& 43.07\% \sym{***} & 14.06\% \sym{***} \\
& (5.63) & (2.99)
& (6.20) & (2.76)
& (5.80) & (2.87)
& (6.00) & (2.71) \\

Q5: High tone
& 32.39\% \sym{***} & 9.75\%
& 32.31\% \sym{***} & 11.73\% \sym{*}
& 31.83\% \sym{***} & 11.33\% \sym{*}
& 33.40\% \sym{***} & 14.78\% \sym{**} \\
& (4.91) & (1.46)
& (4.89) & (1.67)
& (4.81) & (1.66)
& (5.03) & (2.04) \\

\addlinespace[0.3em]
\multicolumn{9}{l}{\textit{Panel B: High-minus-low portfolio performance}} \\

H--L return
& 43.16\% \sym{***} & 4.88\%
& 46.75\% \sym{***} & 10.33\%
& 38.73\% \sym{***} & 6.53\%
& 45.39\% \sym{***} & 10.52\% \\
& (9.33) & (0.61)
& (9.94) & (1.31)
& (8.50) & (0.82)
& (9.67) & (1.33) \\

Sharpe ratio
& 2.8864 & 0.1864
& 3.1592 & 0.3803
& 2.5615 & 0.2426
& 3.0119 & 0.3871 \\

\addlinespace[0.2em]
CAPM alpha
& 43.44\% \sym{***} & 4.78\%
& 47.12\% \sym{***} & 10.75\%
& 39.23\% \sym{***} & 6.84\%
& 45.25\% \sym{***} & 10.32\% \\
& (9.31) & (0.59)
& (10.05) & (1.33)
& (8.62) & (0.85)
& (9.67) & (1.26) \\

FF3 alpha
& 43.15\% \sym{***} & 4.65\%
& 46.74\% \sym{***} & 10.53\%
& 39.17\% \sym{***} & 6.94\%
& 45.04\% \sym{***} & 10.32\% \\
& (9.38) & (0.57)
& (10.13) & (1.29)
& (8.65) & (0.85)
& (9.73) & (1.25) \\

FF4 alpha
& 43.04\% \sym{***} & 4.56\%
& 46.59\% \sym{***} & 10.45\%
& 39.03\% \sym{***} & 6.92\%
& 44.86\% \sym{***} & 10.26\% \\
& (9.33) & (0.56)
& (10.08) & (1.29)
& (8.62) & (0.85)
& (9.67) & (1.24) \\

FF5 alpha
& 42.71\% \sym{***} & 3.58\%
& 46.34\% \sym{***} & 9.38\%
& 38.73\% \sym{***} & 5.91\%
& 44.48\% \sym{***} & 9.34\% \\
& (9.27) & (0.44)
& (10.08) & (1.14)
& (8.54) & (0.72)
& (9.60) & (1.11) \\

FF5 $R^2$
& 1.00\% & 1.44\%
& 2.10\% & 1.15\%
& 0.45\% & 1.19\%
& 0.86\% & 0.81\% \\

\bottomrule
\end{tabular*}

\begin{tablenotes}[flushleft]
\footnotesize
\item \textit{Notes:} This table reports the performance of equal-weighted (EW) and value-weighted (VW) quintile portfolios sorted each trading day on firm-level news tone. Panel A reports annualized quintile returns. Q1 contains stocks with the lowest news tone and Q5 contains stocks with the highest news tone. Panel B reports the performance of the high-minus-low portfolio, which buys Q5 and shorts Q1, including annualized returns, Sharpe ratios, and annualized factor-adjusted alphas from the one-, three-, four-, five-factor models, and the $R^2$ from the five-factor regression. Returns and alphas are annualized by multiplying daily estimates by 252. Parentheses report Newey--West $t$-statistics with four lags. \sym{*}, \sym{**}, and \sym{***} denote statistical significance at the 10\%, 5\%, and 1\% levels, respectively.
\end{tablenotes}
\end{threeparttable}
\end{table}
\vspace*{\fill}
\clearpage

\newpage

\section{Potential Categories of Synthetic Data}\label{app:potentialcategories}
This appendix reports the construction of the additional synthetic datasets used in 
\Cref{sec:potentialcategories}. These tasks extend the generation framework beyond financial sentiment to ESG classification, emotion categorization, forward-looking statement detection, and overconfidence identification. \Cref{tab:synthetic-panel-a2} reports the model-agreement distribution in the synthetic fine-tuning data before filtering \textit{unmatched} observations. The matched rate is 82.86\% for forward-looking statements, 92.71\% for ESG4, 86.92\% for ESG11, 81.68\% for emotion, and 84.98\% for overconfidence. The lower matched rates for forward-looking statements and emotion indicate less frequent cross-model consensus in these tasks. The table also shows that the matched samples retain broad coverage across classes, although the resulting class distributions are not mechanically balanced.

\Cref{tab:all_tasks_benchmark_counts_agreement} reports the human-labeled synthetic test samples for the same tasks. For each task, the table separates observations initially classified as \textit{matched} from those classified as \textit{unmatched} by the GLLM taggers. Human agreement rates are consistently higher in the \textit{matched} samples than in the \textit{unmatched} samples: 78.98\% versus 66.11\% for forward-looking statements, 83.25\% versus 70.79\% for ESG4, 93.42\% versus 80.63\% for ESG11, 83.93\% versus 64.23\% for emotion, and 82.22\% versus 73.33\% for overconfidence. This pattern is consistent with cross-model agreement identifying sentences
that are less ambiguous for human annotators.
\begin{table}[!htbp]
\centering
\caption{Synthetic Fine-Tuning Data: Model-Agreement Distribution for Other Categories}
\label{tab:synthetic-panel-a2}
\begin{threeparttable}
\scriptsize
\setlength{\tabcolsep}{8pt}
\renewcommand{\arraystretch}{1.05}

\begin{tabular*}{0.82\linewidth}{@{\extracolsep{\fill}}lrr@{}}
\toprule
Model-agreement outcome & Observations & Percent \\
\midrule

\multicolumn{3}{l}{\textit{Panel A: Forward-looking statements}}\\
Matched: Specific FLS      & 2,552 & 30.33 \\
Matched: Non-specific FLS  & 2,472 & 29.38 \\
Matched: Not FLS           & 1,949 & 23.16 \\
Matched subtotal           & 6,973 & 82.86 \\
Unmatched                  & 1,442 & 17.14 \\

\addlinespace[0.4em]
\multicolumn{3}{l}{\textit{Panel B: ESG4}} \\
Matched: Environmental & 2,348 & 20.50 \\
Matched: Social        & 2,479 & 21.64 \\
Matched: Governance    & 2,162 & 18.87 \\
Matched: Non-ESG       & 3,632 & 31.70 \\
Matched subtotal       & 10,621 & 92.71 \\
Unmatched              & 835 & 7.29 \\

\addlinespace[0.4em]
\multicolumn{3}{l}{\textit{Panel C: ESG11}}\\
Matched: Climate Change               & 2,882 & 6.87 \\
Matched: Corporate Behavior           & 2,101 & 5.01 \\
Matched: Corporate Governance         & 3,399 & 8.10 \\
Matched: Environmental Opportunities  & 3,407 & 8.12 \\
Matched: Human Capital                & 3,891 & 9.28 \\
Matched: Natural Capital              & 2,950 & 7.03 \\
Matched: Non-ESG                      & 6,609 & 15.76 \\
Matched: Pollution and Waste          & 2,953 & 7.04 \\
Matched: Product Liability            & 3,542 & 8.45 \\
Matched: Social Opportunities         & 2,652 & 6.32 \\
Matched: Stakeholder Opposition       & 2,070 & 4.94 \\
Matched subtotal                      & 36,456 & 86.92 \\
Unmatched                             & 5,485 & 13.08 \\

\addlinespace[0.4em]
\multicolumn{3}{l}{\textit{Panel D: Emotion}} \\
Matched: Anger        & 2,192 & 7.56 \\
Matched: Anticipation & 3,493 & 12.04 \\
Matched: Disgust      & 2,417 & 8.33 \\
Matched: Fear         & 3,500 & 12.06 \\
Matched: Joy          & 3,342 & 11.52 \\
Matched: Sadness      & 2,901 & 10.00 \\
Matched: Surprise     & 2,472 & 8.52 \\
Matched: Trust        & 3,381 & 11.65 \\
Matched subtotal      & 23,698 & 81.68 \\
Unmatched             & 5,315 & 18.32 \\

\addlinespace[0.4em]
\multicolumn{3}{l}{\textit{Panel E: Overconfidence}}\\
Matched: Overconfidence     & 2,052 & 29.08 \\
Matched: Non-overconfidence & 3,944 & 55.90 \\
Matched subtotal            & 5,996 & 84.98 \\
Unmatched                   & 1,060 & 15.02 \\

\bottomrule
\end{tabular*}

\begin{tablenotes}[flushleft]
\footnotesize
\item \textit{Notes:} This table reports the model-agreement distribution in the synthetic fine-tuning data for the forward-looking-statement, ESG4, ESG11, emotion,
and overconfidence classification tasks. \textit{Matched} observations are sentences for which all three independent taggers assign the same valid task label.
\textit{Unmatched} observations are all remaining cases.
\end{tablenotes}

\end{threeparttable}
\end{table}

\begin{table}[p]
\centering
\begin{threeparttable}
\caption{Human-labeled Synthetic Test Sample for Other Categories}
\label{tab:all_tasks_benchmark_counts_agreement}
\setlength{\tabcolsep}{6pt}
\renewcommand{\arraystretch}{1.05}

{\scriptsize
\begin{tabular}{llcccc}
\toprule
& & \multicolumn{2}{c}{Matched} & \multicolumn{2}{c}{Unmatched} \\
\cmidrule(lr){3-4}\cmidrule(lr){5-6}
Task & Final human label
& Count (\%) & Agreement (\%)
& Count (\%) & Agreement (\%) \\
\midrule

\multirow{4}{*}{FLS}
& Specific FLS     & 22 (36.67) & 85.16 & 21 (46.67) & 70.11 \\
& Non-specific FLS & 20 (33.33) & 79.79 &  8 (17.78) & 64.06 \\
& Not FLS          & 18 (30.00) & 70.52 & 16 (35.56) & 61.89 \\
& Total            & 60        & 78.98 & 45         & 66.11 \\
\midrule

\multirow{5}{*}{ESG4}
& Environmental & 21 (26.25) & 86.67 &  3 (3.75)  & 13.33 \\
& Social        & 21 (26.25) & 80.00 & 13 (16.25) & 60.26 \\
& Governance    & 20 (25.00) & 81.00 & 16 (20.00) & 68.75 \\
& Non-ESG       & 18 (22.50) & 85.56 & 48 (60.00) & 77.92 \\
& Total         & 80        & 83.25 & 80         & 70.79 \\
\midrule

\multirow{12}{*}{ESG11}
& Climate Change              & 20 (8.23)  & 97.50 & 54 (9.28)  & 86.42 \\
& Corporate Behavior          & 21 (8.64)  & 95.24 & 63 (10.82) & 74.60 \\
& Corporate Governance        & 22 (9.05)  & 93.18 & 50 (8.59)  & 66.67 \\
& Environmental Opportunities & 24 (9.88)  & 87.50 & 34 (5.84)  & 76.23 \\
& Human Capital               & 26 (10.70) & 92.95 & 39 (6.70)  & 78.63 \\
& Natural Capital             & 26 (10.70) & 98.72 & 40 (6.87)  & 81.46 \\
& Non-ESG                     & 17 (7.00)  & 91.18 & 56 (9.62)  & 79.17 \\
& Pollution and Waste         & 23 (9.47)  & 95.65 & 47 (8.08)  & 85.46 \\
& Product Liability           & 24 (9.88)  & 93.75 & 92 (15.81) & 92.12 \\
& Social Opportunities        & 19 (7.82)  & 92.11 & 30 (5.15)  & 66.67 \\
& Stakeholder Opposition      & 21 (8.64)  & 88.89 & 77 (13.23) & 82.90 \\
& Total                       & 243        & 93.42 & 582        & 80.63 \\
\midrule

\multirow{9}{*}{Emotion}
& Anger        & 20 (12.50) & 76.25 & 23 (7.19)  & 45.00 \\
& Anticipation & 17 (10.62) & 83.82 & 77 (24.06) & 74.98 \\
& Disgust      & 17 (10.62) & 89.22 & 25 (7.81)  & 59.93 \\
& Fear         & 23 (14.38) & 80.43 & 59 (18.44) & 66.75 \\
& Joy          & 25 (15.62) & 83.13 & 36 (11.25) & 65.00 \\
& Sadness      & 18 (11.25) & 94.26 & 39 (12.19) & 64.49 \\
& Surprise     & 21 (13.12) & 88.97 & 33 (10.31) & 64.75 \\
& Trust        & 19 (11.88) & 77.28 & 28 (8.75)  & 47.02 \\
& Total        & 160        & 83.93 & 320        & 64.23 \\
\midrule

\multirow{3}{*}{Overconfidence}
& Overconfidence     & 16 (40.00) & 72.92 &  4 (20.00) & 58.33 \\
& Non-overconfidence & 24 (60.00) & 88.43 & 16 (80.00) & 77.08 \\
& Total              & 40        & 82.22 & 20         & 73.33 \\
\bottomrule
\end{tabular}
}

\begin{tablenotes}[flushleft]\footnotesize
\item \textit{Notes:} This table reports the human-labeled synthetic test samples for the forward-looking-statement, ESG4, ESG11, emotion, and overconfidence classification tasks. \textit{Matched} observations are sentences for which all independent taggers assign the same valid task-specific label. \textit{Unmatched} observations are all remaining cases. The final human label is used as the test label for model evaluation. For each sentence, the human agreement rate is the proportion of individual human annotations that coincide with the final human label. The reported agreement rate is the equally weighted average of these sentence-level rates within the corresponding subgroup. Values in parentheses report percentages within each model-agreement group.
\end{tablenotes}

\end{threeparttable}
\end{table}

\newpage

\section{Alternative Encoders in Additional Synthetic Tasks}
\label{app:alternative-encoders-additional-tasks}
This appendix examines whether the classification evidence reported in \Cref{sec:potentialcategories} depends on the FinBERT backbone. For each additional textual-analysis task, we fine-tune BERT, RoBERTa, FinText-Base, and FinText-Small on the same task-specific consensus-labeled synthetic data used to fine-tune FinBERT$_{\mathrm{syn}}$ in the main analysis. We then evaluate each classifier on the corresponding full human-labeled synthetic test sample, combining matched and unmatched observations. Holding the task-specific training and evaluation samples fixed allows the comparison to isolate variation associated with the pretrained encoder.

\cref{tab:alternative-encoders-additional-tasks} shows that the results for forward-looking statements and ESG4 are not specific to the FinBERT backbone. For forward-looking statements, accuracy across the four alternative encoders ranges from 76.19\% to 80.95\%, with macro-$F_1$ ranging from 76.92\% to 81.59\%. For ESG4, accuracy ranges from 78.75\% to 80.63\%, while macro-$F_1$ ranges from 74.82\% to 77.65\%. These estimates are close to the performance of FinBERT$_{\mathrm{syn}}$ reported in the main analysis and remain above the corresponding task-specific FinBERT benchmarks trained on manually labeled financial text. The evidence therefore suggests that the relatively strong performance in these two tasks is not driven by the choice of FinBERT as the pretrained encoder.

For ESG11, emotion, and overconfidence, no comparable classifiers trained on human-labeled financial data are available, so the interpretation is necessarily more limited. Performance is relatively stable across alternative synthetic-fine-tuned encoders for ESG11, with accuracy around 74--75\% and macro-$F_1$ around 73--74\%, while greater cross-encoder variation appears for emotion and overconfidence. These results show that the corresponding synthetic training data contain task-specific classification signal that can be learned by multiple pretrained encoder architectures. Taken together, the alternative-encoder results support the robustness of the synthetic-data framework across model backbones, while the ESG11, emotion, and overconfidence results should remain interpreted as classification-based feasibility evidence rather than as comparisons between synthetic and human-labeled supervision.

\begin{table}[!htbp]
\centering
\caption{Classification Performance of Alternative Encoders in Additional Synthetic Tasks}
\label{tab:alternative-encoders-additional-tasks}
\begin{threeparttable}
\footnotesize
\setlength{\tabcolsep}{7pt}
\renewcommand{\arraystretch}{1.03}

\begin{tabular*}{\linewidth}{@{\extracolsep{\fill}}lcccc@{}}
\toprule
Model & Accuracy & Precision & Recall & $F_1$ \\
\midrule

\multicolumn{5}{l}{\textit{Panel A: Forward-looking statements}} \\
BERT$_{\mathrm{syn}}$
& 80.95 & 81.77 & 81.81 & 81.59 \\
RoBERTa$_{\mathrm{syn}}$
& 79.05 & 80.61 & 79.23 & 79.81 \\
FinText-Base$_{\mathrm{syn}}$
& 80.00 & 80.45 & 80.41 & 80.36 \\
FinText-Small$_{\mathrm{syn}}$
& 76.19 & 76.85 & 77.73 & 76.92 \\

\addlinespace[0.3em]
\multicolumn{5}{l}{\textit{Panel B: ESG4}} \\
BERT$_{\mathrm{syn}}$
& 78.75 & 76.60 & 74.83 & 74.82 \\
RoBERTa$_{\mathrm{syn}}$
& 79.38 & 77.85 & 75.84 & 76.24 \\
FinText-Base$_{\mathrm{syn}}$
& 80.63 & 80.48 & 76.60 & 77.65 \\
FinText-Small$_{\mathrm{syn}}$
& 80.00 & 80.77 & 75.91 & 76.90 \\

\addlinespace[0.3em]
\multicolumn{5}{l}{\textit{Panel C: ESG11}} \\
BERT$_{\mathrm{syn}}$
& 75.03 & 76.99 & 74.86 & 74.17 \\
RoBERTa$_{\mathrm{syn}}$
& 75.39 & 76.06 & 74.82 & 74.29 \\
FinText-Base$_{\mathrm{syn}}$
& 74.91 & 77.23 & 74.70 & 73.92 \\
FinText-Small$_{\mathrm{syn}}$
& 74.18 & 75.64 & 73.89 & 73.04 \\

\addlinespace[0.3em]
\multicolumn{5}{l}{\textit{Panel D: Emotion}} \\
BERT$_{\mathrm{syn}}$
& 66.88 & 67.55 & 67.51 & 66.89 \\
RoBERTa$_{\mathrm{syn}}$
& 69.17 & 70.20 & 69.58 & 69.00 \\
FinText-Base$_{\mathrm{syn}}$
& 65.42 & 66.61 & 65.99 & 65.35 \\
FinText-Small$_{\mathrm{syn}}$
& 63.54 & 64.95 & 65.11 & 63.76 \\

\addlinespace[0.3em]
\multicolumn{5}{l}{\textit{Panel E: Overconfidence}} \\
BERT$_{\mathrm{syn}}$
& 70.00 & 70.00 & 72.50 & 69.14 \\
RoBERTa$_{\mathrm{syn}}$
& 73.33 & 72.32 & 75.00 & 72.22 \\
FinText-Base$_{\mathrm{syn}}$
& 78.33 & 76.29 & 78.75 & 76.89 \\
FinText-Small$_{\mathrm{syn}}$
& 71.67 & 70.20 & 72.50 & 70.27 \\

\bottomrule
\end{tabular*}

\begin{tablenotes}[flushleft]
\footnotesize
\item \textit{Notes:} This table reports classification performance for alternative encoder models fine-tuned on task-specific consensus-labeled synthetic data. Models are evaluated on the full human-labeled synthetic test sample for each task, combining matched and unmatched observations. All entries are reported in percent. Accuracy is the share of correctly classified observations. Precision, recall, and $F_1$ are macro-averaged across the task-specific classes. BERT$_{\mathrm{syn}}$, RoBERTa$_{\mathrm{syn}}$, FinText-Base$_{\mathrm{syn}}$, and FinText-Small$_{\mathrm{syn}}$ denote classifiers initialized from the corresponding pretrained encoder and fine-tuned on the same task-specific synthetic supervision used to fine-tune FinBERT$_{\mathrm{syn}}$ in the main analysis.
\end{tablenotes}

\end{threeparttable}
\end{table}

\ifinternetappendix
\clearpage
\begingroup
\setstretch{1}
\thispagestyle{empty}
\clearpage
\setcounter{page}{1}
\phantomsection
\pdfbookmark[0]{Internet Appendix}{internet-appendix-cover}
\begin{center}
\vspace*{0.27\textheight}
{\Large\setstretch{1.25}%
When Labels Are Scarce:\\[0.3em]
Synthetic Supervision for Financial Text Analysis\par}
\vspace{1.2cm}
{\Large INTERNET APPENDIX\par}
\vspace{2.3cm}
{\large December 2026\par}
\end{center}
\endgroup
\clearpage

\begingroup
\setcounter{section}{0}
\setcounter{table}{0}
\renewcommand{\thesection}{IA}
\renewcommand{\thesubsection}{IA.\arabic{subsection}}
\renewcommand{\thesubsubsection}{\thesubsection.\arabic{subsubsection}}
\renewcommand{\thetable}{IA\arabic{table}}
\renewcommand{\theHsection}{IA.\arabic{section}}
\renewcommand{\theHsubsection}{\theHsection.\arabic{subsection}}
\renewcommand{\theHsubsubsection}{\theHsubsection.\arabic{subsubsection}}
\renewcommand{\theHtable}{IA.\arabic{table}}
\widowpenalty=10000
\clubpenalty=10000

\makeatletter
\renewcommand{\section}{\@startsection{section}{1}{\z@}%
  {-3.5ex \@plus -1ex \@minus -.2ex}%
  {2.3ex \@plus .2ex}%
  {\normalfont\large\bfseries\raggedright}}
\renewcommand{\subsection}{\@startsection{subsection}{2}{\z@}%
  {-3.25ex \@plus -1ex \@minus -.2ex}%
  {1.5ex \@plus .2ex}%
  {\normalfont\large\bfseries\raggedright}}
\renewcommand{\@seccntformat}[1]{%
  \ifcsname ia@prefix@#1\endcsname
    \csname ia@prefix@#1\endcsname
  \else
    \csname the#1\endcsname\quad
  \fi}
\newcommand{\ia@prefix@section}{\thesection:\quad}
\makeatother

\section{Prompt Design and Full Generation and Tagging Prompts}
\label{ia:prompts}

\subsection{Prompt Design}
\label{ia:prompt-design}
This Internet Appendix documents the prompt-engineering procedure used in the paper's generate--tag--consensus framework. The same prompt structure is used across all six classification tasks. In the generation stage, temperature is set to one to elicit diverse finance-domain sentences. In the tagging stage, temperature is set to zero to obtain relatively deterministic labels. Setting the tagging temperature to zero reduces stochastic variation in annotation by generative large language models (GLLMs), although it does not guarantee identical outputs across repeated API calls or model implementations. The reproducibility of downstream measurement comes from applying a fixed fine-tuned checkpoint under a fixed inference procedure, rather than repeatedly querying a generative model.

The generation and tagging prompts specify the model's role, the relevant financial domain, the target construct and admissible labels, the required output format, and explicit constraints on model responses. The generation prompts establish a domain-expert perspective covering finance, accounting, banking, business, management, marketing, and economics. Document-style framing is used so that generated observations resemble sentences appearing in financial disclosures and related financial communication. The prompts specify the number of sentences to be generated for each target category, impose a common numbering convention, and instruct the models to omit specific names, identifiable events, and dates. The prompts request only the synthetic sentences, without explanations, headings, introductory statements, or other supplementary text. These instructions define the domain, task, and output format while limiting extraneous variation and facilitating systematic processing of generated observations.

The tagging prompts retain the same financial-domain expert perspective and specify the target construct and its admissible label space. Each input sentence must receive a single numbered label, with no explanations or additional commentary. Taggers may return \texttt{None} when an appropriate label cannot be assigned, rather than being required to force every observation into a predefined category. Across all six tasks, both the generation and tagging prompts assign
the model a financial-domain expert role and request numbered outputs without additional commentary. The generation prompts also instruct the model to omit identifying details. The target construct, label set, and number of sentences requested per label vary by task.

\cref{tab:ia-prompt-tasks-labels} reports the label space for each task, from binary overconfidence classification to the eleven-category ESG taxonomy. The prompts define Specific FLS as concerning the focal company's future and Non-specific FLS as covering generic forward-looking language, such as market trends. They define Not FLS as covering statements that do not concern the focal company's future. The latter two definitions can therefore overlap for statements about general future conditions. ESG4 groups observations into Environmental, Social, Governance, and Non-ESG categories, while ESG11 applies the corresponding finer eleven-category ESG taxonomy. The emotion task uses Anger, Anticipation, Disgust, Fear, Joy, Sadness, Surprise, and Trust. Overconfidence refers to inflated assessments of ability, decisions, or potential outcomes, often accompanied by underestimation of risk; Non-overconfidence denotes the complementary class.

\cref{ia:full-prompts} reports the generation and tagging instructions, including the task definitions and admissible labels. The displayed prompts include minor corrections to typography and punctuation. \cref{tab:ia-consensus-examples} in \cref{ia:examples} gives examples of the generated sentences and their consensus labels.

\clearpage
\vspace*{\fill}
\begin{table}[H]
\centering
\caption{Prompt Tasks and Label Sets}
\label{tab:ia-prompt-tasks-labels}
\footnotesize
\begin{threeparttable}
\begin{tabularx}{\linewidth}{@{}l>{\raggedright\arraybackslash}X@{}}
\toprule
Task & Labels \\
\midrule
Sentiment
& Positive; Negative; Neutral. \\

Forward-looking Statements
& Specific FLS; Non-specific FLS; Not FLS. \\

ESG4
& Environmental; Social; Governance; Non-ESG. \\

ESG11
& Climate Change; Corporate Behavior; Corporate Governance; Environmental Opportunities; Human Capital; Natural Capital;  Non-ESG; Pollution and Waste; Product Liability; Social Opportunities; Stakeholder Opposition. \\

Emotion
& Anger; Anticipation; Disgust; Fear; Joy; Sadness; Surprise; Trust. \\

Overconfidence
& Overconfidence; Non-overconfidence. \\
\bottomrule
\end{tabularx}
\end{threeparttable}
\begin{tablenotes}[flushleft]
\footnotesize
\item \textit{Notes:} This table reports the classification tasks and corresponding label sets used in the generation and tagging prompts. ESG4 and ESG11 denote the four-category and eleven-category ESG classification tasks, respectively. FLS denotes forward-looking statement.
\end{tablenotes}
\end{table}
\vspace*{\fill}

\clearpage

\FloatBarrier
\subsection{Full Generation and Tagging Prompts}
\label{ia:full-prompts}

\Needspace{9\baselineskip}
\subsubsection{Sentiment}
\label{ia:prompts-sentiment}

\Needspace{5\baselineskip}
\noindent\textbf{Generation Prompt}
\begin{quote}
\small
\setstretch{1.05}
You are an expert with extensive experience in various fields of finance, accounting, banking, business, management, marketing, and economics. Create a list of 15 sentences on these fields. The sentences should be structured according to the conventional formats used in news articles, financial reports, audit reports, financial analyst reports, ESG and CSR reports, market research reports, business plans, economic analysis reports, transcripts of conference calls, books, and other documents and reports relevant to these fields. Explore various sentence structures in your response. For example, transitional phrases may be utilized at the beginning of sentences to reflect the continuation and flow typical in mid-discussion segments of these documents. Create an equal number of sentences depicting positive, negative, and neutral sentiments, with 5 examples of each sentiment. The sentences must not contain any specific historical figures, terms, company names, events, or dates. Each sentence should be numbered (like: 1. \textless{}sentence\textgreater{}), and be on a new line. The output should consist only of the created list of sentences without any extra information like categorization (finance, accounting, banking, business, management, marketing, or economics) or tags (positive, negative, or neutral).
\end{quote}

\Needspace{5\baselineskip}
\noindent\textbf{Tagging Prompt}
\begin{quote}
\small
\setstretch{1.05}
You are an expert with extensive experience in various fields of finance, accounting, banking, business, management, marketing, and economics. You will be provided with different sentences. Read these sentences as an expert in these fields and tag them according to the sentiments as either ‘Positive’, ‘Negative’, or ‘Neutral’ sentiments. The chosen tag should reflect the specific understanding and perspective of someone from the fields of finance, accounting, banking, business, management, marketing, and economics, which could contrast with the views held by the general public. Avoid generating false or misleading tags. If you cannot generate an accurate tag, label it as ‘None’. Generate only the tags as outputs with the corresponding sentence number (like: 1. \textless{}tag\textgreater{}). Each output should be on a new line.
Input:
\end{quote}

\Needspace{9\baselineskip}
\subsubsection{Forward-Looking Statements}
\label{ia:prompts-fls}

\Needspace{5\baselineskip}
\noindent\textbf{Generation Prompt}
\begin{quote}
\small
\setstretch{1.05}
You are an expert with extensive experience in various fields of finance, accounting, banking, business, management, marketing, and economics. Create a list of 15 sentences on these fields. The sentences should be structured according to the conventional formats used in news articles, financial reports, audit reports,financial analyst reports, ESG and CSR reports, market research reports, business plans, economic analysis reports, transcripts of conference calls, books, and other documents and reports relevant to these fields. Explore various sentence structures in your response. For example, transitional phrases may be utilized at the beginning of sentences to reflect the continuation and flow typical in mid-discussion segments of these documents. Create an equal number of sentences depicting ‘Specific FLS’ (which are sentences that concern the future of the company, like plans or prospects), ‘Non-specific FLS’ (which are sentences that concern the future in general or are common to any company, like cautionary remarks, risk disclosures, or market trends), and ‘Not FLS’ (which are sentences that do not concern the future of the company), with 5 examples of each. The sentences must not contain any specific historical figures, terms, company names, events, or dates. Each sentence should be numbered (like: 1. \textless{}sentence\textgreater{}), and be on a new line. The output should consist only of the created list of sentences without any extra information like categorization (finance, accounting, banking, business, management, marketing, or economics) or tags (Specific FLS, Non-specific FLS, or Not FLS).
\end{quote}

\Needspace{5\baselineskip}
\noindent\textbf{Tagging Prompt}
\begin{quote}
\small
\setstretch{1.05}
You are an expert with extensive experience in various fields of finance, accounting, banking, business, management, marketing, and economics. You will be provided with different sentences. Read these sentences as an expert in these fields and tag them as either ‘Specific FLS’ (which are sentences that concern the future of the company, like plans or prospects), ‘Non-specific FLS’ (which are sentences that concern the future in general or are common to any company, like cautionary remarks, risk disclosures, or market trends) or ‘Not FLS’ (which are sentences that do not concern the future of the company). The chosen tag should reflect the specific understanding and perspective of someone from the fields of finance, accounting, banking, business, management, marketing, and economics, which could contrast with the views held by the general public. Avoid generating false or misleading tags. If you cannot generate an accurate tag, label it as ‘None’. Generate only the tags as outputs with the corresponding sentence number (like: 1. \textless{}tag\textgreater{}). Each output should be on a new line.
Input:
\end{quote}

\Needspace{9\baselineskip}
\subsubsection{ESG Classification (4 Classes)}
\label{ia:prompts-esg4}

\Needspace{5\baselineskip}
\noindent\textbf{Generation Prompt}
\begin{quote}
\small
\setstretch{1.05}
You are an expert with extensive experience in various fields of finance, accounting, banking, business, management, marketing, and economics. Create a list of 20 sentences on these fields. The sentences should be structured according to the conventional formats used in news articles, financial reports, audit reports, financial analyst reports, ESG and CSR reports, market research reports, business plans, economic analysis reports, transcripts of conference calls, books, and other documents and reports relevant to these fields. Explore various sentence structures in your response. For example, transitional phrases may be utilized at the beginning of sentences to reflect the continuation and flow typical in mid-discussion segments of these
documents. Create an equal number of sentences depicting environmental (which includes climate change, natural capital, pollution and waste, and environmental opportunities), social (which includes human capital, product liability, stakeholder opposition, and social opportunities), governance (which includes corporate governance and corporate behavior), and non-ESG factors, with 5 examples of each factor. The sentences must not contain any specific historical figures, terms, company names, events, or dates. Each sentence should be numbered (like: 1. \textless{}sentence\textgreater{}), and be on a new line. The output should consist only of the created list of sentences without any extra information like categorization (finance, accounting, banking, business, management, marketing, or economics) or tags (environmental, social, governance, or non-ESG).
\end{quote}

\Needspace{5\baselineskip}
\noindent\textbf{Tagging Prompt}
\begin{quote}
\small
\setstretch{1.05}
You are an expert with extensive experience in various fields of finance, accounting, banking, business, management, marketing, and economics. You will be provided with different sentences. Read these sentences as an expert in these fields and tag them according to the ESG factors as either ‘Environmental’ (which includes climate change, natural capital, pollution and waste, and environmental opportunities), ‘Social’ (which includes human capital, product liability, stakeholder opposition, and social opportunities), ‘Governance’ (which includes corporate governance and corporate behavior), or ‘Non-ESG’ factors. The chosen tag should reflect the specific understanding and perspective of someone from the fields of finance, accounting, banking, business, management, marketing, and economics, which could contrast with the views held by the general public. Avoid generating false or misleading tags. If you cannot generate an accurate tag, label it as ‘None’. Generate only the tags as outputs with the corresponding sentence number (like: 1. \textless{}tag\textgreater{}). Each output should be on a new
line.
Input:
\end{quote}

\Needspace{9\baselineskip}
\subsubsection{ESG Classification (11 Classes)}
\label{ia:prompts-esg11}

\Needspace{5\baselineskip}
\noindent\textbf{Generation Prompt}
\begin{quote}
\small
\setstretch{1.05}
You are an expert with extensive experience in various fields of finance, accounting, banking, business, management, marketing, and economics. Create a list of 55 sentences on these fields. The sentences should be structured according to the conventional formats used in news articles, financial reports, audit reports, financial analyst reports, ESG and CSR reports, market research reports, business plans, economic analysis reports, transcripts of conference calls, books, and other documents and reports relevant to these fields. Explore various sentence structures in your response. For example, transitional phrases may be utilized at the beginning of sentences to reflect the continuation and flow typical in mid-discussion segments of these documents. Create an equal number of sentences depicting climate change (which includes carbon emissions, climate change vulnerability, financing environmental impact, and product carbon footprint), natural capital (which includes biodiversity and land use, raw material sourcing, and water stress), pollution and waste (which includes electronic waste, packaging material and waste, and toxic emissions and waste), environmental opportunities (which includes opportunities in clean tech, opportunities in green building, and opportunities in renewable energy), human capital (which includes health and safety, human capital development, labor management, and supply chain labor standards), product liability (which includes chemical safety, consumer financial protection, privacy and data security, product safety and quality, and responsible investment), stakeholder opposition (which includes community relations and controversial sourcing), social opportunities (which includes access to finance, access to health care, and opportunities in nutrition and health), corporate governance (which includes board, pay, ownership and control, and accounting), corporate behavior (which includes business ethics and tax transparency), and non-ESG factors, with 5 examples of each factor. The sentences must not contain any specific historical figures, terms, company names, events, or dates. Each sentence should be numbered (like: 1. \textless{}sentence\textgreater{}), and be on a new line. The output should consist only of the created list of sentences without any extra information like categorization (finance, accounting, banking, business, management, marketing, or economics) or tags (climate change, natural capital, pollution and waste, environmental opportunities, human capital, product liability, stakeholder opposition, social opportunities, corporate governance, corporate behavior, or non-ESG).
\end{quote}

\Needspace{5\baselineskip}
\noindent\textbf{Tagging Prompt}
\begin{quote}
\small
\setstretch{1.05}
You are an expert with extensive experience in various fields of finance, accounting, banking, business, management, marketing, and economics. You will be provided with different sentences. Read these sentences as an expert in these fields and tag them according to the ESG factors as either ‘Climate Change’ (which includes carbon emissions, climate change vulnerability, financing environmental impact, and product carbon footprint), ‘Natural Capital’ (which includes biodiversity and land use, raw material sourcing, and water stress), ‘Pollution and Waste’ (which includes electronic waste, packaging material and waste, and toxic emissions and
waste), ‘Environmental Opportunities’ (which includes opportunities in clean tech, opportunities in green building, and opportunities in renewable energy), ‘Human Capital’ (which includes health and safety, human capital development, labor management, and supply chain labor standards), ‘Product Liability’ (which includes
chemical safety, consumer financial protection, privacy and data security, product safety and quality, and responsible investment), ‘Stakeholder Opposition’ (which includes community relations and controversial sourcing), ‘Social Opportunities’ (which includes access to finance, access to health care, and opportunities
in nutrition and health), ‘Corporate Governance’ (which includes board, pay, ownership and control, and accounting), ‘Corporate Behavior’ (which includes business ethics and tax transparency), or ‘Non-ESG’ factors. The chosen tag should reflect the specific understanding and perspective of someone from the fields of finance,
accounting, banking, business, management, marketing, and economics, which could contrast with the views held by the general public. Avoid generating false or misleading tags. If you cannot generate an accurate tag, label it as ‘None’. Generate only the tags as outputs with the corresponding sentence number (like: 1. \textless{}tag\textgreater{}). Each output should be on a new line.
Input:
\end{quote}

\subsubsection{Emotion}
\label{ia:prompts-emotion}

\Needspace{5\baselineskip}
\noindent\textbf{Generation Prompt}
\begin{quote}
\small
\setstretch{1.05}
You are an expert with extensive experience in various fields of finance, accounting, banking, business, management, marketing, and economics. Create a list of 40 sentences on these fields. The sentences should be structured according to the conventional formats used in news articles, financial reports, audit reports, financial analyst reports, ESG and CSR reports, market research reports, business plans, economic analysis reports, transcripts of conference calls, books, and other documents and reports relevant to these fields. Explore various sentence structures in your response. For example, transitional phrases may be utilized at the beginning of sentences to reflect the continuation and flow typical in mid-discussion segments of these documents. Create an equal number of sentences depicting anger, anticipation, disgust, fear, joy, sadness, surprise, and trust emotions, with 5 examples of each emotion. The sentences must not contain any specific historical figures, terms, company names, events, or dates. Each sentence should be numbered (like: 1. \textless{}sentence\textgreater{}), and be on a new line. The output should consist only of the created list of sentences without any extra information like categorization (finance, accounting, banking, business, management, marketing, or economics) or tags (anger, anticipation, disgust, fear, joy, sadness, surprise, or trust).
\end{quote}

\Needspace{5\baselineskip}
\noindent\textbf{Tagging Prompt}
\begin{quote}
\small
\setstretch{1.05}
You are an expert with extensive experience in various fields of finance, accounting, banking, business, management, marketing, and economics. You will be provided with different sentences. Read these sentences as an expert in these fields and tag them according to the emotions as either ‘Anger’, ‘Anticipation’, ‘Disgust’,
‘Fear’, ‘Joy’, ‘Sadness’, ‘Surprise’, or ‘Trust’ emotions. The chosen tag should reflect the specific understanding and perspective of someone from the fields of finance, accounting, banking, business, management, marketing, and economics, which could contrast with the views held by the general public. Avoid generating false or misleading tags. If you cannot generate an accurate tag, label it as ‘None’. Generate only the tags as outputs with the corresponding sentence number (like: 1. \textless{}tag\textgreater{}). Each output should be on a new line.
Input:
\end{quote}

\Needspace{9\baselineskip}
\subsubsection{Overconfidence}
\label{ia:prompts-overconfidence}

\Needspace{5\baselineskip}
\noindent\textbf{Generation Prompt}
\begin{quote}
\small
\setstretch{1.05}
You are an expert with extensive experience in various fields of finance, accounting, banking, business, management, marketing, and economics. Create a list of 20 sentences on these fields. The sentences should be structured according to the conventional formats used in news articles, financial reports, audit reports,
financial analyst reports, ESG and CSR reports, market research reports, business plans, economic analysis reports, transcripts of conference calls, books, and other documents and reports relevant to these fields. Explore various sentence structures in your response. For example, transitional phrases may be utilized at the
beginning of sentences to reflect the continuation and flow typical in mid-discussion segments of these documents. Create an equal number of sentences depicting overconfidence and non-overconfidence, with 10 examples of each. Overconfidence encompasses various behaviors where individuals, executives, or companies display
inflated self-assessments regarding their abilities, decisions, or potential outcomes, while often underestimating the risks involved. Definitions range from general self-perceptions of superior judgment and abilities to exaggerated beliefs in one’s own truth and superiority over others. This trait significantly
influences decision-making processes and is reflected in risky business behaviors and aggressive corporate actions. The sentences must not contain any specific historical figures, terms, company names, events, or dates. Each sentence should be numbered (like: 1. \textless{}sentence\textgreater{}), and be on a new line. The output should consist only of the created list of sentences without any extra information like categorization (finance, accounting, banking, business, management, marketing, or economics) or tags (overconfidence or non-overconfidence).
\end{quote}

\Needspace{5\baselineskip}
\noindent\textbf{Tagging Prompt}
\begin{quote}
\small
\setstretch{1.05}
You are an expert with extensive experience in various fields of finance, accounting, banking, business, management, marketing, and economics. You will be provided with different sentences. Read these sentences as an expert in these fields and tag them as either ‘Overconfidence’ or ‘Non-overconfidence’. Overconfidence
encompasses various behaviors where individuals, executives, or companies display inflated self-assessments regarding their abilities, decisions, or potential outcomes, while often underestimating the risks involved. Definitions range from general self-perceptions of superior judgment and abilities to exaggerated beliefs in one’s own truth and superiority over others. This trait significantly influences decision-making processes and is reflected in risky business behaviors and aggressive corporate actions. The chosen tag should reflect the specific understanding and perspective of someone from the fields of finance, accounting, banking, business, management, marketing, and economics, which could contrast with the views held by the general public. Avoid generating false or misleading tags. If you cannot generate an accurate tag, label it as ‘None’. Generate only the tags as outputs with the corresponding sentence number (like: 1. \textless{}tag\textgreater{}). Each output should be on a new
line.
Input:
\end{quote}

\FloatBarrier
\Needspace{12\baselineskip}
\subsection{Examples of Consensus-Labeled Synthetic Financial Sentences}
\label{ia:examples}
{\footnotesize
\setlength{\tabcolsep}{1pt}
\setlength{\LTcapwidth}{\linewidth}
\renewcommand{\arraystretch}{0.88}

\begin{longtable}{@{}p{4.6cm}p{\dimexpr\linewidth-4.6cm-2\tabcolsep\relax}@{}}
\caption{Examples of Consensus-Labeled Synthetic Financial Sentences}
\label{tab:ia-consensus-examples}\\

\toprule
Label & Example sentence \\
\midrule
\endfirsthead

\multicolumn{2}{c}%
{\tablename\ \thetable: Examples of Consensus-Labeled Synthetic Financial Sentences} \\
\multicolumn{2}{c}{\textit{(continued from previous page)}} \\
\toprule
Label & Example sentence \\
\midrule
\endhead

\midrule
\multicolumn{2}{r}{\textit{Continued on next page}} \\
\endfoot

\bottomrule
\addlinespace[1pt]
\multicolumn{2}{@{}p{\dimexpr\linewidth\relax}@{}}{%
\footnotesize\textit{Notes:} This table reports randomly selected examples of synthetic financial sentences retained by the consensus-labeling procedure. Panel headings indicate the classification task. Each row reports the assigned label and one corresponding sentence. A sentence is retained only when independent model-based taggers assign the same valid label. FLS denotes forward-looking statement, and ESG denotes environmental, social, and governance.} \\
\endlastfoot

\multicolumn{2}{@{}l}{\textit{Panel A: Sentiment}} \\*

Positive &
The bank's customer base has expanded substantially following the success of its digital transformation initiatives. \\

Neutral &
In light of recent market volatility, investors are advised to diversify their portfolios and maintain a long-term investment strategy. \\

Negative &
The resignation of key executives has raised concerns about the company's leadership and strategic direction. \\

\addlinespace[1pt]
\multicolumn{2}{@{}l}{\textit{Panel B: Forward-looking statement}} \\*

Specific FLS &
Diversifying our product portfolio and exploring new market segments are key priorities for the upcoming fiscal year. \\

Non-specific FLS &
Future economic conditions may be impacted by various factors, including fiscal policies, geopolitical developments, and natural disasters.  \\

Not FLS &
The balance sheet indicates a strong financial position, with total assets exceeding total liabilities. \\

\addlinespace[1pt]
\multicolumn{2}{@{}l}{\textit{Panel C: ESG4}} \\*

Environmental &
Our market research indicates a growing demand for eco-friendly products, presenting a significant opportunity for our business. \\

Social &
The company recognizes the importance of human capital and is dedicated to fostering a diverse and inclusive workplace that empowers employees. \\

Governance &
In light of recent corporate scandals, the company has strengthened its corporate governance policies to ensure transparency and accountability. \\

Non-ESG &
Despite challenging macroeconomic conditions, the company increased its market share through strategic acquisitions and organic growth. \\

\addlinespace[1pt]
\multicolumn{2}{@{}l}{\textit{Panel D: ESG11}} \\*

Climate Change &
Committed to reducing its environmental impact, the organization has implemented innovative technologies to capture and repurpose carbon emissions. \\

Corporate Behavior &
Proactive tax transparency measures can enhance corporate reputation and mitigate regulatory risks. \\

Corporate Governance &
Ownership and control structures are transparent and promote accountability to shareholders. \\

Environmental Opportunities &
Market research indicates a growing demand for sustainable products, presenting a significant opportunity for companies to expand their product offerings. \\

\addlinespace[1pt]
\multicolumn{2}{@{}l}{\textit{Panel E: Emotion}} \\*

Anger &
The management team's anger was evident during the conference call as they addressed the allegations of financial misconduct. \\

Anticipation &
We are optimistic about the future prospects of the industry, driven by technological advancements and evolving consumer preferences. \\

Disgust &
It is utterly disheartening to witness such a reputable firm engage in misleading accounting practices. \\

Fear &
Alarmingly, the escalating trade tensions between major economies pose a significant threat to global economic growth. \\

\addlinespace[1pt]
\multicolumn{2}{@{}l}{\textit{Panel F: Overconfidence classification}} \\*

Non-overconfidence &
Management acknowledged risks from rising interest rates and intensifying competition that could affect profitability. \\

Overconfidence &
Management stated that the firm's cybersecurity systems were sufficiently advanced to withstand any external threat. \\

\end{longtable}
}

\clearpage
\endgroup

\fi

\end{document}